%% file: main.tex
\documentclass[aps,prb,onecolumn,10pt,amsmath,amssymb,longbibliography]{revtex4-2}
\usepackage{graphicx}
\usepackage{xcolor,tikz}
\definecolor{wwBlueEdit}{HTML}{164EAB}
\definecolor{wwRedEdit}{HTML}{9A2433}
\definecolor{wwGreenEdit}{HTML}{007045}

\usepackage{tikz-cd}
\usepackage[hidelinks,bookmarksnumbered]{hyperref}
\hypersetup{pdftitle={A quasi-local preparation circuit of the three-fermion Walker-Wang state}}
\newcommand{\Tr}{\operatorname{Tr}}
\newcommand{\Ran}{\operatorname{Ran}}
\newcommand{\wind}{\operatorname{wind}}

\newcommand{\supp}{\operatorname{supp}}

\newcommand{\ket}[1]{|#1 \rangle}
\input{wwstyle.tex}

\DeclareMathOperator{\fr}{fr}
\DeclareMathOperator{\lk}{lk}
\begin{document}
\title{A quasi-local preparation circuit of the three-fermion Walker--Wang state}
\author{Peilun Han}
\affiliation{International Center for Quantum Materials, School of Physics, Peking University, Beijing 100871, China}

\begin{abstract}
The three-fermion Walker--Wang ground state can be disentangled by a nontrivial quantum cellular automaton (QCA). On a large enough tori with even vertical period, we give a way to construct an finite-time bosonic evolution that prepares this ground state from a product state, without ancillary qubits and by a time bound independent of system size. A fermion pump transports a filled band of a Qi--Wu--Zhang Chern insulator with $SU(2)$ color degrees of freedom and then returnst he fermions to the vacuum. A correction that preserves Gauss law converts the resulting determinant phase into the framing sign of the magnetic flux loops. The preparation has bounded vertical reach and the interactions decay exponentially in the horizontal directions. Cutting it along a horizontal plane therefore produces an interface of fixed thickness between the Walker--Wang state and a product state.  This serves as an example of a state entangled by a nontrivial QCA can be trivial under finite time evolution with interaction decaying exponentially. Additionally, we prove that, on sufficiently large tori or infinite space, no state prepared by a finite depth quantum circuit with finite interaction range can have the 1-form symmetry implemented by magnetic membranes and be an eigenstate of the framing representative of the three-fermion QCA at the same time.
\end{abstract}
\maketitle

\section{Introduction}
\label{sec:intro}

The three-fermion Walker--Wang model has a three-dimensional bulk and a boundary that can support three species of emergent fermions. Haah, Fidkowski, and Hastings constructed a quantum cellular automaton (QCA) that disentangles its bulk ground state~\cite{HFH}. A QCA is an automorphism of the local operator algebra that maps each local observable into a bounded neighborhood of its support. Kwan, Long, and Haah proved that no finite-depth circuit, even when composed with a lattice shift, implements the three-fermion QCA on all local observables~\cite{KwanLongHaah,KwanLongHaah3f}. A sequential circuit can implement a QCA~\cite[Sec.~VI]{2307SQC}, but its depth can grow with system size. However, preparing the Walker--Wang state asks less of a circuit. It need only reproduce the action of the inverse QCA on a particular product state. We wonder whether a bosonic Hamiltonian can prepare this state in finite time by a quasi-local evolution. We assume such an evolution should exist since we suppose a QCA can not create true long-range entanglements~\cite{2307SQC}. By quasi-local preparation, we means that a Hamiltonian with exponentially decaying interactions evolves a product state for a time bounded independently of system size.

We give such a preparation on sufficiently large three-tori with even vertical period and extend it to the infinite lattice in Sec.~\ref{sec:cut}. Our starting point is the fermion pump of Fidkowski and Hastings~\cite{FH}. In their description of the fermionic toric code, the three-fermion QCA is circuit equivalent to $U_{\mathrm{framing}}\otimes I$. The framing unitary assigns a sign $(-1)^{\fr(b)}$ to each magnetic flux configuration $b$, where $\fr(b)$ is the mod-two self-linking number of the flux loops.

Starting from the fermion vacuum obtained by gauging fermion parity, our pump fills the even layers, transports the occupied bands of two copies of a Qi--Wu--Zhang Chern insulator through the bulk, and returns the fermions to the vacuum. An $SU(2)$ connection couples the bands to the gauge field. The resulting determinant phase depends on the gauge potential. We convert it into the framing sign by combining a real lift $\Theta[a]$ of the determinant phase with an integer lift $Q[a]$ of the framing parity. The key is we do not need to calculate these two phase lift exactly, but determining their gauge variation is enough. We construct a correction Hamiltonian $H_{\rm ct}[a]=-\pi Q[a]-\Theta[a]$in which changes in $-\pi Q[a]$ and $-\Theta[a]$ cancel as real numbers, so the correction preserves Gauss law throughout the evolution. After bosonization, the corrected pump agrees with $U_{\mathrm{framing}}$ on the entire charge-free sector when the ancillary register starts in its vacuum. We then borrow qubits made available by the star constraints to eliminate the ancillas. A final finite-depth circuit on the two original lattices produces the Walker--Wang ground state.

The preparation has bounded vertical reach. At fixed lattice refinement, the sum of the norms of interaction terms that touch a given site and have horizontal diameter at least $R$ decays exponentially in $R$ uniformly. This places the Walker--Wang state in the trivial phase under bounded-time quasi-local evolution without symmetry constraints. Whether a strict finite-depth quantum circuit (FDQC) can prepare the state exactly remains open. Here a strict FDQC consists of layers of disjoint gates, with both depth and gate range bounded independently of system size. We call a pure state \emph{strictly short-range entangled} (strict SRE) if such a circuit prepares it exactly from a product state.

Another related question is, whether the three-fermion QCA itself, as a $\mathbb Z_2$ symmetry, admit a strict SRE eigenstate. In continuum field theory, anomaly matching can obstruct a unique, gapped, symmetry-preserving ground state in a trivial phase~\cite{CordovaOhmori} for a anomalous symmetry. On the lattice, different definitions of an anomaly lead to distinct tests~\cite{TuLongElse,ShirleyEtAl}. In the framework of Tu, Long, and Else, the nontrivial QCA class of the $\mathbb Z_2$ generator obstructs restricting the symmetry to a half-space while preserving the group law, and hence obstructs gauging~\cite{TuLongElse}. An obstruction to gauging alone does not settle the eigenstate question. Shirley and collaborators constructed lattice symmetries that obstruct gauging yet admit a symmetric product ground state~\cite{ShirleyEtAl}.

If a QCA $U$ has a strict SRE eigenstate $|\psi\rangle$, it maps a product state to a strict SRE state. Indeed, for any product state $|p\rangle$ there is a strict FDQC $C$ with $C|\psi\rangle=|p\rangle$. Then $U|p\rangle$ is proportional to $(UCU^\dagger)|\psi\rangle$. Conjugation by $U$ enlarges each gate support by a bounded distance, and the commuting gates from each layer can be regrouped into a bounded number of disjoint layers. Thus a strict SRE eigenstate of $U_{\mathrm{framing}}$ would imply a strict FDQC preparation of the Walker--Wang state via Eq.~\eqref{eq:FH-preparation}. Our quasi-local preparation leaves this possibility open.

We prove that any such eigenstate can not admit a 1-form symmetry implemented by the closed membranes as the product of $A_v$s. In other words, at fixed circuit depth and gate range, on every sufficiently large torus there is a vertex $v$ with $\operatorname{Var}(A_v)>0$. The same statement holds for invariant pure strict SRE states on the infinite lattice.

The proof uses the contrast between the local effect of an open membrane and the global framing parity of its boundary. If all closed magnetic membranes are sharp, deforming the membrane away from a local observable would leave its expectation unchanged. We use this fact to construct, for each test cycle, a circuit near the cycle that returns a product input to itself up to the framing sign. We then compare two triples of cycles. In every sufficiently small window they resemble. A circuit of the proposed form would therefore give the same product of signs for the two triples, whereas their framing signs have opposite products.

The main text below is organized as follows.  Section~\ref{sec:strategy} introduces the Walker--Wang wave function, the magnetic basis, and the framing unitary. Section~\ref{sec:integer} constructs the integer lift using a bundle over the space of flux labels and computes its gauge variation. Section~\ref{sec:band} constructs the band Hamiltonian using the frame (after applying a smoothing) on the bundle, derives the pump phase as a transport determinant and relates its gauge variation to the band index calculated in Appendix~\ref{app:band-index}. Sections~\ref{sec:bosonization} and~\ref{sec:borrowing} map the pump to bosonic qubits and eliminate the ancillas. Section~\ref{sec:cut} examines quasi-locality and describes the interface obtained by cutting the circuit. Section~\ref{sec:sharp-stars} proves the star-fluctuation theorem discussed above. 

\section{The loop wave function and its preparation}
\label{sec:strategy}
\subsection{Electric strings and magnetic flux}
The original three-fermion Walker--Wang model can be constructed in a three-dimensional system in which we place qubits on the edges of two mutually dual cubic lattices on the three-torus $M$ of periods $N_x,N_y,N_z$ in the three coordinate directions, respectively. Additionally, we require $N_z$ to be even. The spacing between two adjacent sites on a lattice is one. (We call this the coarse lattice to distinguish it from the fine lattice needed for the band Hamiltonian in Sec.~\ref{sec:band}.) 

In the electric basis, $Z_e=-1$ marks a string on edge $e$. The vertex star $A_v=\prod_{e\ni v}Z_e$ measures whether an odd number of string segments end at $v$, so if $A_v=+1$ at every vertex, the strings form 1-cycles. For a bounding cycle $\gamma$, let $\gamma^-=\gamma-d$ with $d=(\hat x+\hat y+\hat z)/2$. We use the cubic framing $\fr(\gamma)=\lk_2(\gamma,\gamma^-)$ of Ref.~\cite{FH}. A detailed introduction to framing appears in Appendix~\ref{app:linking-framing}. 

We label an electric basis vector by the binary chain $c$ of occupied edges. The same edge bits can also be read as a 2-cochain on the dual lattice by Poincar\'e duality. Let $\mathcal B_i=\operatorname{im}\partial_2$ be the group of bounding one-cycles on lattice $i$ with coefficients in $\mathbb Z_2$. The lattices are already displaced from one another, so $\lk_2(c_1,c_2)$ for $c_i\in\mathcal B_i$ is well-defined. The normalized three-fermion Walker--Wang state is~\cite[Sec.~IV.D]{FH}
\begin{equation}
\begin{aligned}
 |\mathrm{WW}\rangle &=
 \frac{1}{\sqrt{|\mathcal B_1||\mathcal B_2|}}
 \sum_{\substack{c_1\in\mathcal B_1\\c_2\in\mathcal B_2}}
 (-1)^{q(c_1,c_2)}|c_1,c_2\rangle,\\
 q(c_1,c_2)&=\fr(c_1)+\fr(c_2)+\lk_2(c_1,c_2)\pmod2 .
\end{aligned}
\label{eq:ww-wavefunction}
\end{equation}

An electric configuration with nonzero winding parity along any period is homologically nontrivial and has zero amplitude. The electric cycles on the two lattices correspond to the elementary fermions $f_1$ and $f_2$ in the three-fermion theory. The first two terms of $q$ encode self-linking of the two fermions, and the last encodes mutual braiding between $f_1$ and $f_2$.

In the magnetic description, a binary edge potential $a$ (which is a $\mathbb Z_2$-valued 1-cochain) gives the flux $b=\delta a$ by summing around each plaquette modulo two. Drawing the dual edges through plaquettes with $b_p=1$ gives $\gamma_b=\mathrm{PD}(b)=\partial\mathrm{PD}(a)$. We write $\fr(b)=\fr(\gamma_b)$. An allowed flux sums to zero on every closed surface, including the three noncontractible coordinate tori.

For $b\in\operatorname{im}\delta$, let $|\psi_b\rangle$ be any state on one copy of the coarse lattice with $A_v=+1$ at every vertex and $B_p^{\rm FH}=(-1)^{b_p}$ at every plaquette. These conditions leave the three global holonomies unspecified. Fix three loops generating $H_1(M;\mathbb Z_2)$, one along each period. The holonomy bits are the sums of $a$ along these chosen loops modulo two. At fixed $b$, two potentials differ by a cocycle, and the differences of their holonomy bits determine its cohomology class. We use $|\psi_b\rangle$ for an arbitrary superposition of the eight sectors at fixed $b$ and $A_v=+1$.

\subsection{The framing unitary}
The three-fermion QCA is circuit equivalent to $U_{\mathrm{framing}}\otimes I$~\cite{FH}. In the magnetic basis, $U_{\mathrm{framing}}$ acts as
\[
 U_{\mathrm{framing}}|\psi_b\rangle=(-1)^{\fr(b)}|\psi_b\rangle.
\]

We construct a bosonic quasi-local evolution $U'_0$ satisfying
\begin{equation}
 U'_0|\psi_b\rangle
 =(-1)^{\fr(b)}|\psi_b\rangle .
 \label{eq:opening-sector}
\end{equation}
Adding the second lattice in a product state and applying the finite-depth controlled string of Sec.~\ref{sec:conversion} completes the preparation. 

To pump the Chern insulator through the bulk, we first construct a quasi-local circuit on a single lattice with fundamental fermions and then use bosonization to map it back. We gauge the fermion parity of the auxiliary modes at each vertex. The gauged lattice has one qubit on each edge and a certain number of fermionic degrees of freedom on each vertex. The gauge qubits carry a superscript $g$ to distinguish them from the output qubits on the bosonic lattice. In the basis $Z_e^g|a\rangle=(-1)^{a_e}|a\rangle$, $X_e^g$ flips $a_e$ and $B_p^g=\prod_{e\subset\partial p}Z_e^g$ measures $(-1)^{b_p}$. Physical states obey the Gauss law $G_v=+1$, where
\[
G_v=(-1)^{N_v}\prod_{e\ni v}X_e^g,
\]
and $N_v$ is the total occupation at $v$. The gauge transformation $\prod_v G_v^{\lambda_v}$ sends $a$ to $a'=a^\lambda=a+\delta\lambda$ for a binary vertex cochain $\lambda$ and leaves $b$ unchanged. Section~\ref{sec:qubits} relates these gauge operators to the bosonic operators $A_v$ and $B_p^{\rm FH}$. 

\section{An integer lift of the framing parity}
\label{sec:integer}
Once a potential $a$ has been chosen, each cube contributes a local intersection count to the framing of $\delta a$. The phase correction requires more information than its parity. We construct a signed integer weight on each tetrahedron that reproduces the local framing count modulo two and has a computable gauge variation. The details of cochains, framing, and other concepts are introduced in Appendix~\ref{app:lattice-topology}.

\subsection{The cubic framing as a cup product}
\label{sec:cubic}
Write $u=\hat x+\hat y+\hat z$. Split each cube with lower corner $r$ into the six tetrahedra with ordered vertices
\[
 r+u,\qquad r+u-\hat i,\qquad r+u-\hat i-\hat j,\qquad r ,
\]
one for each permutation $(i,j,k)$ of the axes {$x,y,z$}. The induced orders agree on common faces and across periodic seams. On each added diagonal, determine the potential $a$ by summing the original edge bits along a fixed coordinate-ordered path in the smallest cubical face containing it. A gauge change along this path telescopes to the sum of the endpoint bits of $\lambda$. Thus the extended potential transforms by $a'=a+\delta\lambda$ and its flux is unchanged.

Using the cup product, the framing of $\delta a$ can be written as
\begin{equation}
\int_M a\smile\delta a=\fr(\delta a)\pmod 2,
  \label{eq:cube-cup}
\end{equation}
as shown in Appendix~\ref{app:cup-product}. Although the potential $a$ appears on the left-hand side, the linking number does not depend on the choice of $a$ at fixed flux, even for nontrivial holonomies.

\subsection{An integer weight on the cone}

The pump requires an integer lift with the variation in Eq.~\eqref{eq:q-jump}. To relate the cup product on the cubic lattice to the band topology of the Hamiltonian, we construct a vector bundle on the label space $K$ defined below. We obtain the integer lift by integrating a representative of a characteristic class of this bundle, pulled back to the cone $CM$.

Join a new vertex $\ast$ to the triangulation to form the cone $CM$. Extend $a$ by zero on radial edges and denote the extension on $CM$ by $\widetilde a$. Then $\delta\widetilde a$ takes the value $a_{ij}$ on $[\ast ij]$ and $b_{ijk}$ on $[ijk]$. Each labeled four-simplex $[\ast0123]$ records both the potential on its base and its flux.

The simplicial set of 2-cocycles, with $K_n=Z^2(\Delta^n;\mathbb Z_2)$, has geometric realization $K_\infty=K(\mathbb Z_2,2)$. We work throughout on its four-skeleton $K=K_\infty^{(4)}$, since both the cone and the suspension used below have dimension four. Sending each simplex to the label determined by $\delta\widetilde a$ defines $F_a:CM\to K$. Its restriction $F_b$ to $M$ depends only on $b$. The binary $2$-cocycle $\omega$ on $K$ reads the bit of a labeled triangle, hence 
\[
F_a^*\omega=\delta\widetilde a,\quad F_b^*\omega=b,
\]

by definition. Appendix~\ref{app: label} explains the geometric realization and the label space.

Then we choose an oriented real three-plane bundle $V\to K$ with $w_2(V)=[\omega]$. Here $w_2(V)$ is the second Stiefel--Whitney class. Let $p_1(V)$ denote its first Pontryagin class. With the sign convention of Sec.~\ref{sec:connection}, we choose a normalized integral four-cocycle $c$ representing $-p_1(V)$ such that
\begin{equation}
 c\bmod 2=\omega\smile\omega
 \label{cochain}
\end{equation}
on each individual four-simplex. Appendix~\ref{app:geometric-data} constructs $V$ and $c$.

Orient the cone with the apex first, so that $\partial[CM]=[M]$. Define the integer
\[
 Q[a]=\int_{CM} F^*_ac.
\]

\begin{figure}[htbp]
\centering
\input{cone-cup.tex}
\caption{The cup product on $[\ast0123]$ selects the first three vertices (blue) and the last three (red). The two faces share vertex~1. The dashed radial edges carry zero potential, so the flux through $[\ast01]$ is $a_{01}$. The flux through $[123]$ is $b_{123}=a_{12}+a_{23}+a_{13}$ modulo two. The product of these fluxes gives the parity of $F^*_ac([\ast0123])$.}
\label{fig:cone-cup}
\end{figure}
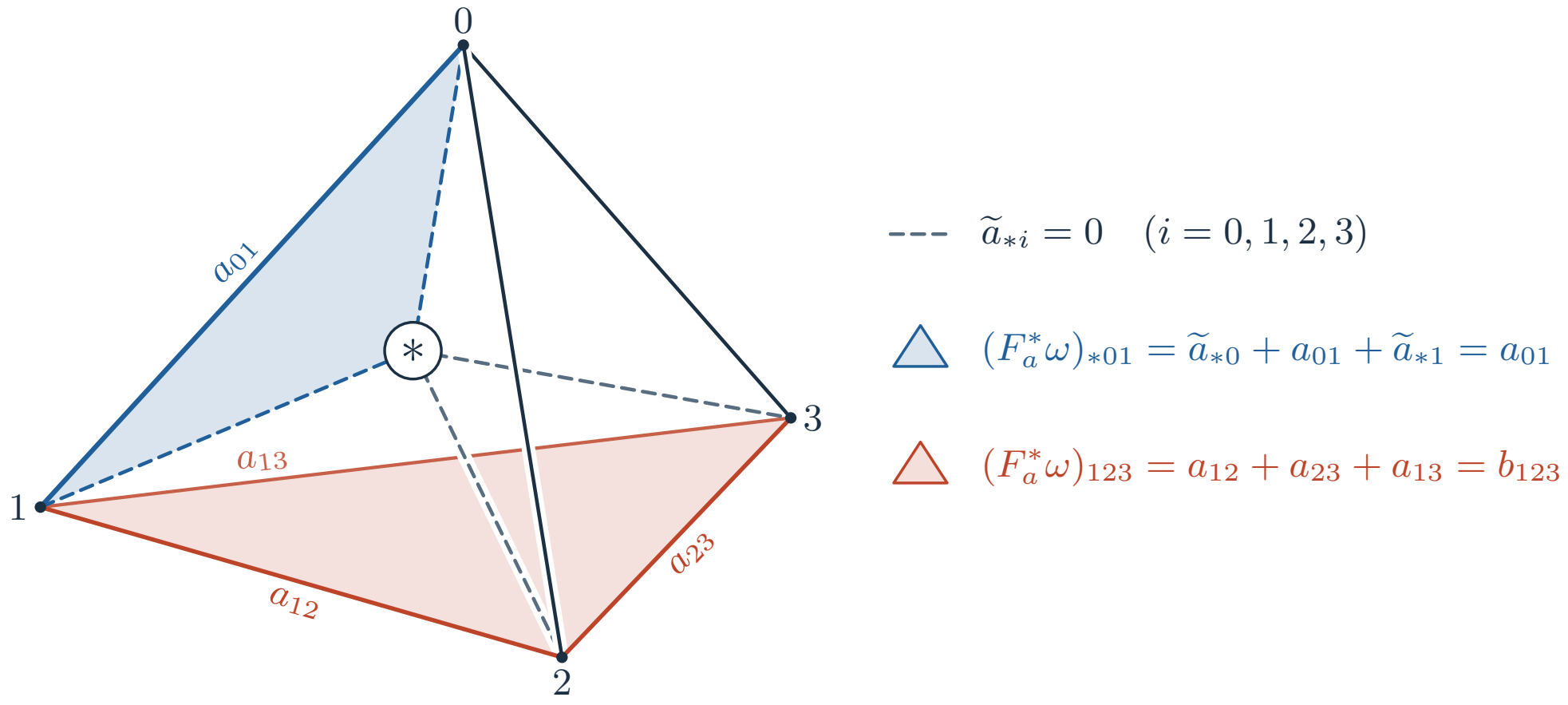

Consider the contribution of $F^*_ac$ on a 4-simplex of $CM$. Each summand depends only on the six edge bits of the base tetrahedron. By Eq.~\eqref{cochain}, its parity on $[\ast0123]$ is $(F_a^*\omega)(\ast01)(F_a^*\omega)(123)=a_{01}b_{123}$, as shown in Fig.~\ref{fig:cone-cup}.

Thus
\[
 Q[a]\equiv\int_{CM} F_a^*\omega\smile F_a^*\omega\equiv\int_M a\smile b\equiv\fr(\delta a)\pmod 2 .
\]
The integral class of $c$ determines how $Q$ changes under a gauge transformation.

\subsection{The frame and gauge transformation}
\label{sec:connection}
The bundle $F_b^*V$ on $M$ is trivial because it extends to $F_a^*V$ over the contractible cone $CM$. We can therefore choose a global frame on $M$ for the band Hamiltonian. A gauge transformation preserves $b$ and hence the three-plane at each point. It can still rotate the frame within that plane because the choice of frame depends on $a$. This rotation determines the gauge transformation of the connection.

Embed $V$ in $K\times\mathbb R^N$ for sufficiently large $N$ and use the connection obtained by orthogonal projection onto $V$. We choose the frame by transporting a fixed oriented orthonormal frame at the apex down each radius on $F_a^*V$ and let $e_a$ be its restriction to $M$. All radial edges map to the unique vertex of $K$ because an edge's image in $K$ is degenerate, so the frames at all base vertices agree. On a tetrahedron $\tau$ the frame depends on the label of the entire cone $\ast\tau$, including the bits $a_{ij}$ on $[\ast ij]$. The plane itself depends only on the base label. 

Under a gauge transformation, the potential becomes $a'=a+\delta\lambda$ and the resulting frame rotation is $O=e_{a'}^Te_a\in SO(3)$. Consider an edge $ij$. The three-dimensional space $V_x$ on this edge is fixed. Moreover, $e_a$ is the same at $i$ and at $j$, so the frame $e_a$ traces a loop in a fixed three-plane when moving from $i$ to $j$. To compute its class, collapse $\partial[\ast ij]$ to a point. $F_a$ induces a map from the resulting sphere to $K$ since all three edges map to the unique vertex of $K$. Then we can choose a constant frame $\tilde e_a$ on the boundary by pulling back the frame at the unique vertex of $K$. The relative rotation $\tilde e_a^Te_a\in SO(3)$ is constant on the two radial edges and has the same loop class as the loop along $e_a|_{ij}$ on the third. This is the clutching loop of the bundle on the sphere. Its class in $\pi_1(SO(3))=\mathbb Z_2$ is the $w_2$ number on that sphere, equal to $\omega(F_a[\ast ij])=a_{ij}$ (Appendix~\ref{app: 2SW}).

The edge class $O(ij)\in \pi_1(SO(3))$ is therefore $a'_{ij}+a_{ij}
=\lambda_i+\lambda_j$. Write $R_{\mathrm{col}}:SU(2)\to SO(3)$ for the double cover that sends a spin rotation to the corresponding rotation of the three color axes. On every closed edge path the sum of $\lambda_i+\lambda_j$ vanishes. Every loop in the manifold $M$ is homotopic to an edge path, so $O$ induces the trivial map on fundamental groups. The covering-space lifting criterion therefore gives a continuous lift $h=h[a,\lambda]:M\to SU(2)$ with $R_{\mathrm{col}}(h)=O$ and $h(v)=(-1)^{\lambda_v}I$ at each vertex $v$. The vertex values fix the overall sign of the lift.

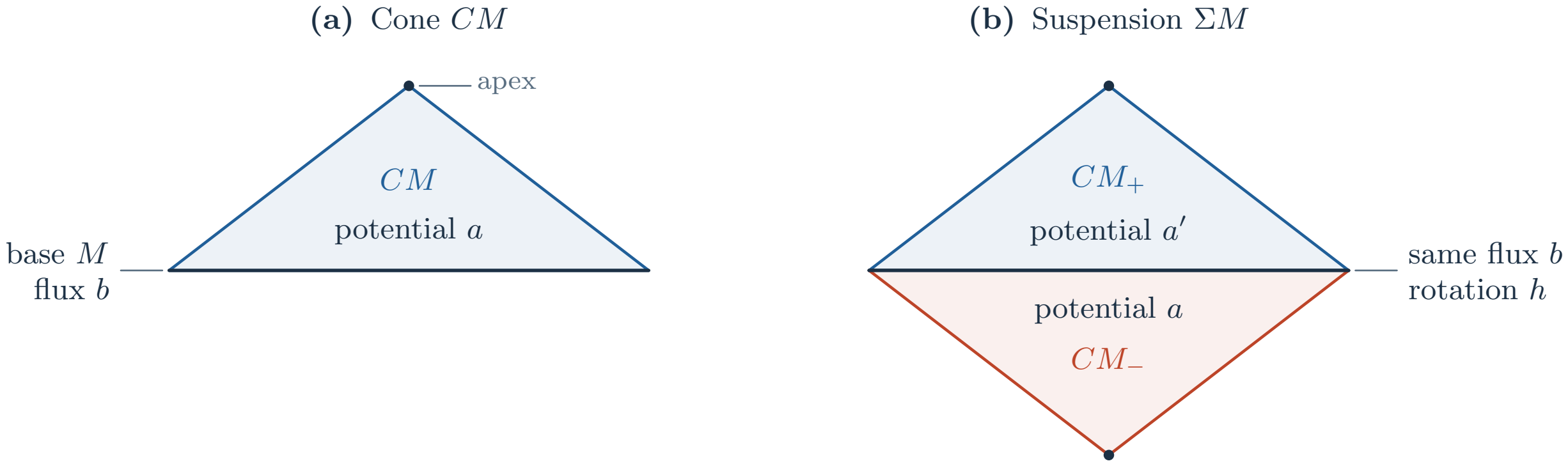
\begin{figure}[htbp]
\centering
\input{cones.tex}
\caption{The geometric meaning of $Q[a']-Q[a]$. (a) The horizontal segment represents the boundary $M$ of the cone $CM$. (b) The gauge-related potentials $a'$ and $a$ induce the same flux $b$ on $M$. Gluing the oppositely oriented cones along $M$ gives the suspension $\Sigma M$. The rotation between the color frames on the common base fixes the characteristic number.}
\label{fig:cone-gluing}
\end{figure}

Since $F_{a'}|_M=F_a|_M=F_b$, the two maps glue to $F:\Sigma M\to K$ on the suspension, with the $a'$ cone oriented positively and the $a$ cone negatively (Fig.~\ref{fig:cone-gluing}). Thus
\[
 Q[a']-Q[a]=\int_{CM_+}F^*_{a'}c-\int_{CM_-}F^*_a c=\langle F^*[c],[\Sigma M]\rangle .
\]

Here $[\Sigma M]$ is the fundamental class of the space $\Sigma M$. Glue two trivial complex rank-two bundles over the cones by $h$ along $M$ to obtain the spinor bundle $E$ on $\Sigma M$. In the radial frames, $R_{\mathrm{col}}(h)$ is the transition function of $F^*V$. Denote the real three-plane bundle of traceless anti-Hermitian endomorphisms of $E$ by $\mathfrak{su}(E)$, which means
\[
\mathfrak{su}(E)_x=\{o\colon E_x\to E_x\mid o^\dagger=-o,\ \operatorname{tr}o=0\}.
\]

The transition induced by $h$ on it is $R_{\mathrm{col}}(h)=O$. Hence $F^*V\simeq\mathfrak{su}(E)$ and we have
\[
\langle F^*[c],[\Sigma M]\rangle=-\langle p_1(F^*V),[\Sigma M]\rangle=-\langle p_1(\mathfrak{su}(E)),[\Sigma M]\rangle.
\]

With our conventions, the first Pontryagin number of \(\mathfrak{su}(E)\) is minus four times the second Chern number of \(E\). Expressing the latter as the degree of the transition map gives
\begin{equation}
    \label{variation}
    \langle p_1(\mathfrak{su}(E)),[\Sigma M]\rangle=-4\deg(h[a,\lambda]).
\end{equation}
The full derivation is given in Appendix~\ref{app:gauge-variation}. Then
\begin{equation}
 Q[a']-Q[a]=-\langle p_1(\mathfrak{su}(E)),[\Sigma M]\rangle=4\deg(h[a,\lambda]).
 \label{eq:q-jump}
\end{equation}
The change by a multiple of four preserves the framing parity.

At this point, however, $h$ and $e_a$ may not be smooth. A smoothing map can be constructed to solve this problem, while preserving the vertex signs, the degree of $h$, and the local dependence on the edge bits. The explicit construction of the smoothing map is in Appendix~\ref{app:smooth-frame}. For the rest of the paper, $e_a$ and $h$ represent the smooth frame and its lifted gauge transformation. 

\section{The layer pump and its phase}
\label{sec:band}
Our goal is to pump a two-dimensional Chern insulator through a three-dimensional background of \(\mathbb Z_2\) gauge flux loops. A fermion transported around a plaquette carrying nontrivial flux should acquire an Aharonov--Bohm phase of \(\pi\). The usual lattice prescription implements this coupling by multiplying the hopping amplitude on each edge by \((-1)^{a_e}\). However, if we use the naive coupling $c_i^\dagger (-1)^{a_{ij}}c_j$, the difference between Hamiltonians for different flux configurations can be nonperturbative and may close the gap.

We instead introduce a color doublet and distribute the discrete gauge potential over a finer lattice through the smooth \(SU(2)\) connection. The underlying physical observation is that a \(2\pi\) rotation of the color frame acts as \(-I\) on a spinor. Consequently, parallel transport along each original lattice edge satisfies
\[
U_{A[a]}(i,j)=(-1)^{a_{ij}}I_2,
\]
while the transport along each microscopic edge differs from the identity by an amount proportional to the fine lattice spacing. The fermions thus retain the prescribed \(\mathbb Z_2\) Aharonov--Bohm phase on the original lattice, while the microscopic Hamiltonian remains uniformly close to a clean Chern insulator. This allows us to maintain a spectral gap for every configuration of the gauge field.

\subsection{Wilson band and spectral gap}

To protect the spectral gap, we refine the horizontal lattice and use the smooth connection below. This distributes the flux specified by the 2-cocycle $b$ over more plaquettes. The finer mesh $\Lambda_\ell$ has spacing $\ell=1/L$, with $L$ a positive integer. Each coarse horizontal cell contains $L^2$ fine sites. Each Wilson copy has four fermionic modes per fine site, arranged in a four-component spinor,
\[
\begin{pmatrix}
    c_{1,\uparrow}\\c_{1,\downarrow}\\c_{2,\uparrow}\\c_{2,\downarrow}
\end{pmatrix}.
\]

The Pauli matrices $\sigma_i$ act on the orbital index $\uparrow,\downarrow$, and the anti-Hermitian connection $A=A[a]$, defined by
\[
A[a]=(\mathrm{d}R_{\mathrm{col}})^{-1}(e_a^T\,\mathrm{d}e_a),
\]

acts on the color index $1,2$. It is an $\mathfrak{su}(2)$-valued 1-form on $M$. Here $\mathrm{d}R_{\mathrm{col}}:\mathfrak{su}(2)\to\mathfrak{so}(3)$ is the differential of the double cover at the identity. When $a=0$, every simplex map is constant, so $A[0]=0$. Differentiating $e_{a'}=e_a R_{\mathrm{col}}(h)^T$ gives
\[
 A[a']=h A[a]h^\dagger-(\mathrm{d}h)h^\dagger .
\]

The parallel transport from $r'$ to $r$ is $U_A(r',r)=\mathcal P\exp(-\int_{r'}^r A)$ along the straight edge, where $\mathcal{P}$ is the path-ordering operator. At each fine site $r$, assign a coarse vertex $v(r)$ and a bounded-length path $\gamma_r:v(r)\to r$. The assigned vertex $v(r)$ is called the anchor of the fine site. If $U_A(\gamma_r)$ transports color along this path, its adjoint $S[a](r)=U_{A[a]}(\gamma_r)^\dagger$ expresses the fine-site color in the vertex frame. Covariance of parallel transport gives
\begin{equation}
 S[a'](r) h(r)=h(v(r))S[a](r)=(-1)^{\lambda_{v(r)}}S[a](r).
 \label{eq:anchor}
\end{equation}
This is how a fermion with $\mathbb Z_2$ gauge charge transforms. The transformation $S[a](r)$ is local and has determinant one.

At fixed $z$, let $H_W[A](z)$ denote the single-particle Wilson matrix. In the color--orbital ordering above, its second quantization is
\begin{equation}
 \begin{aligned}
\mathrm{d}\Gamma(H_W[A](z))&=\sum_r c_r^\dagger(I_{\rm col}\otimes\sigma_z)c_r\\
 &\quad+\frac12\sum_{r,\mu=x,y}\left[c_r^\dagger(U_{r,\mu}\otimes t_\mu)c_{r-\ell\hat\mu}+\mathrm{h.c.}\right],\\
 t_\mu&=\sigma_z\sigma_\mu-\sigma_z,\qquad U_{r,\mu}=U_A(r-\ell\hat\mu,r).
 \end{aligned}
 \label{wilson-model}
\end{equation}
This is a Qi--Wu--Zhang Chern insulator with an $SU(2)$ color doublet~\cite{QWZ}. Under a gauge transformation $U_{r,\mu}$ becomes $h(r)U_{r,\mu}h(r-\ell\hat\mu)^\dagger$, so the one-particle matrix obeys $H_W[A^h]=G_h H_W[A]G_h^\dagger$, where $(G_h\psi)(r)=(h(r)\otimes I_{\rm orb})\psi(r)$ and $A^h=A[a']$. The hopping term is invariant under the simultaneous transformation of the links and the fermion fields $c_r\mapsto (h(r)\otimes I_{\rm orb})c_r$.

With $\psi_k(r)=e^{-ik\cdot r/\ell}\xi$, each pair of hops contributes $(t_\mu e^{ik_\mu}+t_\mu^\dagger e^{-ik_\mu})/2=i\sigma_z\sigma_\mu\sin k_\mu-\sigma_z\cos k_\mu$ when $A[a]=0$. The clean Bloch matrix is $I_{\rm col}\otimes(\boldsymbol d\cdot\boldsymbol\sigma)$, with
\begin{equation}
 \boldsymbol d=(\sin k_y,-\sin k_x,1-\cos k_x-\cos k_y).
 \label{clean-bloch}
\end{equation}
The squared eigenvalues obey $|\boldsymbol d|^2=1+ 2(1-\cos k_x)(1-\cos k_y)\ge1$. For one color, the projector onto the lower band is $P_-=(I-\widehat{\boldsymbol d}\cdot\boldsymbol\sigma)/2$. With $C=(2\pi i)^{-1}\int\operatorname{tr} (P_-[\partial_{k_x}P_-,\partial_{k_y}P_-])\,\mathrm{d}^2k$, the Chern number is $C=-\deg\widehat{\boldsymbol d}=1$. Indeed, the three preimages $(-\pi,0),(0,-\pi),(-\pi,-\pi)$ of the north pole contribute $-1,-1,+1$. One Wilson copy therefore carries Chern number two for two colors.

Let $M_A$ bound the horizontal components of $A$ in norm. Parallel transport gives $\|U_{r,\mu}-I\|\le\ell M_A$. Since $\|t_\mu\|=2$, the four directed hops give $\|H_W[A]-H_W[0]\|\le4\ell M_A=\eta$. Choose $\ell$ so that $\eta<1/2$. Then $g_A=\min_{\lambda\in\operatorname{spec}H_W[A]}|\lambda|$ satisfies $g_A\ge g_0-\eta=1-\eta$.

We take two identical Wilson copies. The negative-energy projector and its clean reference are
\begin{equation}
 \widehat P(z)=\operatorname{neg} (H_W[A](z))\otimes I_{\rm copy},
 \qquad P_*=\widehat P(z)\big|_{A=0}.
 \label{occupied-projector}
\end{equation}
$I_{\rm copy}$ is the $2\times 2$ identity matrix on the copy space. Here $\operatorname{neg}$ is the step function
\[
  \operatorname{neg}(x)=\begin{cases}
    1,&x<0,\\
    0,&x\geq 0.
  \end{cases}
\]

For $x\ne0$,
\[
 \operatorname{sgn}(x)=\frac1\pi\int_{-\infty}^{\infty}\frac{x}{x^2+t^2}\,\mathrm{d}t .
\]
The integrand is the average of $(x+it)^{-1}$ and $(x-it)^{-1}$. The resolvent identity and $\|(H_W[A]\pm it)^{-1}\|=(g_A^2+t^2)^{-1/2}$ give
\begin{equation}\label{eq:projector-distance}
 \begin{aligned}
 \|\widehat P(z)-P_*\|&\le\frac1{2\pi}\int_{\mathbb R}
 \frac{\|H_W[A]-H_W[0]\|\,\mathrm{d}t}{\sqrt{g_A^2+t^2}\sqrt{g_0^2+t^2}}\\
 &\le\frac{\eta}{2\pi}\int_{\mathbb R}\frac{\mathrm{d}t}{(1-\eta)^2+t^2}
 =\frac{\eta}{2(1-\eta)} .
 \end{aligned}
\end{equation}
The distance between the projectors is therefore less than one uniformly in $z$ and the horizontal periods.

\subsection{Transport and layer exchanges}
\label{sec:exchanges}
Parallel transport in the lower band uses the covariant derivative $\mathrm{D}=\mathrm{d}+A$. Let $\mathcal H_z$ denote the one-particle space on the slice at height $z$, including both Wilson copies. For an endomorphism $O(z)$ of $\mathcal H_z$ the induced derivative is $\mathrm D_z O=\partial_z O+[A_z,O]$. For a map from a fixed space into $\mathcal H_z$, only the target contributes a connection term. Define the transport $\widehat V(z,z_0)\colon\mathcal H_{z_0}\to\mathcal H_z$ with $z_0$ fixed by the Kato equation~\cite{Avron2012},
\[
 \mathrm{D}_z\widehat V=[\mathrm{D}_z\widehat P,\widehat P]\widehat V,\qquad
 \widehat V(z_0,z_0)=I .
\]
Here $\mathrm{D}_z\widehat V=\partial_z\widehat V+A_z\widehat V$ acts on the transported vectors. The commutator $[\mathrm{D}_z\widehat P,\widehat P]$ is anti-Hermitian. By differentiation one can verify that
\[
\widehat V(z,z_0)\widehat P(z_0)\widehat V^\dagger (z,z_0)=\widehat P(z).
\]

Moreover, $\widehat V$ and $\widehat P$ are gauge covariant:
\[
\widehat V(z,z_0)\mapsto h(z)\widehat V(z,z_0)h^\dagger (z_0),\qquad \widehat P(z)\mapsto h(z)\widehat P(z)h^\dagger (z).
\]

At an integer layer $j$ the matrix $S_j$ of Eq.~\eqref{eq:anchor} expresses the fine-site color in the vertex frame. We change the projector and transport operator to the vertex frame by
\begin{align*}
 P_j&=S_j\widehat P(j)S_j^\dagger,\quad P_j^{\perp}=I-P_j,\\
 V_j&=S_{j+1}\widehat V(j+1,j)S_j^\dagger .
\end{align*}
Let $D_j$ act at each site on layer $j$ by its anchor sign $(-1)^{\lambda_{v(r)}}$. The operators then transform as
\[
P_j'=D_jP_jD_j^\dagger,\qquad V_j'=D_{j+1}V_jD_j^\dagger.
\]
Also, 
\[
V_jP_jV_j^\dagger=P_{j+1}.
\]

The one-particle gate on layers $j,j+1$ is the Hermitian involution
\[
 N_j=\begin{pmatrix}
 P_j^{\perp} & P_jV_j^\dagger\\ V_jP_j & -P_{j+1}^{\perp}
 \end{pmatrix}.
\]
It acts on $\mathcal H_j\oplus\mathcal H_{j+1}$ and exchanges the occupied bands by $V_j$ and its inverse. It acts as $+I,-I$ on the respective empty bands. We write $\Gamma(U)=\bigoplus_{q\geq 0}\wedge^q U$ for the Fock lift of a one-particle unitary and $\mathrm{d}\Gamma(B)=\sum_{\alpha\beta}c_\alpha^\dagger B_{\alpha\beta}c_\beta$ for the lift of a generator. Since $(I-N_j)/2$ projects onto the $-1$ eigenspace of $N_j$, the exchange on Fock space is $\mathcal N_j=\Gamma(N_j)=\exp[-i\pi\,\mathrm{d}\Gamma(I-N_j)/2]$. This exponential fixes the vacuum and acts as $N_j$ on one particle. The matrix is gauge covariant,
\[
 N_j[a+\delta\lambda]=\begin{pmatrix}
 D_j & 0\\ 0 & D_{j+1}
 \end{pmatrix}N_j[a]\begin{pmatrix}
 D_j ^\dagger& 0\\ 0 & D^\dagger _{j+1}
 \end{pmatrix}.
\]

The same signs act on the fermion operators and cancel those in the matrix elements. Thus the second-quantized generator controlled by the gauge qubits commutes with every $G_v$ throughout the exchange.

At each fine site $r$ on layer $j$, the eight degrees of freedom (orbital, color, and copy doublets) have the same anchor. Write $\gamma_{\alpha,r,j}=c_{\alpha,r,j}+c_{\alpha,r,j}^\dagger$. The on-site Gaussian path
\[
 F_{r,j}(u)=\prod_{m=1}^4
 \exp\!\big[(\pi u/2)\gamma_{2m-1,r,j}\gamma_{2m,r,j}\big],
 \qquad 0\le u\le1 ,
\]
preserves Gauss law because the two Majoranas in each pair have the same gauge sign. Here $\alpha=1,\ldots,8$ labels the eight degrees of freedom on each fine site. Its endpoint is $\gamma_1\cdots\gamma_8$, which interchanges the empty and filled states. Set $U_{\rm fill}=\prod_{j\ \mathrm{even},r}F_{r,j}(1)$. The full pump operator is
\begin{equation}\label{eq: U pump}
 U_{\rm pump}=U_{\rm fill}^\dagger
 \left(\prod_{j\ {\rm odd}}\mathcal N_j\right)
 \left(\prod_{j\ {\rm even}}\mathcal N_j\right)U_{\rm fill} .
\end{equation}
The layer pairs within either product are disjoint and share only commuting gauge controls.

After $U_{\rm fill}$, every mode on the even layers is filled. For an even layer $j$, the modes in $\Ran P_j^{\perp}$ stay on that layer and acquire a minus sign. The two exchanges send $\Ran P_j$ to $\Ran P_{j+2}$ by $V_{j+1}V_j$. The filled space returns to itself. Hence, on a fermion vacuum state we have
\[
U_{\rm pump}|a,0_f\rangle=e^{i\Theta[a]}|a,0_f\rangle.
\]
Then we have to determine the phase $\Theta$.

\subsection{The real determinant angle and its gauge variation}
\label{sec:realphase}

The pump phase is the expectation value of the two exchange steps in the state with the even layers filled,
\[
e^{i\Theta[a]}= \langle a,\mathrm{fill}_{\mathrm{even}}|\left(\prod_{j\ {\rm odd}}\mathcal N_j\right)
 \left(\prod_{j\ {\rm even}}\mathcal N_j\right)|a,\mathrm{fill}_{\mathrm{even}}\rangle.
\]

Each horizontal layer contains $N_{\mathrm f}=N_xN_yL^2$ fine sites. The occupied and empty bands each have rank $4N_{\mathrm f}$, including both Wilson copies. The filled orbitals in $\Ran P_j^\perp$ contribute a sign $(-1)^{2N_{\mathrm f}N_z}$ to the Slater determinant. The cyclic permutation of the occupied blocks contributes $(-1)^{4N_{\mathrm f}(N_z/2-1)}$. Both factors are one. Choose bases in the even occupied bands and identify the bases at $0$ and $N_z$. Each occupied block maps by $V_{2j+1}V_{2j}$ to the next. The product of these restricted determinants is the determinant of the round trip. Put $V_{N_z,0}=V_{N_z-1}\cdots V_0$. The intermediate anchor basis changes cancel and $S_{N_z}=S_0$, giving
\[
 e^{i\Theta[a]}=\det\!\left(V_{N_z,0}\big|_{\Ran P_0}\right)=\det\!\left(\widehat V(N_z,0)\big|_{\Ran\widehat P(0)}\right).
\]

{Let $E_*=\Ran P_*$ be the fixed reference space and $E_z=\Ran\widehat P(z)$ the occupied subspace at height $z$. Since $\|\widehat P(z)-P_*\|<1$, projecting a fixed orthonormal basis of $E_*$ onto $E_z$ preserves linear independence. On $E_*$ the eigenvalues of $P_*\widehat P(z)P_*$ are at least $1-\|\widehat P(z)-P_*\|^2$. We orthonormalize the projected vectors using the isometry $W_z\colon E_*\to E_z$ given by}
\[
 W_z=\widehat P(z)P_*
 \bigl(P_*\widehat P(z)P_*\big|_{E_*}\bigr)^{-1/2}.
\]
Thus $W_z^\dagger W_z=I_{E_*}$ and $W_zW_z^\dagger=\widehat P(z)$. {For any fixed orthonormal basis $\{e_\alpha\}$ of $E_*$, the vectors $W_z e_\alpha$ form a periodic orthonormal frame of $E_z$. In these coordinates the transport is $T_z\colon E_*\to E_*$, defined by $\widehat V(z,0)W_0=W_zT_z$ with $T_0=I_{E_*}$.} The Kato equation and $\widehat P(\mathrm D_z\widehat P)\widehat P=0$ imply
\begin{equation}\label{eq:kato-projection}
 0=\widehat P(z)\,\mathrm D_z(W_zT_z)=\widehat P(z)(\mathrm D_zW_z)T_z+W_z\partial_zT_z .
\end{equation}
Multiplication by $W_z^\dagger$ gives $\partial_zT_z=-C_zT_z$ with $C_z=W_z^\dagger\mathrm D_zW_z$. The ordinary derivative acts on $T_z$ in the fixed space $E_*$. The connection enters through $\mathrm D_zW_z=(\partial_z+A_z)W_z$.

Since $W_{N_z}=W_0$, we have
\[
e^{i\Theta[a]}=\det\!\left(\left.W_{N_z}T_{N_z}W_0^\dagger\right|_{E_0}\right)
 =\det T_{N_z}.
\]
Since $C_z$ is anti-Hermitian, Jacobi's formula gives the vacuum phase and its real lift,
\begin{equation}
 \begin{aligned}
 e^{i\Theta[a]}&=\exp\!\left(-\int_0^{N_z}\Tr_{E_*} C_z\,\mathrm{d}z\right),\\
 \Theta[a]&=i\int_0^{N_z}\Tr_{E_*} C_z\,\mathrm{d}z .
 \end{aligned}
  \label{eq:determinant-angle}
\end{equation}

Under a vertex gauge transformation $a'=a+\delta\lambda$, the connection changes by $h=h[a,\lambda]$. The unitary $R_h=W_z[a']^\dagger h(z)W_z[a]$ acts on $E_*$. Substitution of $h(z)W_z[a]=W_z[a']R_h$ gives $C'_z=R_h C_zR_h^\dagger+R_h\partial_zR_h^\dagger$. Thus $\Delta_\lambda\Theta=2\pi\wind\det R_h$, with winding defined by
\[
\wind u=(2\pi i)^{-1}\oint u^{-1}\,\mathrm{d}u.
\]
The lattice index proved in Appendix~\ref{app:band-index} counts one oriented degree per Wilson copy by a direct band calculation,
\begin{equation}
 \begin{aligned}
   \wind\det R_h&=-2\deg(h),\\
   \Delta_\lambda\Theta&=-4\pi\deg(h).
 \end{aligned}
 \label{index}
\end{equation}
Here $\deg(h)$ is the degree of $h:M\to SU(2)$ and the minus sign reflects the relative orientation of the Wilson index and the geometric degree. Note that $\Theta$ is not gauge invariant.

The index holds at a single refinement for all sufficiently large periodic boxes. Appendix~\ref{app:index} derives a volume-independent error bound for a single-vertex rotation and uses integrality to obtain the exact winding before composing the rotations. 

Together with Eq.~\eqref{eq:q-jump}, this shows that the correction Hamiltonian,
\[
 H_{\rm ct}[a]=-\pi Q[a]-\Theta[a],
\]
is gauge invariant as a real function. Thus the entire correction path preserves Gauss law, and its endpoint multiplies the vacuum pump phase by $e^{i(-\pi Q-\Theta)}$, leaving $(-1)^{\fr(b)}$:

\[
e^{iH_{\rm ct}}U_{\rm pump}\ket{a,0_f}=(-1)^{\fr(b)}\ket{a,0_f}.
\]

\section{Bosonization and state preparation}
\label{sec:bosonization}

We have constructed a circuit that implements the framing sign on a lattice with fundamental fermions. We now use the bosonization map of Ref.~\cite{CK} to obtain a bosonic circuit and then use the circuit of Ref.~\cite{FH} to prepare the three-fermion Walker--Wang state.
\subsection{The fermion vacuum and the FH flux}
\label{sec:qubits}


We use the local bosonization map $\beta$ of Chen and Kapustin~\cite[Secs.~II.A and IV]{CK} on the dual lattice. Its edge ordering will be defined below. 

At each vertex we store the total parity $p_v=N_v\bmod 2$ in one fermion and $n_1,\ldots,n_{m-1}$ in neutral qubits that together form the neutral register. These data determine all $m$ occupations, including $n_0$. By Gauss law, $\beta((-1)^{N_v})=\prod_{e\ni v}Z_e=A_v$. The vacuum therefore corresponds to all $A_v=+1$ and all neutral qubits in $|0\rangle$. Indeed, in the $X_e^g$ basis each assignment of edge bits and neutral qubit occupations determines the parity mode at every vertex. For $m$ modes per vertex, $N_{\rm edge}$ edges and $N_{\rm vert}$ vertices, the physical space has dimension $2^{N_{\rm edge}+(m-1)N_{\rm vert}}$.

To match the strings in Ref.~\cite{FH}, we fix a hopping convention. For a positively oriented edge $e=(v,w)$, let $J_e=i\gamma_v\gamma_w Z_e^g$, where $\gamma_v$ is a Majorana of the parity mode. Order the edges at each vertex by outward direction $(+x,-y,+z,-x,+y,-z)$. Let $S(e)$ collect the edges following $e$ at either endpoint, counted modulo two. We use
\begin{equation}
 \beta(X_e^g)=Z_e,\qquad
 \beta(J_e)=Y_e\prod_{f\in S(e)}Z_f .
 \label{eq:boson-hop}
\end{equation}

Our edge ordering differs from that of Ref.~\cite{CK} and matches the strings of Ref.~\cite{FH}. If two edges share exactly one vertex, the local ordering puts exactly one of them in the other's string. Their bosonic images therefore anticommute, as do the two hops. In the $X^g$ basis, $J_e$ flips the electric bit on $e=(v,w)$ and the parities $p_v,p_w$, leaving the other electric bits and all neutral occupations unchanged. Choose the phases of the local basis so that $\gamma_v$ flips $p_v$ with unit matrix element. For $1\le i<m$, we call $(-1)^{n_i}$ and the flip operator of $n_i$ at fixed $p_v$ and fixed remaining neutral bits the the neutral Pauli operators. The latter also flips $n_0$. Both operators are parity even and commute with $\gamma_v$. We map them to the corresponding Pauli operators on the neutral register.

The electric and neutral projectors select individual physical basis states. Products of hops and neutral flips connect any two such states up to a phase, so these generators span the full matrix algebra under sums and products. The hops, electric Pauli operators $X_e^g$, and neutral Pauli operators are Hermitian involutions. Their bosonic images obey the same relations. They generate the full bosonic qubit algebra because the electric operators remove all the $Z$ factors in Eq.~\eqref{eq:boson-hop}. On either side, the relations reduce each monomial to an ordered product with exponents zero or one. The number of these products equals the dimension of either matrix algebra. Thus $\beta$ is a norm-preserving $*$-isomorphism that includes all global sectors.

For locality, expand a gauge-invariant operator in a box into monomials with definite electric and parity flips. Gauss law fixes the parity flip at each vertex to be the sum modulo two of the incident electric flips. Multiplying by one hop for each flipped edge removes both kinds of flips. The remaining operators are diagonal in the electric and parity bits and can act on the neutral bits. Replacing each parity by $A_v$ and using Eq.~\eqref{eq:boson-hop} enlarges the support by at most a fixed collar. Thus $\beta$ preserves quasi-locality.

The short fermion string $\tilde U_e$ in Fig.~1 of Ref.~\cite{FH} is $\tilde U_e=-i\beta(J_e)A_{\rho(e)}$, where $\rho(e)$ is the tail for $x,z$ edges and the head for $y$ edges. In $B_p^{\rm FH}$ all $X$ factors of the four segments precede all $Z$ factors, while the four hops around $p$ multiply sequentially to $B_p^g$. One can verify that moving the $Z$ strings in Eq.~\eqref{eq:boson-hop} past later $Y$ operators in the order $(+i,+j,-i,-j)$ gives $4,2,2$ minus signs for $xy,xz,yz$ faces, respectively. Thus $Y=iXZ$ gives
\begin{equation}
 \beta(B_p^g)=B_p^{\rm FH}\prod_{e\subset\partial p} A_{\rho(e)} .
 \label{eq:flux-shift}
\end{equation}
For $A_v=(-1)^{\eta_v}$, the binary fluxes satisfy
\begin{equation}\label{eq: b_FH b}
    b_{\rm FH}=b+\delta t,\qquad t_e=\eta_{\rho(e)}.
\end{equation}

In the fermion vacuum, $\eta=0$, so $b_{\rm FH}=b=\delta a$ and $B_p^{\rm FH}$ has eigenvalue $(-1)^{b_p}$. The corrected pump $U_g=e^{iH_{\rm ct}}U_{\rm pump}$ thus gives $U_0=\beta(U_g|_{\rm phys})$. Let $P_+$ be the projection onto the subspace with all stars equal to $+1$ and $P_{{\rm reg},0}$ onto the neutral-register vacuum. Then
\begin{equation}\label{eq: U_0 U_framing}
 U_0(P_+\otimes P_{{\rm reg},0})=(U_{\mathrm{framing}}\otimes I_{\rm reg})(P_+\otimes P_{{\rm reg},0}).
\end{equation}

\subsection{Conversion to the three-fermion Walker--Wang state}
\label{sec:conversion}

Let $|\Omega_i\rangle$ denote the product state with $Z_e=+1$ on every edge of lattice $i$. Fidkowski and Hastings~\cite[Secs.~IV.B--IV.D]{FH} constructed a finite-depth circuit
\[
 D=\sum_{L\in\mathcal B_2}
 \Pi_L\otimes\widetilde U_L^{(2)},
\]
where $\Pi_L$ projects onto the magnetic flux sector $L$ of the first lattice and $\widetilde U_L^{(2)}$ is the closed fermion string operator along $L$ on the second lattice.

In their notation, $D=U'$ and $U_{\rm link}=D(U_{\mathrm{framing}}\otimes I)$. They showed that
\begin{equation}
 D(U_{\mathrm{framing}}\otimes I)
 |\Omega_1,\Omega_2\rangle
 =|\mathrm{WW}\rangle .
 \label{eq:FH-preparation}
\end{equation}
Since $|\Omega_1\rangle$ satisfies every star constraint, Eqs.~\eqref{eq: U_0 U_framing} and~\eqref{eq:FH-preparation} imply that the preparation with the neutral register, $U_{\rm prep}^{(\rm reg)}=DU_0$,
satisfies
\begin{equation}
 U_{\rm prep}^{(\rm reg)}
 |\Omega_1,\Omega_2\rangle|0\rangle_{\rm reg}
 =
 |\mathrm{WW}\rangle|0\rangle_{\rm reg},
\end{equation}
with identities on unused factors understood. This prepares the three-fermion Walker--Wang state on the physical qubits with the ancillas initialized in the vacuum.

\section{Borrowing qubits to remove the ancilla}\label{sec:borrowing}

We have obtained a quasi-local circuit that implements the framing sign on the $A_v=+1$ subspace with ancillas initialized in $|0\rangle$. The choice of ancillary state matters. On a finite torus, even a nontrivial QCA $\alpha$ can be implemented on an arbitrary state $\ket\psi$ up to a global phase if the ancillary system is prepared in an eigenstate $\alpha\ket{\psi_\alpha}=e^{i\phi}\ket{\psi_\alpha}$. Indeed,

\[
(\alpha\otimes \alpha^{-1})(\ket \psi \otimes \ket {\psi_{\alpha}})=e^{-i\phi}(\alpha \ket \psi)\otimes \ket {\psi_{\alpha}}.
\]

Here $\alpha\otimes \alpha^{-1}$ can be implemented by a finite-depth quantum circuit (FDQC) for any QCA $\alpha$~\cite[Prop.~1(2)]{GNVW}. We remove the ancillas by borrowing physical qubits that the star constraints allow us to initialize in the vacuum. In the remaining of this section we will explain this procedure in detail.

We adapt the borrowing construction of Ref.~\cite{2019QCAgroup} to the vacuum subspace. First, we slice the circuit in the $z$ direction into gates acting on an entire horizontal slab of bounded thickness. Each slab gate is generated in bounded time with the horizontal decay proved in Appendix~\ref{app:decay}. In Eq.~\eqref{eq: U pump}, the exchanges within a step commute, as do the counterterm densities in $H_{\rm ct}$. Grouping these operations by height and assigning different colors to overlapping vertical collars therefore gives a fixed number of layers of disjoint slab gates,
\begin{equation}\label{eq: U_o decomposition}
U_0=\prod_i\prod_jU_{i,j}.
\end{equation}

For fixed $i$, the gates $U_{i,j}$ with different $j$ have disjoint supports. A gate may entangle physical and ancillary qubits. We redirect its ancillary wires to physical qubits initialized in the vacuum by the star constraints, preserving the joint unitary.

To obtain clean physical qubits, select all vertices $v'$ in the even horizontal layers. We call the qubits on their outgoing $+z$ edges $e_0(v')$ the targets. The encoding circuit is
\[
 U_C=\prod_{v'}\left(\prod_{\substack{e\ni v'\\ e\ne e_0(v')}}\mathrm{CNOT}_{e,e_0(v')}\right).
\]

The five control directions give five rounds of disjoint CNOTs. By construction, no target $e_0(v')$ serves as a control. Since $U_C^\dagger Z_{e_0(v')} U_C=A_{v'}$, the selected targets are in $|0\rangle$ throughout the encoded subspace $\mathcal K=U_C\Ran P_+$. There is one such qubit per six physical edge qubits. Write
\[
 C=(U_C\otimes I)U_0(U_C^\dagger\otimes I).
\]

By Eq.~\eqref{eq: U_0 U_framing} and $[U_{\mathrm{framing}},P_+]=0$, $C$ preserves $\mathcal K\otimes\operatorname{span}\{|0\rangle_{\rm reg}\}$. Thus the targets and the register are in the vacuum at both ends of $C$. We use this property to redirect gates acting on the register to the targets.

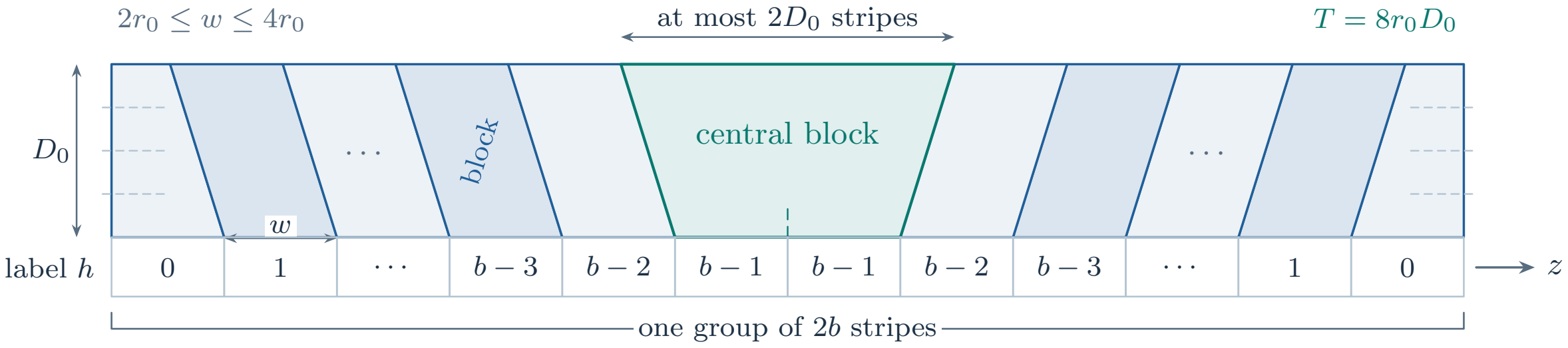
\begin{figure}[htbp]
\centering
\input{stripes.tex}

\caption{
One group of $2b$ stripes along $z$. Each box in the bottom row is
a spatial stripe of width $w$ and carries a label $h$. A shaded
region is a block of gates with that base label, ordered by increasing
$h$. The sloping sides indicate the spread of the light
cones. The central block has two base
stripes and expands on both sides.
}

\label{fig:decomposition}
\end{figure}

{
Let $D_0$ be the depth of $C$, including $U_C$ and $U_C^\dagger$,
and let $r_0\geq1$ be an integer bound on the vertical diameter of

each gate. Assign a vertical edge to the height of its lower endpoint. In below when we mention "the layer of a vertical qubit" we mean the layer that qubit is assigned to.
At fixed refinement there are at most $k$ register qubits per coarse
vertex ($k=8L^2-1$ when the $L^2$ fine sites of each horizontal cell
are assigned to one corner). Set $T=8r_0D_0$ and take $b$ divisible by four.
A sufficient choice is $b\geq16(k+1)(D_0+1)$.

For $N_z\geq4r_0b$, divide the vertical period into
$\lfloor N_z/(4r_0b)\rfloor$ groups of $2b$ consecutive stripes
each (Fig.~\ref{fig:decomposition}). Give each stripe $2r_0$ layers
and distribute the remaining layers as evenly as possible among the
stripes of the last group. All widths then lie between $2r_0$ and
$4r_0$. In each group the stripe labels run from $0$ to $b-1$ and
back, with $b-1$ repeated at the center.

Assign each gate to the block
based on the stripe of largest label in its backward light cone at the bottom, breaking ties by a fixed ordering of the stripes, as shown in Fig.~\ref{fig:decomposition}. The two central stripes
share the only block of label $b-1$ in their group. It expands on
both sides and can cover up to $2D_0$ stripes, so its width is
bounded by $2D_0(4r_0)=T$. The same bound covers all other blocks.
}

Run the blocks in increasing order of their labels, retaining the original layer order within each label. This schedule implements $C$ in depth at most $bD_0$. By the light-cone geometry in Fig.~\ref{fig:decomposition}, only blocks with labels in $I_h=[h,\min\{h+D_0-1,b-1\}]$ can act on a qubit in a stripe labeled $h$.

Work within one vertical column of one group. Stripes with $h_0<b/2$
borrow from targets at labels $h\geq3b/4$, and those with $h_0\geq b/2$
borrow from $h<b/4$. Since $|h-h_0|\geq b/4>D_0$, the intervals $I_h$ and $I_{h_0}$ are disjoint, and no gate acts on a target in its original role during the borrowing interval $I_{h_0}$. Each target pool contains $b/2$ stripes
with at least $r_0$ even layers each. Divide its targets into
$2D_0$ disjoint lists of $4kr_0$ targets, using
\[
  \frac{b r_0}{2}\geq 2D_0(4kr_0).
\]
Index the lists by the half of the group containing the borrowing stripe and by $h_0\bmod D_0$. Assign the at most $4kr_0$ register qubits in that stripe injectively to that list for the entire interval $I_{h_0}$.
In particular, the two base stripes of the central block use
different lists. Stripes reusing a list have labels separated by
at least $D_0$, so their intervals are disjoint. Each reassignment
moves a qubit vertically by less than $8br_0$ layers.

To verify the replacement, insert a SWAP between each register qubit and its target immediately before and after the register interval. The register qubit is still in its input vacuum before the interval and already in its final vacuum after it. The target is likewise in its input or final vacuum throughout that interval, since its own interval lies entirely to one side. In chronological order each inserted SWAP therefore fixes the state for every allowed input. Moving the SWAPs inward conjugates each joint gate by the active qubit exchanges. This redirects the ancillary inputs and outputs to the borrowed targets as illustrated in Fig.~\ref{fig:borrowing}. No gate now touches the register. Denote the remaining physical circuit by $\widetilde C$. Undoing the encoding gives
\[
 U'_0=U_C^\dagger\widetilde C U_C,\qquad U'_0P_+=U_{\mathrm{framing}}P_+ .
\]
The bounded vertical displacement preserves horizontal distances and enlarges the vertical range by a constant. At any one time the reassignment is injective on active qubits, so it preserves the uniform interaction bound up to a constant factor.

\begin{figure}[htbp]
\centering
\input{borrowing.tex}
\caption{
A two-layer example with $k=r_0=1$ and $b=16$. The other half of the
group mirrors the half shown. Each stripe has two layers, two register qubits
and one target per column, so the borrowed support is twice as wide.
There are two layers of gates in each block. The first layer uses stripe $h$. The
second uses its first layer of sites and, for $h>0$, the last layer
of sites in stripe $h-1$. At the center it also uses the innermost
sites of the two central stripes. The table gives the target stripes
for these loans. For instance, block 1 uses targets 14 and 15 for
stripe 1 and reuses target 13 for stripe 0. With uniform widths,
each pool has exactly the eight targets needed for four lists of two.
}

\label{fig:borrowing}
\end{figure}
Finally, applying the local circuit $D$ after $U_0'\otimes I$ prepares the three-fermion Walker--Wang state~\cite{FH},
\[
U_{\rm prep}=D(U'_0\otimes I),\quad U_{\rm prep}|\Omega_1,\Omega_2\rangle=|\mathrm{WW}\rangle.
\]
 
Here both lattices start with $Z_e=+1$ on every edge, so the first lattice lies in $\Ran P_+$. No additional register is required.

\section{Quasi-locality of the circuit and the interface}
\label{sec:cut}
The gate geometry gives the preparation different ranges parallel and perpendicular to the layers. At fixed refinement, write the bosonic generator as $H(t)=\sum_X H_X(t)$, where $X$ is a finite region on the lattice and there is no uniform bound on the size of $X$. We set the coarse lattice spacing to one. For some $\mu>0$, $J<\infty$ and $w<\infty$ independent of the periods, we require
\begin{equation}
 \sup_{t,v}\sum_{X\ni v}\,\|H_X(t)\|e^{\mu\operatorname{diam}_{xy}X}\le J,
 \qquad \operatorname{diam}_z X\le w\quad(H_X(t)\ne0).
 \label{eq:anisotropic-locality}
\end{equation}

Horizontally, the Wilson gap gives exponential decay of the occupied projector and makes its matrix elements exponentially insensitive to distant changes of the gauge bits. Both estimates are needed because the gauge fields are themselves quantum degrees of freedom. Appendix~\ref{app:decay} passes these estimates through the band transport, the phase correction, and the bosonization.

Each steps in $U_{\mathrm{pump}}$ acts on a bounded number of consecutive layers and commutes with the other operations in the same step. The bosonization preserves these commutators, and $D$ is a strict FDQC. Borrowing preserves the bounded vertical reach. The total vertical reach is at most the sum, over circuit layers, of the maximum slab width in each layer.

The preparation extends to the infinite lattice. As all three periods tend to infinity with $N_z$ even, the interactions in each circuit step converge along a common subsequence on every fixed finite set. The limiting interactions satisfy Eq.~\eqref{eq:anisotropic-locality}. By the Lieb--Robinson bound~\cite[Sec.~III]{NSY2019}, the corresponding dynamics converge in norm on every local observable $O$. Since the Walker--Wang state is prepared by a finite-range QCA [Eq.~\eqref{eq:FH-preparation}], its local expectation values stabilize on sufficiently large tori. Hence the circuit indeed is quasi-local and prepares Walker-Wang state on infinite lattice.

On the infinite lattice, cut the circuit along a horizontal plane by retaining only gates whose entire slabs lie on the chosen side. Beyond the total vertical reach of each cut, the backward evolution of a local observable on the retained side agrees exactly with its evolution under the full circuit. On the discarded side it is unchanged. The two bulks therefore have the Walker--Wang and product-state marginals, respectively, with an interface of fixed thickness despite the horizontal tails. The truncated evolution connects the full system, including the interface, to a product state. Conjugating a gapped product Hamiltonian along this path preserves the gap and gives quasi-local parent Hamiltonians. This rules out intrinsic topological order in the full state. However, the interface can be chiral.

\section{Star fluctuations in a framing-symmetric state}
\label{sec:sharp-stars}

We show that a strict SRE state with a definite eigenvalue $g_v=\pm1$ for every star operator $A_v$ cannot be an eigenstate of $U_{\mathrm{framing}}$. The stars generate the contractible closed magnetic membranes of the 1-form symmetry. Here a strict SRE state is one that can be disentangled by a strict FDQC.

\medskip
\noindent\textit{Theorem.} At fixed circuit bounds and on all sufficiently large tori, no strict SRE state satisfies
\begin{equation}
\begin{aligned}
  |\psi\rangle&=C|0\rangle,\\
  U_{\mathrm{framing}}|\psi\rangle&=\lambda|\psi\rangle,\\
  A_v|\psi\rangle&=g_v|\psi\rangle\qquad\text{for every }v.
\end{aligned}
\label{eq:sharp-assumptions}
\end{equation}

Here $C$ is a strict FDQC and $|0\rangle$ is a pure product state. We allow either sign of $\lambda$ and any assignment $g_v=\pm1$ subject to $\prod_v g_v=1$ on the torus.

The main idea is that if the stars are sharp, deforming a membrane in a common contractible box away from an observable leaves its expectation unchanged. We use this property to turn the framing sign of each test loop into the phase of a circuit that localizes near the loop and returns every site to its input state. Using a special configuration of six loops, we show that such a localized circuit cannot reproduce the global framing sign, leading to a contradiction.

\subsection{A membrane creates a boundary excitation}

When $\ket\psi$ is an eigenstate of every star operator, the conjugated membrane creates excitations only within a bounded distance of its boundary. Let $m$ be a dual plaquette membrane and $t=\partial m$ its boundary cycle. The membrane operator $Z(m)$ is the product of $Z_e$ on the edges of $\mathrm{PD}(m)$. It creates a flux-loop excitation detected by the FH plaquette operators of the fermionic toric code.

Assume Eq.~\eqref{eq:sharp-assumptions} and define
\[
U_m=C^\dagger Z(m)C,\quad |\eta_m\rangle=U_m|0\rangle.
\]

{ We work with membranes in a common contractible box, with room for the local deformations below. If $\partial m=\partial m'$, then $m+m'=\partial B$ for a dual three-chain $B$ in the box. On a torus this step requires $[m+m']=0$, since a closed sheet can wrap around a period. Thus $Z(m')^\dagger Z(m)$ is the product of the stars dual to the cubes of $B$, and}
\[
|\eta_m\rangle=U_{m'}U_{m'}^\dagger U_{m}|0\rangle=U_{m'}C^\dagger \prod A_v|\psi\rangle =\pm U_{m'}|0\rangle.
\]

{ We may therefore write $|\eta_t\rangle$ for $|\eta_m\rangle$ up to an overall sign. For every observable $O$ far from $t$ with a bounded range we can deform the membrane to a homologous membrane $m'$ outside the support of $COC^\dagger$, so $U_{m'}$ commutes with $O$. Thus the expectation of $O$ agrees with its input expectation.}

Comparison with the empty membrane gives every site outside a fixed-width tube about $t$ its pure input marginal, so the state factors as
\begin{equation}\label{eq:eta-tube}
\ket{\eta_t}=\ket{\eta_t}_{\mathrm{tube}}\otimes { \ket{0}}_{\mathrm{else}}.
\end{equation}

{Here $b$ denotes the FH plaquette flux $b_{\rm FH}$, including the charge shift in sectors with $g_v=-1$. On each joint FH flux eigenspace, $U_{\mathrm{framing}}$ acts by $(-1)^{\fr(\gamma_b)}$, where $\gamma_b=\mathrm{PD}(b)$. The membrane $Z(m)$ shifts $\gamma_b$ to $\gamma_b+t$, so the membrane commutator has sign $(-1)^{\fr(\gamma_b+t)+\fr(\gamma_b)}$~\cite[Sec.~IV]{FH}.} It factors as
\begin{equation}
 U_{\mathrm{framing}} Z(m) U_{\mathrm{framing}}^\dagger Z(m)
       =s_t R_t,\qquad s_t=(-1)^{\fr(t)} .
 \label{eq:sharp-membrane}
\end{equation}
The background factor $R_t$ can be measured along a ribbon of fixed width. Indeed, for the cubic displacement $d=(\hat x+\hat y+\hat z)/2$, bilinearity gives
\[
 \fr(\gamma_b+t)+\fr(\gamma_b)+\fr(t)
 =\lk_2(\gamma_b,t+d)+\lk_2(\gamma_b,t-d)\pmod 2 .
\]
In the second cross term, translating back by $d$ and interchanging the arguments { puts $\gamma_b$ first}. Sweep the primal cycle $t-d$ to $t+d$ in three unit coordinate steps, taken in a fixed order. The swept plaquette ribbon $S_t$ has these two cycles as boundary, so the right-hand side { counts intersections of $\gamma_b$ with $S_t$ modulo two. The corresponding operator is $R_t=\prod_{p\in S_t}B_p^{\rm FH}$.} This operator is indeed near the loop $t$.

\subsection{Six cycles with matching local patterns}
\label{sec:six-routes}

\begin{figure}[htbp]
\centering
\input{routes.tex}
\caption{Cycles $t_\pi$ for two permutations. Route $i$ starts at $(0,i,0)$, runs at height $z=i$, and descends to $(2,\pi(i),0)$. The endpoint labels give the $y$ coordinates in units of ${ \mathcal L}$. The dashed returns at $z=0$ close (a) three disjoint loops for the identity and (b) one loop for the cyclic shift.}
\label{fig:routes}
\end{figure}
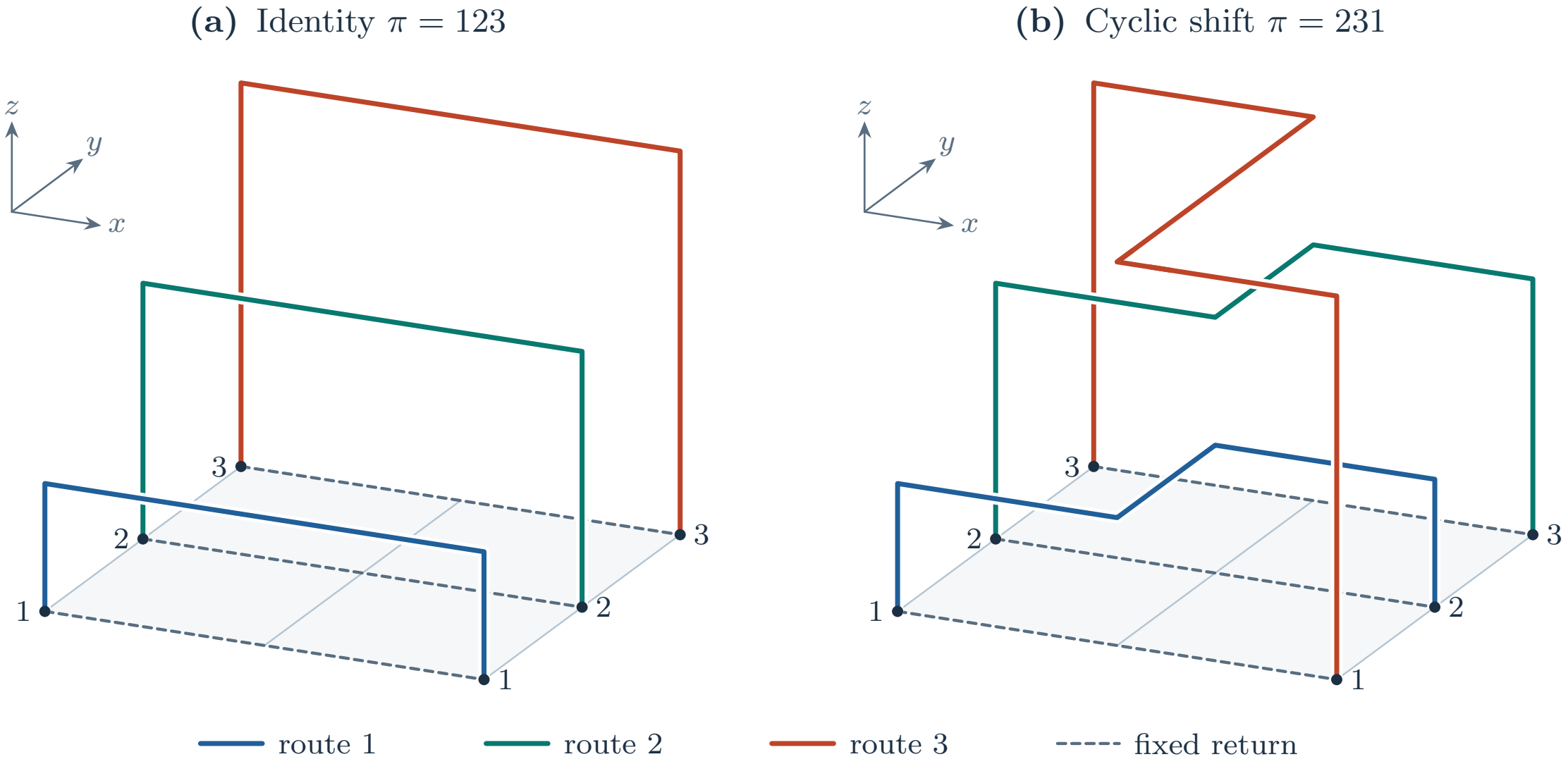

Take a dual vertex as the origin in a contractible box and { measure coordinates in units of a large integer $\mathcal L$ in coarse lattice spacings}. For each permutation $\pi\in S_3$, draw three routes, one for each $i=1,2,3$. With $j=\pi(i)$, the successive vertices of route $i$ are
\[
 (0,i,0),\quad (0,i,i),\quad (1,i,i),\quad
 (1,j,i),\quad (2,j,i),\quad (2,j,0).
\]
Join consecutive vertices along lattice edges, calling each such path a segment and omitting zero-length segments. Add the three fixed returns from $(2,i,0)$ to $(0,i,0)$ to form a cycle $t_\pi$, which may have several connected components. The routes have distinct heights and their endpoints $(2,j,0)$ have distinct $y$ coordinates. Figure~\ref{fig:routes} shows the cycles for two permutations in $S_3$.

{ Fix a window of diameter at most $c\mathcal L$ in microscopic units, with $0<c<1$. If it meets the plane $x=2$, it cannot reach the turns at $x=1$. The variable segments visible there lie in at most one column $y=j$. The height of the incoming segment and the length of the descent are both determined by $\pi^{-1}(j)$. If the window misses $x=2$, it sees no descent. All variable segments it can see then lie at a single height $z=i$ and are determined by $\pi(i)$. The initial rises and bottom returns are fixed so a window can read no information from detecting them. For each fixed pair $(i,j)$, exactly one even and one odd permutation satisfy $\pi(i)=j$, or equivalently $\pi^{-1}(j)=i$. By the window argument above, the three even cycles and the three odd cycles therefore give the same multiset of patterns in each fixed window. We call this the \emph{local resemblance condition}.}

To compute the framing, extend each horizontal segment vertically down to $z=0$ to form a rectangle. On the bottom plane the projections of the three $y$ segments give the chain
\[
  \begin{aligned}
    Y_\pi&=\sum_{i=1}^3[(1,i),(1,\pi(i))],\\
    \partial Y_\pi&=\sum_{i=1}^3\bigl([(1,i)]+[(1,\pi(i))]\bigr)=0\pmod 2.
  \end{aligned}
\]
Each endpoint occurs twice because $\pi$ is a permutation. A line segment has no nonzero one-cycles on it, so $Y_\pi=0$. The projections of the $x$ segments form the three fixed returns.

{ Along each route the vertical sides at consecutive turns cancel in pairs, leaving the initial rise and final descent.} Thus, denoting the resulting membrane by $m_\pi$, we obtain
\[
\partial m_\pi=t_\pi\pmod 2.
\]

To calculate the self-linking, translate $t_\pi$ by $-d=-(\hat x+\hat y+\hat z)/2$ in microscopic coarse lattice units. The returns $[(2,j,0),(0,j,0)]$ now lie below the rectangles. The translated $x$ segments from $(0,i,i)$ to $(1,i,i)$ stop short of $x=1$ and are parallel to the rectangles projected by other $x$ segments. Segments along $z$-direction are also parallel to all rectangles. Hence these three parts cannot contribute to the linking number. For a route $i$, the only segments left over are $[(1,i,i),(1,j,i)]$ and $[(1,j,i),(2,j,i)]$.

\begin{figure}[htbp]
\centering
\input{linking.tex}
\caption{Intersections of the translated cycle $t_\pi-d$ (red) with the rectangles of $m_\pi$. The displacement is enlarged for clarity. Blue rectangles lie at fixed $y$ and green rectangles at $x=1$. (a) The identity gives no intersections. (b) Each double circle marks an $x$ segment crossing two overlapping rectangles. Each solid dot marks a $y$ segment crossing one rectangle. Counting each rectangle separately {gives $n_x=4$ and $n_y=2$} before reduction modulo two.}
\label{fig:linking}
\end{figure}
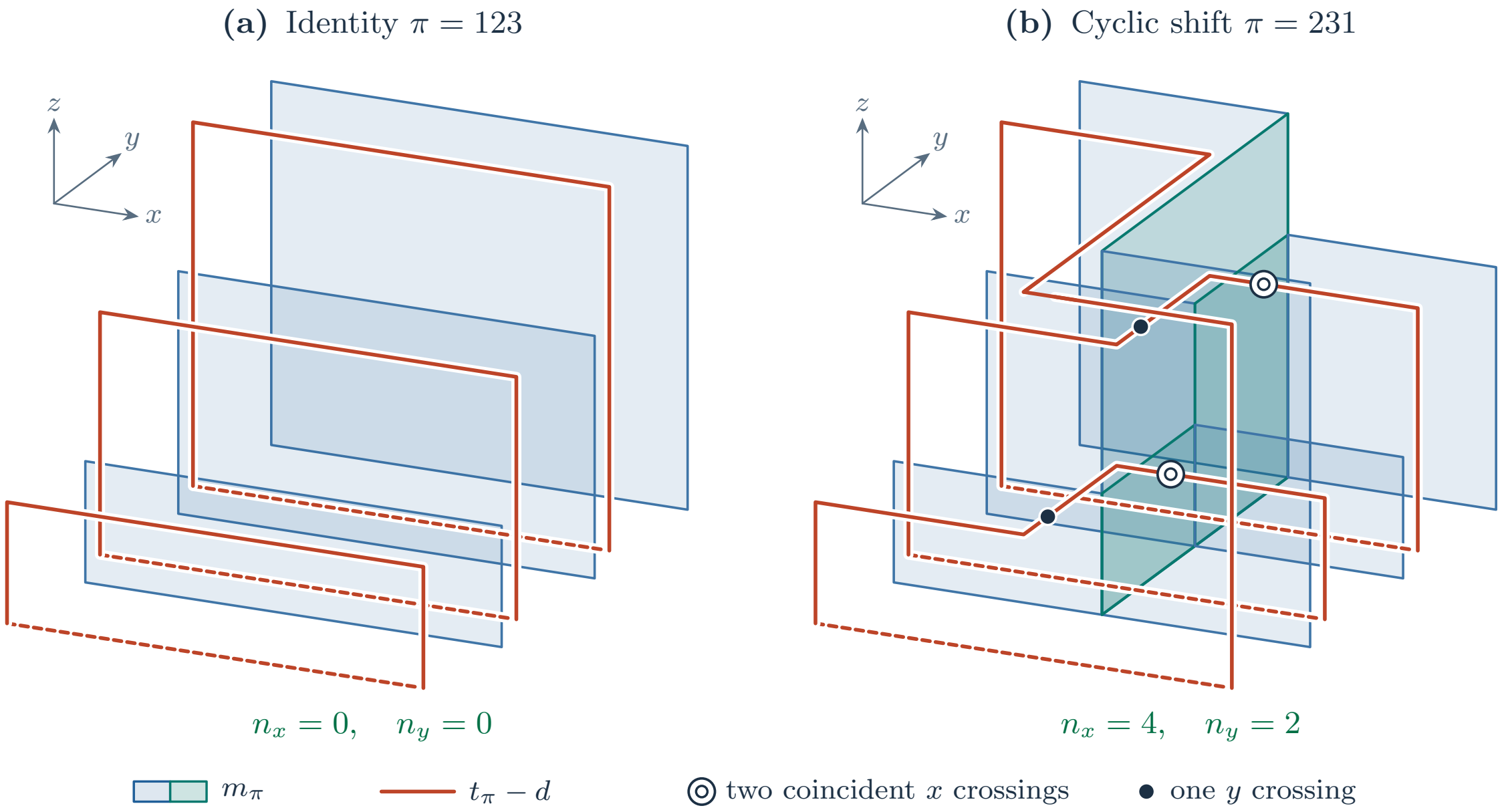

A translated segment of route $i$ can pierce a rectangle of route $k$ only if $k\ge i$. Put $j=\pi(i)$ and $l=\pi(k)$. The translated $x$ segment crosses the rectangle at $x=1$ (projected by $[(1,k,k),(1,l,k)]$) precisely when $\min(k,l)<j\le\max(k,l)$. The translated $y$ segment lies just to the left of $x=1$ and crosses the $x$ rectangle of route $k$ (projected by $[(0,k,k),(1,k,k)]$) precisely when $\min(i,j)\le k<\max(i,j)$. {Counting these two inequalities over $1\le i\le k\le3$ gives $n_x$ and $n_y$ in Table~\ref{tab:crossings}. The parity of $n_x+n_y$ is the inversion number of $\pi$ modulo two. In particular, $s_{t_\pi}=(-1)^{\fr(t_\pi)}=(-1)^{n_x+n_y}$ distinguishes the two triples.} Figure~\ref{fig:linking} shows the intersections for the two cycles in Fig.~\ref{fig:routes}.

\begin{table}[tb]
\caption{Intersection counts $n_x$ and $n_y$ for the displaced cycles and their spanning rectangles, and the resulting framing sign $s_{t_\pi}$. The three digits give $\pi(1)$, $\pi(2)$, and $\pi(3)$, respectively.}
\label{tab:crossings}
\begin{ruledtabular}
\begin{tabular}{ccrrc}
Parity & $\pi$ & $n_x$ & $n_y$ & $s_{t_\pi}$\\
\hline
Even & $123$ & 0 & 0 & $+1$\\
 & $231$ & 4 & 2 & $+1$\\
 & $312$ & 2 & 2 & $+1$\\
\hline
Odd & $132$ & 2 & 1 & $-1$\\
 & $213$ & 2 & 1 & $-1$\\
 & $321$ & 3 & 2 & $-1$
\end{tabular}
\end{ruledtabular}
\end{table}
As a first application, we show why a quasi-local Hamiltonian diagonal in the magnetic flux basis cannot generate $U_{\mathrm{framing}}$. Write the Hamiltonian as
\[
H(t)=\sum_X H_{X}(t,b|_X).
\]

Here $X$ is a finite region and $b|_X$ is the magnetic flux configuration in $X$. There is no uniform upper bound on the size of $X$. We impose the quasi-local condition by requiring
\[
\sup_{t,v}\sum_{X\ni v}\,\|H_X(t,\cdot)\|e^{\mu\operatorname{diam}_{xy}X}\le J,\qquad \operatorname{diam}_z X\le w
\]
where $v$ ranges over flux sites, $\mu>0$, $w$ is a positive integer, and $J<\infty$. The norm is the supremum over the local flux assignments $b|_X$. These constants are independent of the system size.

Consider the difference between the sums of the three even and the three odd phase angles caused by this Hamiltonian evolution. Every term of diameter at most $c{\mathcal L}$ cancels by the local resemblance condition. Every remaining contribution comes from a set $X$ that meets the union of the six cycles and satisfies $\operatorname{diam}_{xy}X>c\mathcal L-w$, since $\operatorname{diam}_z X\le w$. The union contains $O(\mathcal L)$ edges, and $e^{\mu w}$ is a fixed constant. Over a fixed time $T$ the difference is therefore bounded in magnitude by $O(TJ{ \mathcal L} e^{-\mu c{\mathcal L}})$. The signs in Table~\ref{tab:crossings} require $\pi$ modulo $2\pi$, which is impossible for sufficiently large ${ \mathcal L}$.

This argument does not exclude a state $\ket\psi$ satisfying Eq.~\eqref{eq:sharp-assumptions} and will not be used in the following proof.

\subsection{Preparing one boundary and erasing the work system}

In this subsection, we will obtain a circuit with every gate localized around the loop pattern by sweeping $t$ to a translated copy and applying the membrane operator on the resulting ribbon. This creates a second boundary excitation, which we transfer to an auxiliary copy of the qubits.

{ Use the same grid for all six cycles. Fix $k$ large enough that a vertex together with its adjacent half-bonds has diameter less than $c\mathcal L/2$. Take $\mathcal L$ to be a multiple of $k$ and subdivide the union of the six cycles at grid vertices of spacing $s=\mathcal L/k$. For each cycle $t=t_\pi$, the bit $n_e$ records whether bond $e$ is occupied. Translate the grid by $H=(h,h,h)$ and denote the translated cycle by $t'=t_\pi'$. Choose $h$ large compared with the fixed circuit interaction ranges and take $s\gg h$. Any two axis-parallel bonds have a coordinate constant on both. In that coordinate the grids differ by $h$ modulo $s$, so the two graphs are at least $h$ apart. We keep both graphs and their collars inside the contractible box, away from the periodic seams.}

Sweep $t_\pi$ to $t'_\pi$ by coordinate steps to obtain a membrane $m_H(t)$, whose boundary is $t_\pi+t_\pi'$. Each face of this ribbon depends only on the configuration of $t$ within a distance $O(h)$. Apply $U_{m_H(t)}$, then swap the sites in a fixed tube around the translated union of bonds with the corresponding sites of an auxiliary copy initialized in its product vacuum. Choose the tube wide enough to contain the excitation along $t'$. Denote the resulting circuit by $F_t$. It is a finite-depth circuit since $Z(m_H(t))$ is a product of disjoint $Z$ terms and conjugating it by $C$ will only increase the depth by a constant factor.

{ Let $m$ and $m'$ span $t$ and $t'$ in the box. The ribbon and $m+m'$ have the same boundary. Hence, up to a phase, the state before the swaps is $U_m U_{m'}|0\rangle$. For $p_i=|0_i\rangle\langle0_i|$, the commuting checks $U_m p_i U_m^\dagger$ have the unique common $+1$ state $|\eta_t\rangle$. Choose $h$ much larger than the check diameters and the tube widths. Checks meeting the original tube miss the swaps, and their expectations reduce to those of $p_i$ in $U_{m'}|0\rangle$, which are one by Eq.~\eqref{eq:eta-tube}. Outside the two tubes the ribbon state has pure input marginals, and the swaps replace the entire translated tube by vacuum. Every check disjoint from the original tube therefore sees the same marginal as in $|\eta_t\rangle$. Thus the original copy is a pure state and}
\begin{equation}\label{eq:boundary-preparation}
     F_t|0,0_{\mathrm{anc}}\rangle
    =e^{i\theta_t}|\eta_t\rangle\otimes|\chi_t\rangle_{\mathrm{anc}} .
\end{equation}

Put $V=C^\dagger U_{\mathrm{framing}}C$, $W_t=C^\dagger R_tC$, and write $\bar V=V\otimes I_{\mathrm{anc}}$. Equation~\eqref{eq:sharp-membrane} gives
%
\begin{equation}
  \begin{aligned}
    V|\eta_t\rangle
      &=C^\dagger U_{\mathrm{framing}}Z(m)\ket{\psi}\\
      &=\lambda s_t C^\dagger R_t Z(m)\ket{\psi}\\
      &=\lambda s_t W_t|\eta_t\rangle.
  \end{aligned}
  \label{eq:v-eta}
\end{equation}
Define
\begin{equation}
 K_t=F_t^\dagger(W_t^\dagger\otimes I_{\mathrm{anc}})
                 \bar V F_t\bar V^\dagger,
 \label{eq:kt-definition}
\end{equation}
which returns the input state with the framing sign,
\begin{equation}
    \begin{aligned}
        K_t|0,0_{\mathrm{anc}}\rangle&=F_t^\dagger(W_t^\dagger\otimes I_{\mathrm{anc}})
                 \bar V F_t\bar V^\dagger|0,0_{\mathrm{anc}}\rangle\\
                 &=e^{i\theta_t}\bar \lambda F_t^\dagger(W_t^\dagger\otimes I_{\mathrm{anc}})
                 \bar V\bigl(|\eta_t\rangle\otimes|\chi_t\rangle_{\mathrm{anc}}\bigr)\\
                 &=e^{i\theta_t}s_tF^\dagger_t\bigl(|\eta_t\rangle\otimes|\chi_t\rangle_{\mathrm{anc}}\bigr)\\
                 &=s_t|0,0_{\mathrm{anc}}\rangle.
    \end{aligned}
    \label{eq:sharp-return}
\end{equation}

The second equality follows from Eq.~\eqref{eq:sharp-assumptions} and $U_{\mathrm{framing}}^2=1$. The third equality follows from Eq.~\eqref{eq:v-eta}. The fourth equality follows from Eq.~\eqref{eq:boundary-preparation}. {The conjugate $\bar V F_t\bar V^\dagger$ is still a strict FDQC because the QCA $\bar V$ enlarges the support of each gate by a bounded distance. Gates from the same layer still commute and can be scheduled in a bounded number of disjoint groups by coloring the enlarged supports. Similarly, $W_t$ is a product of conjugated plaquette operators. Using the same coloring for every $t$ and inserting identity gates where appropriate gives a strict FDQC for $K_t$ in a fixed-width neighborhood of the common graph. Each gate depends only on the pattern of $t$ within a bounded distance.}

\subsection{An exact return fixes the six-loop phase product}
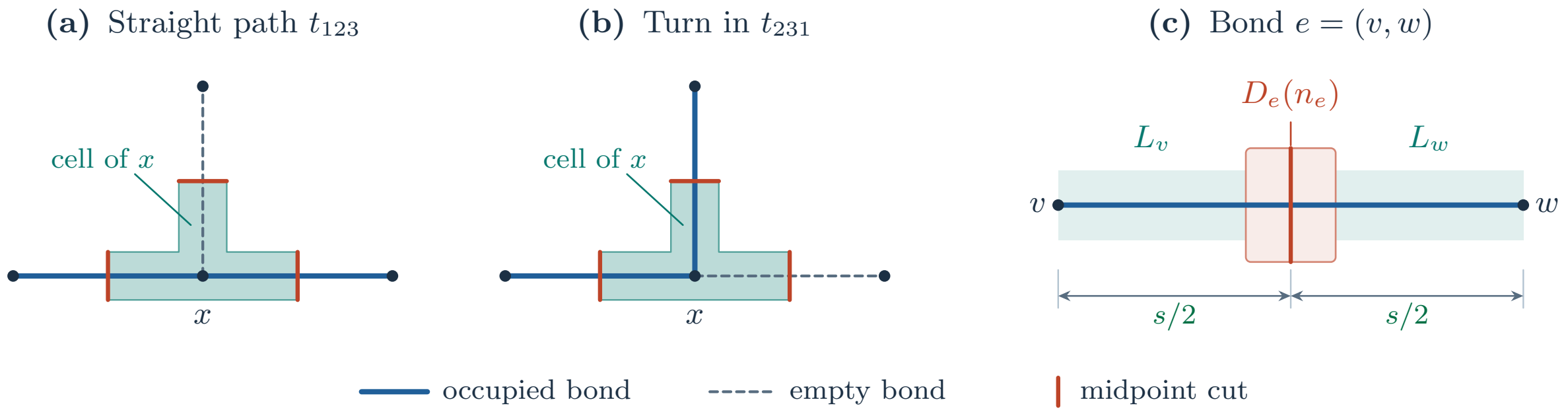
\begin{figure}[htbp]
\centering
\input{cuts.tex}
\caption{The same midpoint cuts (red ticks) apply to all six cycles. (a) and (b) Near $x=(1,1,1)$ in units of ${ \mathcal L}$, route 1 continues straight in $t_{123}$ and turns in $t_{231}$. The shaded cell of $x$ contains the same three half-bonds in both cases. (c) The two halves of $e$ belong to the cells of $v$ and $w$. The operator $D_e(n_e)$ acts in a collar of the cut.}
\label{fig:cuts}
\end{figure}

The exact return in Eq.~\eqref{eq:sharp-return} relates two partitions of the same state. { For all six cycles, cut each bond $e$ of the common graph} at its midpoint as in Fig.~\ref{fig:cuts}. Each remaining cell contains one vertex $x$ and its incident half-segments. Delete the gates crossing the cuts to obtain the product circuit $L=\bigotimes_x L_x$. Then moving { each deleted gate past the earlier retained layers to act on the input} gives
\[
 K_t=\Big(\bigotimes_x L_x\Big)\prod_e D_e(n_e),
\]
{ where $D_e(n_e)$ collects the displaced gates at the cut of $e$ in their original relative order. Conjugation by earlier layers broadens their supports by a bounded amount. For large $s$ the resulting collars are disjoint and far from the vertices, so only the bit $n_e$ enters $D_e$. Each vertex cell, including the neighborhoods that determine its gates, still has diameter below $c\mathcal L$.}

Consider the state produced by $\prod_e D_e(n_e)$ on a product state,
\[
\prod_e D_e(n_e)|0,0_{\mathrm{anc}}\rangle=\bigl(\bigotimes_e |\beta_e(n_e)\rangle\bigr)\otimes |0,0_{\mathrm{anc}}\rangle_{\text{else}}.
\]

By Eq.~\eqref{eq:sharp-return} the same state is $s_t L^\dagger|0,0_{\mathrm{anc}}\rangle$, a product of pure states over vertex cells. Hence each collar state $\ket{\beta_e(n_e)}$ must factor into one state on each side of the cut. For a bond $e=(v,w)$,
\[
{ |\beta_e(n_e)\rangle=h_e(n_e)\,|\beta_{e,v}(n_e)\rangle\otimes |\beta_{e,w}(n_e)\rangle.}
\]
{ For each $(e,n_e)$ choose the two normalized factors once for all six cycles and absorb the remaining phase into $h_e(n_e)$. Let $|\xi_x\rangle$ be the product of the factors at $x$ and the untouched input states in its cell. We have
\[
\prod_e D_e(n_e)|0,0_{\mathrm{anc}}\rangle=\left(\prod_e h_e(n_e)\right)\bigotimes_x\ket{\xi_x}.
\]

The exact return implies that $L_x|\xi_x\rangle$ equals the cell input $|0_x\rangle$ up to a phase $f_x(t|_x)$. Both $L_x$ and $|\xi_x\rangle$ are fixed by the local pattern $t|_x$. Multiplying the phases gives}
\begin{equation}
 s_t=\prod_x f_x(t|_x)\prod_e h_e(n_e).
 \label{eq:sharp-cut}
\end{equation}

Apply Eq.~\eqref{eq:sharp-cut} to the six cycles $t_\pi$ in Table~\ref{tab:crossings}. Each cell can only read $t|_x$ and each collar can only read $n_e$. For sufficiently large ${ \mathcal L}$, the local resemblance condition gives
\[
 \prod_{\pi\ {\rm even}}s_{t_\pi}
   =\prod_{\pi\ {\rm odd}}s_{t_\pi}.
\]
The table gives $+1$ on the left and $-1$ on the right. This contradiction proves the theorem for a large enough torus. On the infinite lattice all membrane identities involve finite supports, so the same argument applies with $\lambda=1$.

The theorem then forces a strict SRE eigenstate of $U_{\mathrm{framing}}$ to have
\begin{equation}
    \exists v,\quad \langle A_v\rangle ^2<1 .\label{eq:star-fluctuation}
\end{equation}
For a quasi-local preparation with tails, however, the effect of the loop excitation on a distant marginal may have exponentially small residual terms, so Eq.~\eqref{eq:eta-tube} need not hold exactly. It remains unclear whether a symmetric state of $U_{\mathrm{framing}}$ prepared by a quasi-local circuit must satisfy Eq.~\eqref{eq:star-fluctuation}.

\section{Conclusion and outlook}

On sufficiently large three-tori with even vertical period, we have constructed a bosonic evolution that prepares the three-fermion Walker--Wang ground state exactly from a product state in a time bounded independently of system size. The preparation also can be extended to the infinite lattice. The Chern-insulator pump returns the fermions to the vacuum and leaves a phase $e^{i\Theta[a]}$ and we construct an integer lift of framing parity $Q[a]$. $-\pi Q[a]$ and $\Theta[a]$ have identical gauge variations as real numbers. The quasi-local correction generated by $-\pi Q[a]-\Theta[a]$ thus preserves Gauss law throughout the evolution and converts the pump phase into $(-1)^{\fr(\delta a)}$. After bosonization and borrowing, the evolution agrees with the framing unitary on the entire charge-free sector, $U'_0P_+=U_{\mathrm{framing}}P_+$. Finally, applying the controlled strings prepares the state on the two original lattices without ancillas.

The proposed classification of bosonic invertible phases in three spatial dimensions predicts a trivial phase in the absence of symmetry. As Kwan, Long, and Haah emphasize~\cite{KwanLongHaah3f}, the nontriviality of the known QCA disentangler raises the question of how the three-fermion Walker--Wang state realizes this prediction. Our construction gives a microscopic answer for this state. Conjugating a gapped product Hamiltonian by the preparation evolution yields a uniformly gapped path of quasi-local Hamiltonians whose final ground state is the Walker--Wang state.

One can ask whether a strict FDQC can prepare the three-fermion Walker--Wang state. If such a circuit exists, let $W=D(U_{\mathrm{framing}}\otimes I)$ be the QCA that prepares this state from $|\Omega_1,\Omega_2\rangle$. If a strict FDQC $C_{\rm prep}$ prepares the same state from the same product input, then $C_{\rm prep}^\dagger W$ fixes that input up to a phase. This would give a representative of the nontrivial three-fermion QCA class that fixes a product state.

More generally, consider the map that sends a QCA modulo strict FDQCs and shifts to the phase of the state it creates from a product input~\cite{2025CGT,KwanLongHaah3f}. The choice of product input is immaterial because conjugating an on-site change of basis by a QCA gives a strict FDQC. Our result places the three-fermion class in the kernel when states are identified under bounded-time quasi-local evolution. Whether it belongs to the kernel under strict FDQC equivalence remains open. The chiral $\mathbb Z_p$ QCAs studied by Yang~\cite{YangChiralQCA} remain nontrivial under stabilization and shifts for every odd prime $p$. Already for $p=3$, one can ask whether their action on a product input admits a quasi-local preparation. A further question is whether one can determine the full kernel of this map.

For the fixed representative $U_{\mathrm{framing}}$, we also proved that on sufficiently large tori every eigenstate prepared with fixed circuit depth and gate range has $\operatorname{Var}(A_v)>0$ at some vertex. Hence a strict SRE eigenstate of $U_{\mathrm{framing}}$, protected by the 1-form symmetry implemented by closed magnetic membranes can not exist. It remains open whether a strict SRE eigenstate exists when the charges are allowed to fluctuate.

The bounded vertical reach of the evolution also makes it possible to test a prediction of Fidkowski, Haah, and Hastings~\cite{FHH2020}. They argued that truncating a disentangler of the three-fermion ground state would leave a chiral boundary with $c_-=\pm4$. In our construction, a horizontal cut confines the interface between the Walker--Wang state and the product state to a slab of fixed thickness. A further question is whether one can extract the chiral response of this interface from the transported band after imposing Gauss law and bosonizing the fermions.

\begin{acknowledgments}
We thank Bowen Yang, Nathanan Tantivasadakarn, Ryan Thorngren, Xie Chen, and Yu-An Chen for helpful discussions of the paper's content.
\end{acknowledgments}

\section*{AI use disclosure}
OpenAI Codex assisted in developing and checking derivations, in writing the programs for the finite-lattice and crossing-count tests, and in drafting and revising the manuscript.

\appendix

\section{Lattice flux, framing, and characteristic classes}
\label{app:lattice-topology}
This appendix briefly introduces the topological concepts used in the main text, including chains, cochains, framing, the cup product, the geometric realization of a simplicial set, and three characteristic classes. We also derive Eqs.~\eqref{eq:cube-cup} and~\eqref{variation}.
\subsection{Chains, cochains, and duality}
In the lattice decompositions used here, an \emph{$n$-cell} is a piece homeomorphic to a closed $n$-ball, with boundary made up of lower-dimensional cells. An \emph{$n$-simplex} is the convex hull of $n+1$ affinely independent vertices. For example, a diagonal divides a square plaquette (a 2-cell) into two triangles (2-simplices). Similarly, the construction in Sec.~\ref{sec:cubic} divides each cubic 3-cell into six 3-simplices (tetrahedra).

An $n$-chain is a formal sum of lattice $n$-cells, and an $n$-cochain assigns a value to each $n$-cell. The groups of $n$-chains and $n$-cochains on a cellulated manifold $X$ with coefficient group $A$ are denoted by $C_n(X;A)$ and $C^n(X;A)$, respectively.

The boundary map $\partial$ takes a formal sum of $n$-cells to the sum of their boundary $(n-1)$-cells. The coboundary $\delta$ takes an $n$-cochain $a$ to an $(n+1)$-cochain obtained by summing $a$ over the boundary of each $(n+1)$-cell. Thus, { for any integral $(n+1)$-chain $c$, with incidence signs determined by cell orientations,}
\begin{equation}
    \label{eq:boundary-pairing}
    (\delta a)(c)=a(\partial c),\quad a\in C^n(X;A),\quad c\in C_{n+1}(X;\mathbb Z).
\end{equation}
An important identity of these two maps is that their squares vanish,
\begin{equation}\label{eq:boundary-square}
    \partial^2=0,\qquad \delta^2=0.
\end{equation}

A cycle is a chain whose boundary vanishes, and we use $Z_n(X;A)$ to represent the $A$-valued cycle group on $X$. Here $A$ is an Abelian group.
\[
\forall u\in Z_n(X;A),\quad \partial u=0.
\]

A boundary is a chain in the image of the boundary map, and we use $B_n(X;A)$ to represent the $A$-valued boundary group on $X$.
\[
\forall u\in B_n(X;A),\quad \exists v:\quad \partial v=u.
\]

Similarly, cocycles and coboundaries can be defined in the same way. We use $Z^n(X;A)$ and $B^n(X;A)$ to represent those groups.
\[
    \begin{aligned}
        &\forall u\in Z^n(X;A),\quad \delta u=0,\\
        &\forall u\in B^n(X;A),\quad \exists v:\quad \delta v=u.
    \end{aligned}
\]
Equation~\eqref{eq:boundary-square} shows that all boundaries are cycles and all coboundaries are cocycles, but a cycle or a cocycle may not be a boundary or a coboundary. We use homology and cohomology groups $H_n(X;A)$ and $H^n(X;A)$ to denote the respective quotient groups
\[
H_n(X;A)=Z_n(X;A)/B_n(X;A),\qquad H^n(X;A)=Z^n(X;A)/B^n(X;A).
\]

For a three-dimensional manifold equipped with a triangulation or cubic cellulation, the vertices, edges, faces, and three-dimensional cells are 0-, 1-, 2-, and 3-cells, respectively. In this paper, we work with $\mathbb Z_2$ coefficients unless otherwise specified. The flux $b_p$, given by the coboundary of $a$, can then be written as
\[
  b_p=(\delta a)(p)=\sum_{e\subset\partial p}a_e\pmod 2.
\]

\begin{figure}[htbp]
\centering
\input{stokes.tex}
\caption{Lattice Stokes theorem over $\mathbb Z_2$. (a) Both $p$ and $q$ contribute $a_e$ on their shared edge $e$. (b) Interior edges (dashed) cancel in pairs. Each edge of $\partial S$ (solid blue) contributes once.}
\label{fig:stokes}
\end{figure}
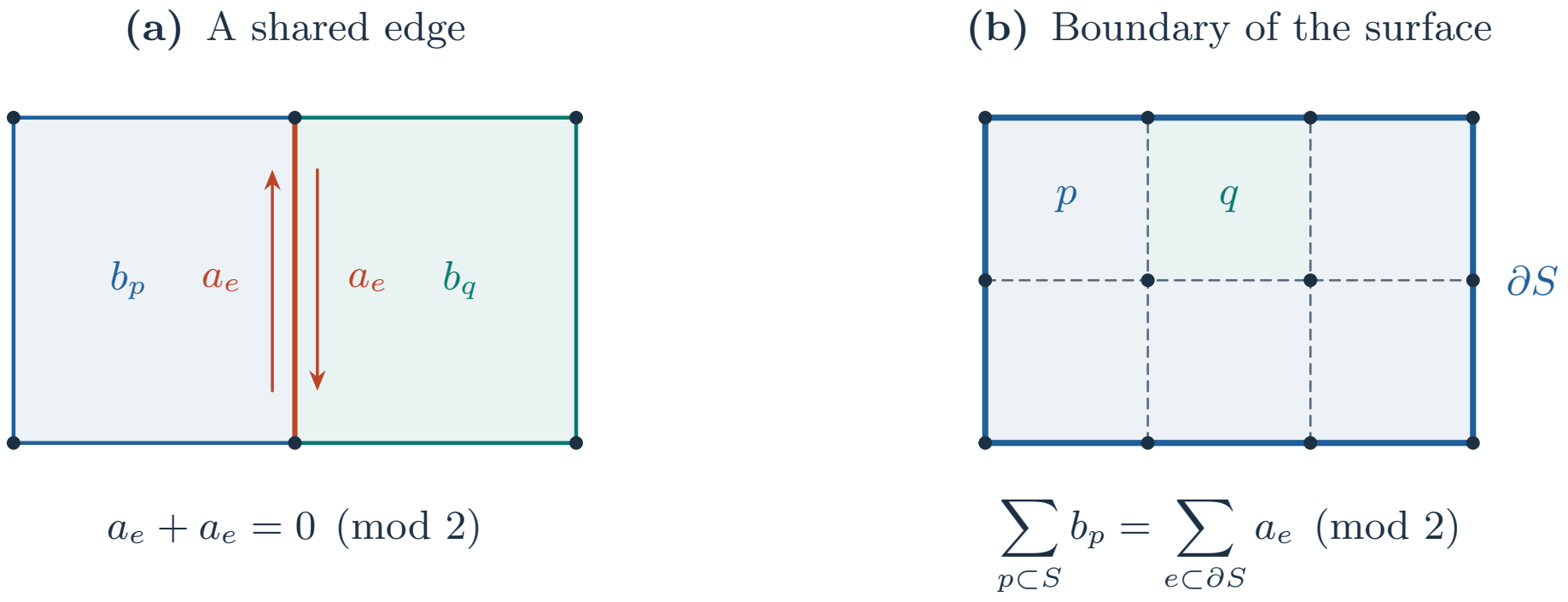

An example of Eq.~\eqref{eq:boundary-pairing} is the lattice Stokes theorem~\cite[Secs.~2.1 and 3.1]{HatcherAT}. For a surface made of many plaquettes, each interior edge occurs twice and hence cancels, so the total flux through the surface is the sum of $a_e$ around its boundary (Fig.~\ref{fig:stokes}).

On a $d$-dimensional triangulation or cubic lattice, we can define the dual lattice. Each $n$-cell on the lattice corresponds to a unique dual $(d-n)$-cell. This correspondence gives a geometric realization of Poincar\'e duality at the chain level. For example, on a three-dimensional cubic lattice, each edge pierces a dual square and each plaquette is pierced by a dual edge. A three-dimensional cell and the vertex at its center are dual to each other. For a cochain, selecting the dual cell wherever it is one gives its Poincar\'e dual, denoted by $\mathrm{PD}$. The Poincar\'e dual of a chain can also be defined in the same way. Poincar\'e duality interchanges the boundary and coboundary operators,
\[
  \mathrm{PD}\,\partial=\delta\,\mathrm{PD},\qquad \mathrm{PD}\,\delta=\partial\,\mathrm{PD}.
\]
As an example, in Sec.~\ref{sec:strategy} the spanning surface is the Poincar\'e dual of the gauge potential $a$ and the flux loop is the dual of $b=\delta a$,
\begin{equation}\label{eq:dual-surface}
\Sigma=\mathrm{PD}(a),\qquad L=\gamma_b=\mathrm{PD}(b)=\partial\Sigma .
\end{equation}

\subsection{Linking and framing}\label{app:linking-framing}
For two disjoint null-homologous loops $L_1$ and $L_2$ in $M$, the mod-two linking number is the parity of the number of times one loop pierces a surface spanning the other.
\[
\lk_2(L_1,L_2)=\#(\Sigma_1\cap L_2)\pmod 2,
 \qquad \partial\Sigma_1=L_1 .
\]

However, if we wish to define self-linking, we must choose a framing to specify how to displace a loop $L$ to a nearby copy $L'$ first. Its mod-two self-linking number is
\[
 \fr(L)=\lk_2(L,L')=\#(\Sigma\cap L')\pmod 2,
 \qquad \partial\Sigma=L .
\]

\begin{figure}[htbp]
\centering
\input{framing.tex}
\caption{(a) A once-twisted push-off $L'$ of $L$ pierces the spanning disk $\Sigma$ at the marked point. The dashed part lies below the plane of the disk. (b) The closed sheet $S$ intersects the spanning surface $\Sigma_2$ along an arc and a closed curve. The arc has two endpoints on $L_2$, while the closed curve has none.}
\label{fig:app-framing}
\end{figure}
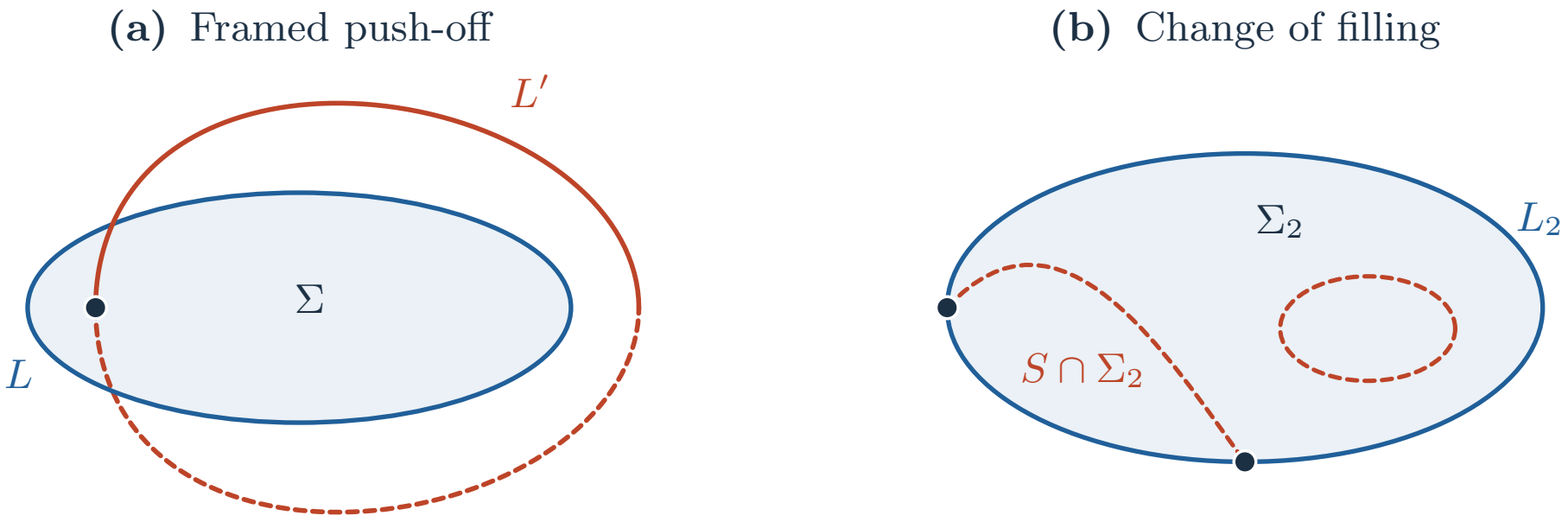

The self-linking number may depend on this choice. For example, a copy of a circle in a plane displaced perpendicular to the plane misses the spanning disk and gives zero. However, if the displacement direction makes one full twist along the circle as in Fig.~\ref{fig:app-framing}(a), the copy pierces the disk once and gives one.

In Sec.~\ref{sec:strategy}, the framing convention chosen is \emph{blackboard framing}, which fixes the displaced copy to be $L'=L-d$, where $d=(\hat x+\hat y+\hat z)/2$ in lattice units~\cite[Sec.~IV]{FH}.

The ambiguity in the choice of spanning surface does not affect the linking number. To see why this leaves the answer unchanged even on a torus, assume the spanning surface of $L_1$ is changed by a closed surface $S$, and take a surface $\Sigma_2$ with $\partial \Sigma_2=L_2$. The intersection between $S$ and $\Sigma_2$ is a curve (or a collection of curves). These curves are either closed or have two endpoints on $L_2$, as in Fig.~\ref{fig:app-framing}(b). These endpoints correspond to the extra intersections introduced by $S$, and they cancel in pairs. In particular, two potentials with the same flux give the same framing sign, even if they have different holonomies around the torus.

\subsection{The cup product}
\label{app:cup-product}
\begin{figure}[htbp]
\centering
\input{orders.tex}
\caption{Vertex orderings on two tetrahedra sharing the shaded face $ABC$. The solid and dashed arrows indicate the orders induced on $AB$ by the upper and lower tetrahedra, respectively. (a) Both induce $[A,B,C]$ on the common face. (b) The lower tetrahedron induces $[B,A,C]$, reversing the order on $AB$.}
\label{fig:app-orders}
\end{figure}
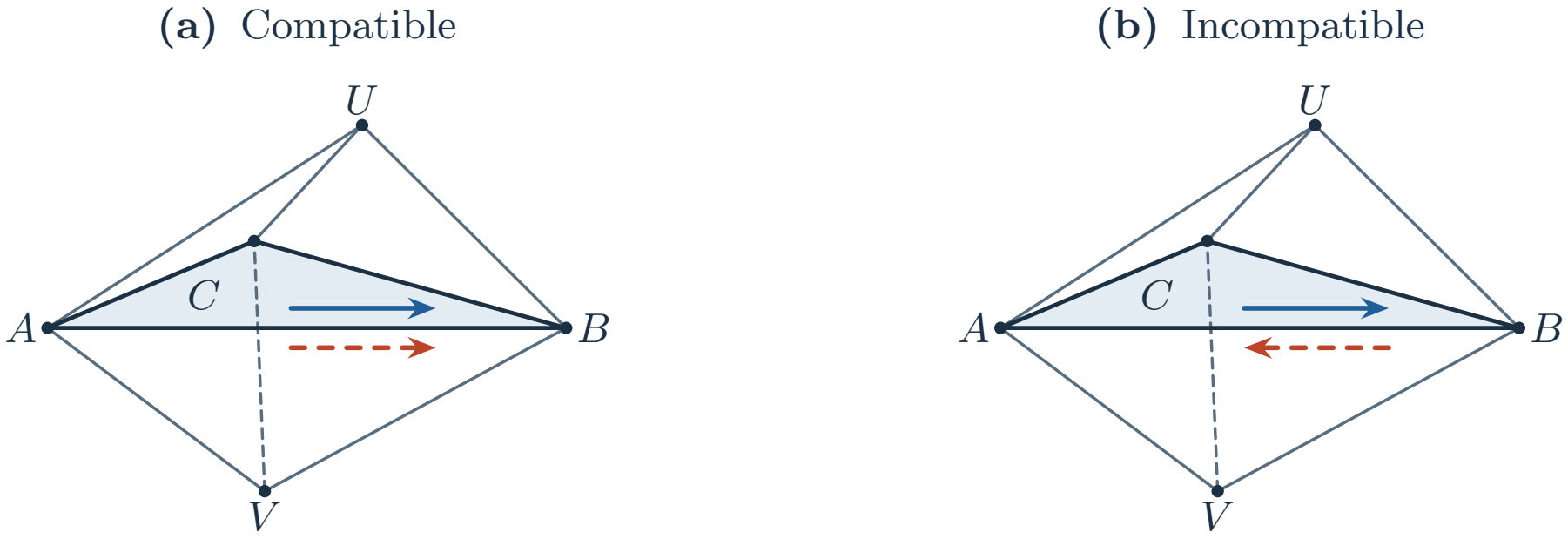

The cup product is an operation that combines a $p$-cochain $u$ and a $q$-cochain $v$ into a $(p+q)$-cochain. On a triangulation, first order the vertices of each simplex so that the two orders on any shared face agree. Examples are shown in Fig.~\ref{fig:app-orders}. The cup product can then be defined by the action of $u\smile v$ on a $(p+q)$-simplex~\cite[App.~A.1]{ChenHsin},
\[
 (u\smile v)([v_0,\ldots,v_{p+q}])
 =u([v_0,\ldots,v_p])\,v([v_p,\ldots,v_{p+q}]).
\]

For example, on a tetrahedron $[0123]$ take $a_{01}=a_{12}=1$ and all other edge bits zero. The face $[123]$ then has flux $b_{123}=a_{12}+a_{23}+a_{13}=1$. This tetrahedron contributes $(a\smile b)([0123])=a_{01}b_{123}=1$.

\begin{figure}[htbp]
\centering
\input{cup.tex}
\caption{(a) Cup products on the tetrahedra $[EDYO]$ and $[EDZO]$. The fluxes $b_1=b(DYO)$ and $b_2=b(DZO)$ both multiply the edge bit $a_{ED}$. (b) Translation by $d$ brings the dotted flux edge onto $ED$. The dot marks the intersection with the dual square $\mathrm{PD}(ED)$, giving the same contribution $a_{ED}(b_1+b_2)$ modulo two.}
\label{fig:app-cup}
\end{figure}
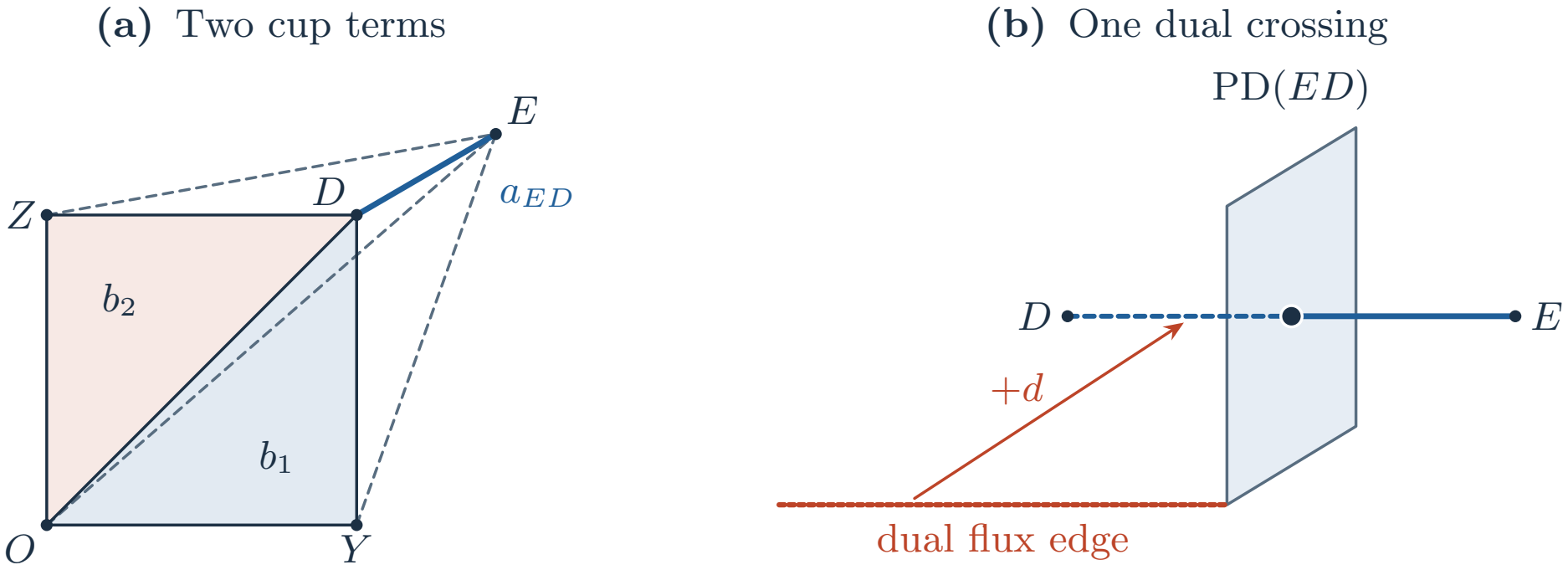

To interpret the product $a\smile \delta a$ on a cube, consider the two tetrahedra in Fig.~\ref{fig:app-cup}(a). They share the first edge $ED$, and their last faces tile one square. The sum of the two triangle fluxes $b_1$ and $b_2$ counts their common edge $DO$ twice. Its contributions cancel, leaving exactly the flux through the square. The combined contribution of $a\smile \delta a$ on tetrahedra $[EDYO]$ and $[EDZO]$ is $a_{ED}(b_1+b_2)$. On the other hand, translating the dual flux edge of the square $DYOZ$ by $d$ moves it onto $ED$, where it pierces the dual square of $ED$. Thus, the self-linking contribution on $ED$ equals the value of $a\smile \delta a$ on $[EDYO]+[EDZO]$. One can verify that in all three directions and all cubes, this correspondence gives
\[
\int_M a\smile \delta a
=\#\bigl(\mathrm{PD}(a)\cap (\mathrm{PD}(\delta a)+d)\bigr)
=\#\bigl(\Sigma\cap (L+d)\bigr)
=\lk_2(L,L+d)\pmod 2.
\]
The second equality follows from Eq.~\eqref{eq:dual-surface}. Translating both loops by $-d$ and exchanging the two loops gives $\lk_2(L,L+d)=\lk_2(L,L-d)$. This yields the formula used in Eq.~\eqref{eq:cube-cup},
\[
  \int_M a\smile\delta a=\fr(\delta a)\pmod 2 .
\]
Here $\int_M$ means the sum over all tetrahedra of $M$.

\subsection{The label space}\label{app: label}

We denote the set of allowed $\mathbb Z_2$-valued labels of a cocycle on the standard $n$-simplex $\Delta^n$ by $K_n=Z^2(\Delta^n;\mathbb Z_2)$. Restricting a label to a face gives a label in one lower dimension.

The collection $K_\bullet=\{K_n\}_{n\geq 0}$ forms a simplicial set. Its geometric realization is a topological space obtained by assigning a geometric simplex to each allowed labeling in $K_n$ and gluing these simplices according to their labels.

More explicitly, the geometric $n$-simplex is the set of points specified by barycentric coordinates
\[
  |\Delta^n|
  =\left\{(t_0,\ldots,t_n)\in\mathbb{R}^{n+1}
  \,\middle|\,
  t_i\geq 0,\quad \sum_{i=0}^n t_i=1\right\}.
\]
For each $\beta\in K_n$, take a separate copy of $|\Delta^n|$ labeled by $\beta$. The face opposite vertex $i$ is specified by $t_i=0$. Restricting $\beta$ to this face (a copy of $\Delta^{n-1}$) gives an element $d_i\beta\in K_{n-1}$. We identify this face with the geometric simplex labeled by $d_i\beta$, preserving the vertex ordering. In particular, two tetrahedra whose faces carry the same label are glued along those faces.

There is also an identification associated with degenerate simplices. A degenerate simplex is obtained from a lower-dimensional simplex by repeating a vertex. The labels are inherited from the original simplex, with any triangle that collapses to an edge or a vertex assigned zero. We further identify each degenerate simplex with the lower-dimensional simplex from which it was obtained. Geometrically, the two repeated vertices are identified by adding their barycentric coordinates.

For example, $K_0$ and $K_1$ each contain a single trivial element, since vertices and edges carry no triangle labels. The unique edge is degenerate and collapses to the unique vertex. There are two elements in $K_2$, corresponding to the two possible values of the triangle bit. The triangle labeled zero is degenerate, whereas the triangle labeled one has its entire boundary identified with the unique vertex. The two-skeleton of the resulting space is therefore
\[
  |\Delta^2|/\partial|\Delta^2|\simeq S^2.
\]

In dimension three, there are eight allowed labelings of a tetrahedron, since its four triangle bits obey one parity constraint. Each face is attached to the triangle specified by its bit. In the face order $(012,013,023,123)$, the zero labeling and the three degeneracies of the nonzero triangle give $0000$, $0011$, $0110$, and $1100$. The four nondegenerate labelings are therefore $0101$, $1001$, $1010$, and $1111$. The same construction extends to higher dimensions.

The resulting space is called the geometric realization $|K_\bullet|$ of the simplicial set. It has one $n$-cell for each nondegenerate element of $K_n$. Since our construction involves simplices of dimension at most four, we retain only its four-skeleton in Sec.~\ref{sec:integer},
\[
  K=|K_\bullet|^{(4)}.
\]

On $K$ we can define a 2-cochain $\omega\in C^2(K;\mathbb{Z}_2)$ by sending each triangle to its label.

The cone $CM$ is obtained by joining the spatial lattice $M$ to a single new vertex $\ast$. For example, the cone on the tetrahedron $[0123]$ is the four-simplex $[\ast0123]$. Extend $a$ to an edge field $\widetilde a$ on the cone by giving each new radial edge the value zero. Summing around the two types of triangles gives
\[
 (\delta\widetilde a)([\ast ij])=a_{ij},\qquad
 (\delta\widetilde a)([ijk])=b_{ijk} .
\]
These triangle bits form a cocycle since $\delta^2=0$. Sending each simplex of $CM$ to the label given by its bits defines $F_a:CM\to K$. Thus $F_a^*\omega=\delta\widetilde a$ on the cone. On its base the map depends only on $b$, and the same statement reads $F_b^*\omega=b$.

\subsection{Characteristic classes}

A vector bundle is locally trivial by definition, but its local trivializations may fit together in a topologically nontrivial way. For example, although one can always choose a continuous frame on a sufficiently small neighborhood, it may be impossible to extend this choice to a continuous frame over the entire base space. Characteristic classes provide a systematic way to characterize such global topological properties of vector bundles.

More precisely, a characteristic class assigns to a vector bundle $V\to X$ a cohomology class
\[
  \kappa(V)\in H^k(X;A),
\]
where the degree $k$ and the coefficient group $A$ depend on the particular characteristic class. This assignment depends only on the isomorphism class of the bundle and is natural under pullback, i.e.,
\[
  \kappa(f^*V)=f^*\kappa(V)
\]
for any continuous map $f:Y\to X$.

In this appendix, we introduce three characteristic classes used in the main text: the second Stiefel--Whitney
class $w_2$, the second Chern class $c_2$, and the first Pontryagin class $p_1$. We construct their cocycle representatives and explain why their cohomology classes are independent of the auxiliary choices involved in the construction.

\subsubsection{Transition functions.}
Equip an oriented vector bundle $V\to X$ of rank $n$ with a fiber metric. Choose a good open cover $\{U_i\}$, meaning that all nonempty finite intersections are contractible. On each $U_i$ we choose an oriented orthonormal frame in the real case or a unitary frame compatible with the chosen determinant trivialization in the $SU(n)$ case, which identifies $V|_{U_i}$ with $U_i\times\mathbb R^n$ (for a real vector bundle) or $U_i\times\mathbb C^n$ (for a complex vector bundle). The coordinates of a vector in two such frames can differ by a change of basis, so they satisfy $v_i=g_{ij}v_j$, where the transition function is
\[
  g_{ij}:U_i\cap U_j\to SO(n) \qquad\text{or}\qquad g_{ij}:U_i\cap U_j\to SU(n).
\]
On a triple overlap, changing coordinates from $k$ to $j$ and then to $i$ gives $g_{ij}g_{jk}=g_{ik}$.

\subsubsection{The second Stiefel--Whitney class.}\label{app: 2SW}
Each element in $SO(3)$ has two lifts to $SU(2)$ acting on a two-component spinor. Since $U_i\cap U_j$ is contractible, we can choose a continuous lift $\widetilde g_{ij}$ with $\widetilde g_{ji}=\widetilde g_{ij}^{-1}$. On a triple overlap the two ways of transforming a spinor can differ by a sign~\cite[Sec.~2.2]{DaiDirac2015},
\[
  \widetilde g_{ij}\widetilde g_{jk}
  =(-1)^{\nu_{ijk}}\widetilde g_{ik},
  \qquad \nu_{ijk}\in\mathbb Z_2 .
\]
These signs define a \v{C}ech two-cochain $\nu$. Comparing the two bracketings of $\widetilde g_{ij}\widetilde g_{jk}\widetilde g_{kl}$ on a quadruple overlap gives
\[
  \nu_{ijk}+\nu_{ikl}=\nu_{jkl}+\nu_{ijl}\pmod 2,
  \qquad\text{hence}\qquad (\delta\nu)_{ijkl}=0 .
\]
For the cover by open vertex stars (which means $U_i$ is the union of the interiors of all simplices containing $v_i$ as a vertex), $\nu_{ijk}$ is a bit on a triangle and the four bits on each tetrahedron sum to zero.

The choice of covering will not affect the cohomology class of $\nu$. Compare two covers $\{U_i\}$ and $\{U_i'\}$ on a common good refinement $\{W_\alpha\}$, with each $W_\alpha$ contained in one patch of each cover,
\[
W_\alpha\subset U_{i(\alpha)}\cap U'_{j(\alpha)}.
\]
The two frames on $W_\alpha$ differ by a rotation $r_\alpha$ with lift $\widetilde r_\alpha$. The lifted transition functions then satisfy
\[
  \widetilde g'_{j(\alpha) j(\beta)}
  =(-1)^{\lambda_{\alpha \beta}}\widetilde r_\alpha^{-1}
    \widetilde g_{i(\alpha) i(\beta)}\widetilde r_\beta ,
  \qquad \lambda_{\alpha \beta}\in\mathbb Z_2 .
\]
In the product around a triple overlap the intermediate rotations cancel, leaving
\[
  \nu'_{j(\alpha)j(\beta)j(\gamma)}-\nu_{i(\alpha)i(\beta)i(\gamma)}
  =\lambda_{\alpha \beta}+\lambda_{\beta\gamma}+\lambda_{\gamma\alpha}
  =(\delta\lambda)_{\alpha\beta\gamma}\pmod 2 .
\]
Thus the cohomology class $w_2(V)=[\nu]\in H^2(X;\mathbb Z_2)$ is independent of the cover, frames, and lifts. It vanishes precisely when the lifts can be chosen to satisfy $\widetilde g_{ij}\widetilde g_{jk}=\widetilde g_{ik}$ on every triple overlap, i.e., a global lift of $g_{ij}$ to $SU(2)$ exists.

For example, glue two trivial three-plane bundles over the hemispheres of $S^2$ by a rotation through the azimuthal angle $\phi$ about a fixed axis. A lift starting at $I$ ends at $-I$ after one turn. Thus $\langle w_2(V),[S^2]\rangle=1$.

Since $w_2(V)=[\omega]$ is nonvanishing, $V$ does not admit a spin lift over $K$. However, on $M$ we have
\[
F^*_b([\omega])=[b]=[\delta a]=0.
\]
Thus $F_b^*V$ admits a spin lift on $M$. On each cone the pulled-back three-plane bundle is trivial because $CM$ is contractible. Gluing the two trivial spinor bundles by the lift $h$ along $M$ gives the bundle $E$ on $\Sigma M$ used in Sec.~\ref{sec:connection}.

The \emph{clutching construction} used in Section~\ref{sec:connection} builds an oriented three-plane bundle $W\to S^2$ by gluing trivial bundles over the two hemispheres along the equator via a \emph{clutching loop} $g:S^1\to SO(3)$ whose homotopy class satisfies $[g]=\langle w_2(W),[S^2]\rangle\in\mathbb Z_2$~\cite[Props.~1.14 and~3.21]{HatcherVB}.

\subsubsection{The second Chern class.}
The unit vectors in a Hermitian vector bundle $E\to X$ of complex rank two form a sphere $S^3\subset\mathbb C^2$ in each fiber. Since $\pi_j(S^3)=0$ for $j=0,1,2$, a choice of unit vectors at the vertices extends over the edges, triangles, and tetrahedra to a unit section $s$ on $X^{(3)}$.

In a unitary frame over an oriented four-simplex $\sigma$, the boundary values give a map $s_\sigma:\partial\sigma\simeq S^3\to S^3$. The section extends over $\sigma$ precisely when this map has degree zero. We assign to $\sigma$ the integer
\[
  n_s(\sigma)=\deg(s_\sigma)
  =\big\langle u,(s_\sigma)_*\partial\sigma\big\rangle ,
\]
where $u$ is an integral three-cocycle on $S^3$ oriented as the boundary of the unit ball in $\mathbb C^2$, satisfying $\langle u,[S^3]\rangle=1$. A continuous frame change over $\sigma$ is homotopic to a constant unitary matrix and hence preserves the degree.

To check the cocycle condition for $n_s$, choose a frame over a five-simplex $\rho$ and use it on all faces $\partial_i\rho$. Each tetrahedron occurs twice with opposite orientations, giving
\[
  (\delta n_s)(\rho)
  =\sum_{i=0}^{5}(-1)^i
    \big\langle u,s_*\partial(\partial_i\rho)\big\rangle
  =\big\langle u,s_*\partial^2\rho\big\rangle=0.
\]
In four dimensions closure is automatic, but comparing two sections
involves a five-dimensional prism.

To compare $s_0$ and $s_1$ for two different sections, pull $E$ back to $I\times X$, with $I=[0,1]$. Extend the two end sections to a unit section $S$ on the three-skeleton of the product cellulation. For a tetrahedron $\tau$ in $X$, set $m(\tau)=n_S(I\times\tau)$. With $I$ oriented from $0$ to $1$, the prism boundary gives
\[
  0=n_S\bigl(\partial(I\times\sigma)\bigr)
   =n_{s_1}(\sigma)-n_{s_0}(\sigma)-m(\partial\sigma).
\]
Thus $n_{s_1}-n_{s_0}$ is a coboundary. For complex rank two this obstruction defines the second Chern class~\cite{MilnorStasheff1974,HatcherVB},
\[
  c_2(E)=[n_s]\in H^4(X;\mathbb Z).
\]
Extending $s$ to a subdivided three-skeleton likewise preserves the sum of degrees on each original four-simplex by cancellation of internal faces, so the Chern class is independent of the triangulation.

\subsubsection{The first Pontryagin class.}
Allowing complex coordinates in the fibers of $V$ with the same transition matrices gives $V_{\mathbb C}=V\otimes_{\mathbb R}\mathbb C$. The first Pontryagin class is defined by
\[
  p_1(V)=-c_2(V_{\mathbb C})\in H^4(X;\mathbb Z).
\]
The mod-two reduction of the first Pontryagin class is related to the Stiefel--Whitney class by~\cite[Prop.~3.15(a)]{HatcherVB}
\[
  p_1(V)\bmod 2=w_2(V)\smile w_2(V).
\]
The bundle $V$ is chosen over $K$ to have $[\nu]=[\omega]$, so $p_1(V)\bmod 2=[\omega\smile\omega]$. 

\subsection{The gauge variation}
\label{app:gauge-variation}
Finally, we will derive Eq.~\eqref{variation} in Sec.~\ref{sec:connection}.


First we obtain a spinor bundle $E$ on $\Sigma M$ by gluing two trivial complex rank-two bundles over the cones by $h$ along $M$. For a Hermitian rank-two bundle, the characteristic classes satisfy~\cite{LobbZentner2011}
\[
  p_1(\mathfrak{su}(E))=c_1(E)^2-4c_2(E).
\]
The identity applies to $\Sigma M$ by naturality, since $E$ is the pullback under $\Sigma h:\Sigma M\to S^4$ of the bundle over $S^4$ with identity clutching map.

Since $E$ has structure group $SU(2)$, $c_1(E)=0$. It follows that
\[
  -\langle p_1(\mathfrak{su}(E)),[\Sigma M]\rangle
  =4\langle c_2(E),[\Sigma M]\rangle.
\]

To compute the Chern number on the suspension $\Sigma M$, represent its fundamental class by the cycle $[CM_+]-[CM_-]$, where $[CM_\pm]$ are the fundamental chains of the two cones, oriented so that $\partial[CM_\pm]=[M]$. Glue the trivial spinor bundles on the two cones along $M$ by $v_+=h(x)v_-$, with $h:M\to SU(2)$. The constant section $e_1=(1,0)^T$ on $CM_-$ has boundary value $h e_1$ in the frame on $CM_+$. Extend this boundary section over the three-skeleton of $CM_+$. The negative cone contributes zero, and the interior tetrahedra of the positive cone cancel in pairs. Hence
\[
  \langle c_2(E),[\Sigma M]\rangle
  =n_s([CM_+])
  =\big\langle u,(h e_1)_*[M]\big\rangle
  =\deg(h).
\]
An $SU(2)$ matrix can be written as $h=q_0 I+i\sum_j q_j\tau_j$ with Pauli matrices $\tau_j$ and the constraint $\sum_i |q_i|^2=1$, making $(q_0,q_1,q_2,q_3)$ real coordinates on $S^3$. Taking the first column sends it to $(q_0,q_3,-q_2,q_1)$. This identification of $SU(2)$ with $S^3$ preserves orientation.

Thus
\[
-\langle p_1(\mathfrak{su}(E)),[\Sigma M]\rangle=4\deg(h).
\]

\section{Geometric constructions and the band index}
\label{app:index}
\subsection{The bundle}
\label{app:geometric-data}
In this subsection we will show how to choose the bundle $V$ and the explicit cocycle $c$ on $K$.

The classifying space of oriented real rank-three vector bundles is $BSO(3)$. Thus, there exists a bundle $p_0:\gamma_3\rightarrow BSO(3)$, and each oriented real rank-three vector bundle $p:V\rightarrow X$ can be obtained by pullback along a classifying map from $X$ to $BSO(3)$:
\[
f:X\rightarrow BSO(3),\quad V\simeq f^*(\gamma_3).
\]

Constructing the bundle $V$ is equivalent to finding this $f$ on $K$. Since each cohomology class in $H^n(X;A)$ corresponds to a homotopy class in $[X,K(A,n)]$~\cite[Theorem 4.57]{HatcherAT}, the second Stiefel--Whitney classes of $\gamma_3$ and $V$ can be represented by
\[
  \begin{aligned}
    w_2(\gamma_3)&\colon BSO(3)\longrightarrow K(\mathbb Z_2,2),\\
    g&\colon K\longrightarrow K(\mathbb Z_2,2).
  \end{aligned}
\]

Here $[X,K(A,n)]$ is the set of homotopy classes of continuous maps from $X$ to $K(A,n)$. In our simplicial model the inclusion $g$ represents the prescribed class $[\omega]$. We seek a bundle with this class as its $w_2$. The naturality of characteristic classes guarantees
\[
f^*w_2(\gamma_3)=w_2(V).
\]

Then the problem becomes finding a lift $f:K\rightarrow BSO(3)$ such that the following diagram commutes up to homotopy.
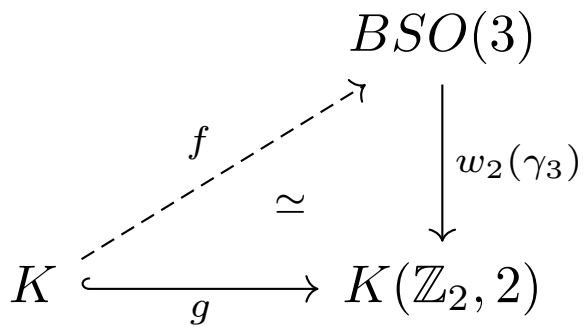
\[
\begin{tikzcd}[column sep=4.5em, row sep=3em]
  & BSO(3)
    \arrow[d, "w_2(\gamma_3)"] \\
  K
    \arrow[ur, dashed, "f",
           "\simeq"'{pos=0.56, inner sep=6pt}]
    \arrow[r, hook, "g"']
  & K(\mathbb{Z}_2,2)
\end{tikzcd}
\]

The homotopy fiber of $BSO(3)\rightarrow K(\mathbb Z_2,2)$ is homotopy equivalent to $BSU(2)$~\cite[Lemma 7.41]{CohenBHM}. Using the homotopy fiber sequence

\[
BSU(2)\xrightarrow{p} BSO(3)\xrightarrow{w_2(\gamma_3)} K(\mathbb Z_2,2),
\]

we construct the lift one cell at a time. Replace the map representing $w_2$ by a homotopy-equivalent fibration and pull it back along $g$. A section of this pullback fibration determines the desired lift $f:K\to BSO(3)$ up to homotopy. Choose a section over the vertices and suppose it has been extended to the $(n-1)$-skeleton. For each $n$-cell, pull the fibration back along its characteristic map $D^n\to K$. The parameter disk is contractible even when its boundary points are identified in $K$. Hence the pullback is fiber-homotopy equivalent to $D^n\times BSU(2)$. The obstruction to extending the boundary section is the homotopy class of a map $S^{n-1}\to BSU(2)$. It vanishes for $1\le n\le4$ since
\[
  \pi_i\bigl(BSU(2)\bigr)=0,\qquad i\leq 3.
\]
This gives the required bundle $V$.

Let $c$ be a normalized integral cocycle representing $-p_1(V)$, where normalized means that it vanishes on degenerate simplices. By the mod-two identity for $p_1$~\cite[Prop.~3.15(a)]{HatcherVB}, the cocycles $c\bmod 2$ and $\omega\smile\omega$ represent the same class. Hence we can choose a representative satisfying
\[
\qquad c\bmod 2=\omega\smile\omega.
\]
Then Eq.~\eqref{cochain} holds on cochain level. This last equality matters on $CM$, where a coboundary can contribute a boundary term.

\subsection{The smooth frame}
\label{app:smooth-frame}

In this subsection, we will construct a smooth realization of $h$, which is needed to calculate its derivatives.
In Sec.~\ref{sec:connection}, we embedded $V$ in $K\times\mathbb R^N$ for sufficiently large $N$. The plane projector can be written as a rank-three projection matrix,
\[
    \begin{aligned}
        &P:K\longrightarrow M_N(\mathbb R),\qquad x\longmapsto P_x,\\
        &P_x^T=P_x,\qquad P_x^2=P_x,\qquad \operatorname{rank}(P_x)=3.
    \end{aligned}
\]

First, we use Bernstein polynomials of one common degree to approximate the matrix elements of the embedded plane projector in $K$. This will make the frame, and hence $h$, smooth inside each simplex and compatible on common faces. Here the Bernstein polynomial of degree $n$ on a $d$-simplex is given by~\cite{BayadKimRim2011}
\[
B_nP(t)
=
\sum_{\substack{k_0+\cdots+k_d=n\\k_i\geq0}}
\frac{n!}{k_0!\cdots k_d!}
\prod_{i=0}^d t_i^{k_i}
P\left(\frac{k_0}{n},\ldots,\frac{k_d}{n}\right).
\]

This polynomial is smooth inside each simplex and compatible with faces and degeneracies. Denote the approximation of $P_x$ by $P_x'$. Although $P_x'$ need not be a projector, we can project onto the span of the eigenvectors corresponding to its three largest eigenvalues. This gives the new embedded plane projector
\[
\widetilde P_x=\mathbf 1_{(1/2,\infty)}(P_x').
\]

For sufficiently large $n$, $\widetilde P_x$ is a rank-three projector, smooth on each simplex. Since $\|\widetilde P_x-P_x\|<1$ uniformly in $x$, its restriction to $V_x$ identifies $V_x$ with $\operatorname{im}\widetilde P_x$.

We now use the connection obtained by orthogonal projection onto $V$ to transport a fixed oriented orthonormal frame at the apex of $CM$ down each radius on $F_a^*V$ (which is a bundle on $CM$). Denote the restriction of the frame to $M$ by $e_a$.

At this point, the frame is smooth inside each simplex and continuous across faces, but it might not be smooth on faces. To address this problem, we choose a bump function $\chi_v$ for each open vertex star, satisfying
\[
\begin{aligned}
     &\supp\chi_v\subset\operatorname{int}(\operatorname{st}(v)),\\
     &\chi_v(x)=1\qquad\text{when }\lambda_v(x)\geq 1/4.
\end{aligned}
\]
Here $\lambda_v(x)$ is the barycentric coordinate of $v$.

Define the map $\Phi$ by
\[
  \Phi(x)=\frac{\sum_{v\in\Delta^{(0)}}\chi_v(x)\,v}{\sum_{v\in\Delta^{(0)}}\chi_v(x)},\qquad x\in\operatorname{int}(\Delta).
\]

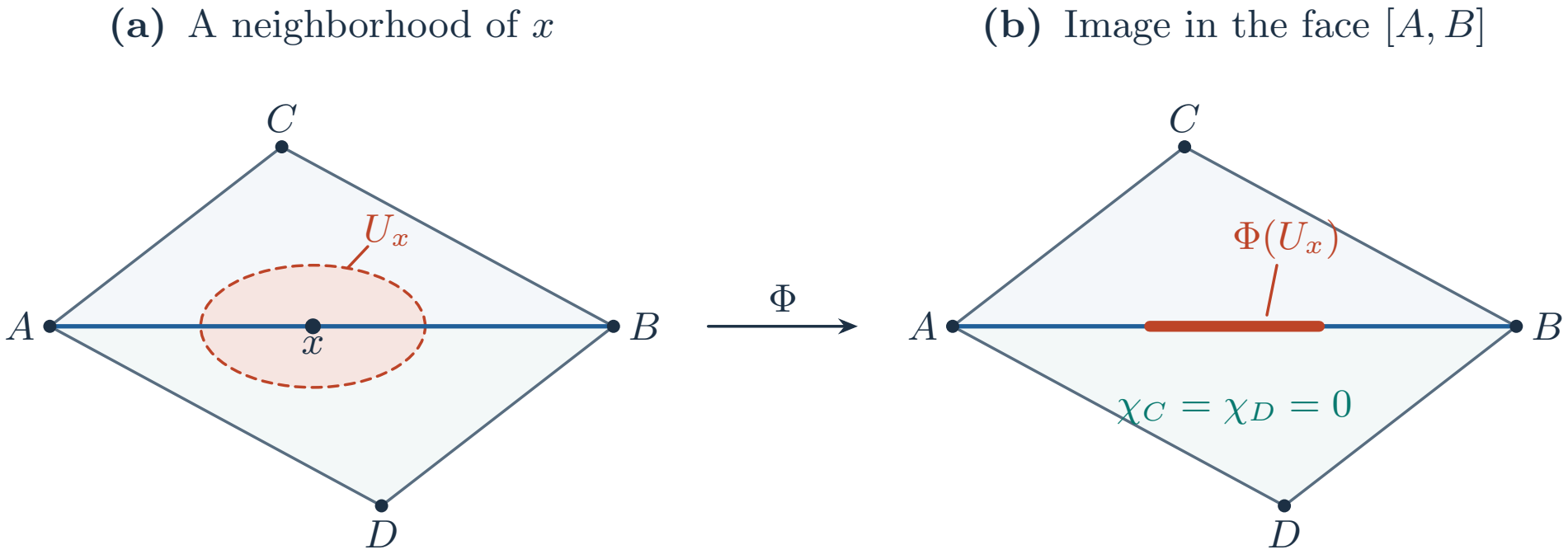
\begin{figure}[htbp]
\centering
\input{smoothing.tex}
\caption{Smoothing near a shared face, illustrated in two dimensions. (a) The smallest face containing $x$ is the edge $[A,B]$. (b) For a sufficiently small neighborhood $U_x$, the functions $\chi_C$ and $\chi_D$ vanish throughout $U_x$. Only $A$ and $B$ contribute to $\Phi$, so $\Phi(U_x)\subset[A,B]$.}
\label{fig:smoothing}
\end{figure}

Here $\Delta^{(0)}$ is the vertex set of $\Delta$. The denominator is nonzero because $\lambda_v(x)\geq 1/4$ for at least one vertex $v$. This map sends a neighborhood of each point into its smallest face (Fig.~\ref{fig:smoothing}). We use translates of fixed smooth bump functions on the vertex stars. Pulling back along $\Phi$ gives the smooth frames $e_a\circ\Phi$ of $(F_b\circ\Phi)^*V$ and the rotation $h\circ\Phi$. The straight-line homotopy within each face fixes the vertices and preserves the degree. The fixed templates and the finitely many labels on each star give uniform derivative bounds at every fixed order, with the same local dependence on the edge bits. We suppress $\Phi$ in the notation.

\subsection{The band index at fixed lattice spacing}
\label{app:band-index}

We derive Eq.~\eqref{index},

\[
  \begin{aligned}
    \wind\det R_h&=-2\deg(h),\\
    \Delta_\lambda\Theta&=-4\pi\deg(h),
  \end{aligned}
\]
where
\begin{align*}
    R_h&=W_z^\dagger[a']hW_z[a],\\
    \wind u&=(2\pi i)^{-1}\oint u^{-1}\,\mathrm{d}u.
\end{align*}

First, consider a gauge transformation at a single vertex $v$, denoted by $\mathbf 1_v$, which equals one at $v$ and zero elsewhere. The rotation $h=h[a,\mathbf 1_v]$ equals $I$ outside a fixed neighborhood of $v$. Up to translations, only finitely many restrictions of $a$ to this neighborhood occur. Thus $h-I$ has uniformly bounded support, and its derivatives satisfy
\[
  \|\partial^n(h-I)\|<C_n,
\]
where $C_n$ is independent of both the system size and $\ell$, since $h$ is defined before the fine lattice is introduced.

For one Wilson copy, let $P$ denote the clean occupied projector including both colors. Its Bloch matrix is a $4\times 4$ matrix of rank two, diagonal in color. Until both copies are restored, here we let $W_z$ and $R_h$ denote the corresponding single-copy blocks, and $\mathcal H$ is the one-particle space of one copy. Let $E=\Ran P$ and $T=PhP|_E$. The projector estimate of Eq.~\eqref{eq:projector-distance} implies that both polar isometries in $R_h$ differ from the inclusion of $E$ by $O(\ell)$ in operator norm, giving
\[
    \begin{aligned}
        W_z[a]&=\iota_E+O(\ell),\qquad W_z[a']=\iota_E+O(\ell),\\
        R_h&=W_z[a']^\dagger hW_z[a]
        =\iota_E^\dagger h\iota_E+O(\ell)=T+O(\ell).
    \end{aligned}
\]
Here $\iota_E$ is the inclusion map $E\hookrightarrow \mathcal H$. Hence the one-copy block of $R_h$ is within $O(\ell)$ of $T$. The straight segment from this block to $T$ stays invertible for small $\ell$, so their determinant windings agree,
\[
\wind \det R_h=\wind \det T.
\]

Using Jacobi's formula, we have
\[
  \wind\det T=\frac{1}{2\pi i}\int_0^{N_z}\Tr_E(T^{-1}\partial_z T)\,\mathrm{d}z.
\]
Write $B_j=h^\dagger\partial_jh$. Differentiation gives
\[
 \partial_zT=T(PB_z P)|_E+Ph(1-P)B_zP|_E .
\]
Since $P$ acts trivially on color and $B_z$ is traceless in color, $\Tr(PB_zP)=0$. The remaining term can be written as
\[
Ph(1-P)B_zP|_E=[P,h][B_z,P]P|_E.
\]

The projector $P$ is diagonal in momentum space, while $B_z$ and $h$ are diagonal in position space. Write $p(k)=P_-(k)$ for the orbital projector and take its derivatives on the continuous Brillouin zone before restricting the resulting Fourier multipliers to the allowed momenta. For a smooth color field $f(x)$, Fourier expansion followed by Taylor expansion gives
\[
 [P,f]=i\ell\sum_{\mu=x,y}(\partial_\mu f)(\partial_{k_\mu}p)+O(\ell^2).
\]

The dimensionless momentum $k$ lies in $[-\pi,\pi)^2$, independently of $\ell$. Writing $p(\hat k)$ for the orbital Fourier multiplier and $f(\hat x)$ for multiplication by the color field, we obtain
\[
 [p(\hat k),f(\hat x)]=O(\ell).
\]

These norm estimates are uniform on periodic grids by the smoothness of the gapped Bloch projector.

We will use $T^\dagger$ to approximate $T^{-1}$. Consider the difference between $T$ and a unitary:
\[
I_E-T^\dagger T=Ph^\dagger(1-P)hP|_E=O(\ell^2).
\]
This implies $T^{-1}=T^\dagger+O(\ell^2)$. Using $Ph(1-P)B_zP=-[P,h][P,B_z]P$, we obtain
\begin{equation}
    \begin{aligned}
    \Tr_E(T^{-1}\partial_zT)
    &=-\Tr\bigl(P h^\dagger[P,h][P,B_z]P\bigr)+O(\ell^2)\\
    &=\sum_{\mu,\nu=x,y}
      \left[\ell^2\sum_r\operatorname{tr}_{\rm col}(B_\mu\partial_\nu B_z)(r)\right]\\
    &\quad\times\left[\frac{1}{N_{\mathrm f}}\sum_k\operatorname{tr}_{\rm orb}
      (p\,\partial_{k_\mu}p\,\partial_{k_\nu}p)(k)\right]+O(\ell).
    \end{aligned}
    \label{eq:band-local-trace}
\end{equation}
Here $N_{\mathrm f}$ is the number of fine sites on a horizontal slice, and the sum runs over the $N_{\mathrm f}$ allowed momenta on the two-dimensional periodic grid. The second line uses the fact that the diagonal of a Fourier multiplier is its momentum average. The trace estimates depend only on the support of $B_z$. Indeed, $B_z$, its derivatives, and $[P,B_z]$ all have rank $O(\ell^{-2})$ on a slice. Thus the leading term in Eq.~\eqref{eq:band-local-trace} is $O(1)$. Replacing $T^{-1}$ by $T^\dagger$ costs $O(\ell^4)O(\ell^{-2})$ in the trace, while the commutator expansion costs $O(\ell^3)O(\ell^{-2})$, giving a total error of $O(\ell)$.

The first bracket in Eq.~\eqref{eq:band-local-trace} is real since both color matrices are anti-Hermitian. For the trace in the second bracket we have
\[
  \overline{\operatorname{tr}_{\mathrm{orb}}(p\,\partial_{k_\mu}p\,\partial_{k_\nu}p)}
  =\operatorname{tr}_{\mathrm{orb}}(p\,\partial_{k_\nu}p\,\partial_{k_\mu}p),
\]

by Hermiticity of $p$ and its derivatives and cyclicity of the trace. Thus the imaginary part is antisymmetric. Only this part contributes to the winding number, so we retain the antisymmetric part of the first bracket as well. With $M_z$ denoting the horizontal slice of $M$ at height $z$, the $xy$ component of this antisymmetric part is
\[
    \begin{aligned}
        &\frac{\ell^2}{2}\sum_r\operatorname{tr}_{\mathrm{col}}(B_x\partial_y B_z-B_y\partial_x B_z)(r)\\
        &\quad=\frac{1}{2}\int_{M_z}\operatorname{tr}_{\mathrm{col}}(B_x\partial_y B_z-B_y\partial_x B_z)(r)\,\mathrm{d}^2r+O(\ell).
    \end{aligned}
\]

The imaginary part of the $xy$ component of the second bracket is
\[
    \begin{aligned}
        &\frac{1}{2iN_{\mathrm f}}\sum_k\operatorname{tr}_{\rm orb}(p\,\partial_{k_x}p \, \partial_{k_y}p-p\,\partial_{k_y}p \, \partial_{k_x}p)(k)\\
        &\quad=\frac{1}{8\pi^2 i}\int_{\mathrm{BZ}}\operatorname{tr}_{\rm orb}(p\,[\partial_{k_x}p , \partial_{k_y}p])\,\mathrm{d}^2 k+O(\ell).
    \end{aligned}
\]
This is $C/(4\pi)+O(\ell)$ by the definition of the one-color Chern number, and $C=1$ for the Hamiltonian constructed in Sec.~\ref{sec:band}.

Combining the $xy$ and $yx$ terms in Eq.~\eqref{eq:band-local-trace} and integrating over $z$ gives
\begin{equation}
  \begin{aligned}
    \wind\det T
      &=\frac{C}{8\pi^2}\int_M\operatorname{tr}_{\rm col}
        (B_x\partial_y B_z-B_y\partial_x B_z)\,\mathrm{d}^3r+O(\ell)\\
      &=-\frac{C}{24\pi^2}\int_M\operatorname{tr}_{\rm col}
        \bigl[(h^\dagger\mathrm{d}h)\wedge(h^\dagger\mathrm{d}h)\wedge(h^\dagger\mathrm{d}h)\bigr]+O(\ell).
  \end{aligned}
  \label{eq:band-local-degree}
\end{equation}
The second equality follows by integration by parts and $\partial_x B_y-\partial_y B_x=-[B_x,B_y]$. With the orientation $(x,y,z)$ on $M$ and $(q_1,q_2,q_3)$ at the identity of $SU(2)\simeq S^3$ for $h=q_0 I+i\sum_j q_j\tau_j$, the integral divided by $24\pi^2$ is $\deg h$. Thus there is a minus sign in these conventions.

The trace vanishes outside a vertical interval of bounded length. A single refinement therefore makes the integrated error less than $1/2$ for every single-vertex transformation on every sufficiently large torus. Since the winding and the degree are integers, the one-copy winding is exactly $-\deg h$. Restoring both copies gives
\begin{equation}
\wind\det R_{h[a,\mathbf 1_v]}=-2\deg(h[a,\mathbf 1_v]).\label{local-index}
\end{equation}
For successive vertex changes, the intermediate polar frames cancel on the occupied space, so the matrices $R_h$ multiply exactly. List the vertices on which $\lambda$ is nonzero as $v_1,\ldots,v_m$. Write $\lambda^{(i)}=\mathbf 1_{v_i}$, so $\lambda=\sum_{i=1}^m\lambda^{(i)}$. Starting at $a_0=a'$, set $a_i=a_{i-1}+\delta\lambda^{(i)}$ over $\mathbb Z_2$. Then $a_m=a$, and $h_i=h[a_i,\lambda^{(i)}]$ takes the frame at $a_i$ to that at $a_{i-1}$. With $h=h_1\cdots h_m$ we obtain
\[
    \begin{aligned}
        R_h&=W_z[a']^\dagger h[a,\lambda]W_z[a]\\
%
           &=\prod_{i=1}^{m}\bigl(W_z[a_{i-1}]^\dagger h_iW_z[a_i]\bigr)
           =\prod_{i=1}^{m}R_{h_i}.
    \end{aligned}
\]

The rightmost factor $R_{h_m}$ acts first. Taking determinants gives
\[
  \wind\det R_h=\wind\!\left(\prod_i\det R_{h_i}\right)=\sum_i\wind\det R_{h_i}.
\]

Additivity of winding and degree then proves Eq.~\eqref{index} for arbitrary gauge transformations at the same refinement.

\paragraph{Choice of transport.}\label{sec:direct}
We briefly explain why the gauge variation is the same for every gauge-covariant unitary transport of the same family of projectors of the choice of transport while the real determinant angle can be dependent. To compare with Kato transport, let $\widehat V'(z_0,z_0)=I$ and
\[
  \mathrm D_z\widehat V'(z,z_0)=\bigl([\mathrm D_z\widehat P,\widehat P]+K_z\bigr)\widehat V'(z,z_0).
\]

To transport the same projector unitarily, $K_z$ must commute with $\widehat P$ and be anti-Hermitian. It generates rotations within the occupied and empty subspaces. For Kato transport, $K_z=0$ and Eq.~\eqref{eq:kato-projection} gives
\[
 0=\widehat P(z)\,\mathrm D_z(W_zT_z)=\widehat P(z)(\mathrm D_zW_z)T_z+W_z\partial_zT_z.
\]

For the modified transport, the corresponding equation is
\[
 \widehat P(z)K_zW_zT'_z=\widehat P(z)\,\mathrm D_z(W_zT'_z)=\widehat P(z)(\mathrm D_zW_z)T'_z+W_z\partial_zT'_z.
\]

Here $\widehat V'(z,0)W_0=W_zT'_z$ and $T'_0=I_{E_*}$. Multiplying by $W_z^\dagger$ gives
\[
W^\dagger_zK_zW_zT'_z=C_zT'_z+\partial_zT'_z.
\]

Thus
\[
  e^{i\Theta'[a]}=\det T'_{N_z},
\]

and Jacobi's formula, together with $W_zW_z^\dagger=\widehat P(z)$, gives
\[
  \Theta'[a]-\Theta[a]=-i\int_0^{N_z}\Tr(\widehat P K_z)\,\mathrm{d}z.
\]
This shift is a gauge-invariant real number because both $\widehat P$ and $K_z$ are gauge covariant. The index is unchanged since it measures the variation of the angle under a gauge transformation.

\section{The action outside the vacuum and quasi-locality}
In this appendix, we compare the actions of $U_0$ and $U_{\mathrm{framing}}\otimes I_{\rm reg}$ outside the fermion vacuum and prove the horizontal quasi-locality of $U_0$.

\subsection{Matrix elements outside the vacuum}
Choose one representative $a$ of each gauge orbit, retaining the holonomies. For an ordered occupation set $I$ of even total parity, let $|[a],I\rangle$ denote the normalized projection of $|a,I\rangle$ onto the physical Hilbert space satisfying Gauss law, identified with its bosonic image. Let $B$ be the set of all even-layer modes. Fix a mode ordering and write $U_{\rm fill}|I\rangle=s_I|I\triangle B\rangle$, where $\triangle$ denotes symmetric difference. Define
\[
 \mathsf N[a]=\left(\prod_{j\ {\rm odd}}N_j[a]\right)\left(\prod_{j\ {\rm even}}N_j[a]\right),\qquad (t_I)_e=N_{\rho(e)}(I)\bmod 2 .
\]
The exchanges conserve particle number, so their matrix elements are minors of $\mathsf N[a]$. The vacuum minor $\det\mathsf N[a]_{B,B}=e^{i\Theta[a]}$ cancels against the angle correction. With $b=\delta a$ we obtain
\begin{equation}
\begin{aligned}
 &\langle[a],J|U_0(U_{\mathrm{framing}}^\dagger\otimes I_{\rm reg})|[a],I\rangle\\
 &\quad=(-1)^{\fr(b)+\fr(b+\delta t_I)}\overline{s_J}s_I
 \frac{\det\mathsf N[a]_{J\triangle B,I\triangle B}}{\det\mathsf N[a]_{B,B}}.
\end{aligned}
\label{eq:relative-matrix}
\end{equation}
If the row and column sets have different cardinalities, the matrix element vanishes. Distinct gauge orbits do not mix. Gauge covariance of $\mathsf N[a]$ ensures that each representative of $[a]$ contributes equally to the normalized Gauss average.

\subsection{Horizontal quasi-locality}
\label{app:decay}

Fix $\ell$ as in the band-index calculation. All constants below may depend on this refinement. They are uniform in the periods, the gauge field and the layer coordinate. Write $d(x,y)$ for the horizontal distance in coarse lattice units between two sites $x$ and $y$ in the same plane. We need both decay in $d(x,y)$ and insensitivity to changes of the gauge bits far from $x$ and $y$.

Choose a contour $\mathcal C$ enclosing the entire negative spectrum of $H_a=H_W[A[a]](z)$ and separated from the spectrum by a fixed positive distance. Such a contour exists by the uniform gap and the upper bound on $\|H_a\|$. Restoring the copy factor in the occupied projector gives
\[
 R_a(\zeta)=(\zeta-H_a)^{-1},\qquad
 \widehat P(z)=\left[\frac{1}{2\pi i}\oint_{\mathcal C} R_a(\zeta)\,\mathrm d\zeta\right]\otimes I_{\rm copy}.
\]

Again, here $I_{\rm copy}$ is the identity on the two-dimensional copy space. For a matrix $B$ on a horizontal slice, introduce the weighted row and column norm
\[
 \|B\|_\alpha=\max\left\{\sup_x\sum_y e^{\alpha d(x,y)}\|B_{xy}\|,\ 
 \sup_y\sum_x e^{\alpha d(x,y)}\|B_{xy}\|\right\}.
\]
The triangle inequality makes this norm submultiplicative. The Combes--Thomas estimate~\cite{Aza2019} gives uniform exponential decay of the resolvent kernel of the finite-range Hamiltonian on $\mathcal C$. Summing over shells with a smaller positive exponent $\alpha$ gives $\|R_a\|_\alpha=O(1)$ and hence $\|\widehat P\|_\alpha=O(1)$~\cite{Hernandez1999,Benzi2013}. In particular both kernels are $O(e^{-\alpha d(x,y)})$.

For two fields $a,a'$ which are identical in the $r$-neighborhood of $x$ and $y$, find the changed edges in the fixed vertical collar of the step, thickened by the range of the frame construction, anchor paths and hoppings and project them onto the horizontal plane considered. Denote these projected edges on the plane by $S$. Put $\Delta B=B[a]-B[a']$. Locality of the connection gives $\Delta H=\chi_S\Delta H\chi_S$, where $\chi_S$ projects onto $S$. The resolvent identity gives
\[
 (\Delta R)_{xy}=\sum_{\nu,\mu}(R_a)_{x\nu}(\chi_S\Delta H\chi_S)_{\nu \mu} (R_{a'})_{\mu y},\qquad
 \|(\Delta R)_{xy}\|=O\!\left(e^{-\alpha[d(x,S)+d(y,S)]}\right).
\]
Indeed the matrix element from $x$ into $S$ and the element from $S$ to $y$ each supply one exponential factor, and $\|\Delta H\|$ is uniformly bounded. Thus agreement within radius $r$ of both endpoints gives $O(e^{-2\alpha r})$, absorbing the fixed collar into the prefactor. Contour integration gives the same estimate for $\Delta\widehat P$.

The two bounds are stable under products. In $\Delta(BC)=(\Delta B)C[a']+B[a](\Delta C)$ use $d(u,S)\ge d(y,S)-d(u,y)$ in the first sum and the weighted column norm of $C[a']$. The other sum uses the row norm of $B[a]$. The bounds therefore hold for $\partial_z\widehat P$ by $\partial_z R_a=R_a(\partial_z H_a)R_a$, since $\partial_z H_a$ has the same locality and uniform bounds as $H_a$. They also hold for $A_z$ and the anchor rotations by construction.

To establish the locality of the orthonormal frame $W_z$ constructed by polar decomposition, extend the compression to the full one-particle Hilbert space by setting 
\[
 B=P_*\widehat P P_*+I-P_*,\qquad \overline W_z=\widehat P P_*B^{-1/2}=W_zP_* .
\]

By Eq.~\eqref{eq:projector-distance}, $\sigma(B)\subset[b_0,1]$
for some uniform $b_0>0$. Here $\sigma(B)$ is the spectrum of $B$. Since $\|B\|_\alpha=O(1)$,
$\sup_x\sum_y(e^{\nu d(x,y)}-1)\|B_{xy}\|=O(\nu)$ as $\nu\rightarrow 0^+$. Thus the Combes--Thomas estimate~\cite[Eq.~(61) and Theorem~A.1]{Aza2019}
gives uniform exponential decay of the resolvent on a fixed
contour enclosing $[b_0,1]$ in the right half-plane. The same
estimate holds for the periodic metric with block norms by the
triangle inequality and the Schur test. After reducing $\alpha$,
the resolvent identity and contour integration give both bounds
for $B^{-1/2}$. Differentiating under the integral gives them
for $\partial_z B^{-1/2}$ and hence for $\partial_z\overline W_z$.

For the Kato transport used in the pump, the ordinary evolution equation is $\partial_z\widehat V(z,z_0)=G(z)\widehat V(z,z_0)$ with $G=[\mathrm D_z\widehat P,\widehat P]-A_z$. The product estimates give $\|G\|_\alpha=O(1)$ and $\|(\Delta G)_{xy}\|=O(e^{-\alpha[d(x,S)+d(y,S)]})$. For $0\le z-z_0\le1$, the Dyson series bounds $\|\widehat V(z,z_0)\|_\alpha$ by $\exp(\int_{z_0}^z\|G(u)\|_\alpha\,\mathrm du)$. Duhamel's formula gives
\[
 \Delta\widehat V(z,z_0)=\int_{z_0}^z\!\widehat V[a](z,u)\,\Delta G(u)\,\widehat V[a'](u,z_0)\,\mathrm du .
\]
Applying the product estimates to the integrand gives the same difference bound for $\widehat V$ and hence for each exchange matrix $N_j$, including its anchor rotations. For the alternative transport discussed at the end of Appendix~\ref{app:band-index}, this argument applies to $G+K_z$ if $K_z$ satisfies both bounds above and depends on the gauge field only in a fixed vertical collar.

For the real determinant angle, take the trace one site at a time. Extending $C_z$ by zero on $E_*^\perp$ gives
\[
 \Theta[a]=\int_0^{N_z}\sum_x\theta_x[a,z] \,\mathrm dz,\qquad
 \theta_x[a,z]=i\,\operatorname{tr}_{\rm int}
 \bigl[\overline W_z^\dagger(\partial_z+A_z)\overline W_z\bigr]_{xx} .
\]
The trace here runs over the internal modes at $x$. The extended connection is anti-Hermitian since $\overline W_z^\dagger\overline W_z=P_*$ is constant. Thus each density is real and satisfies $|\Delta\theta_x|=O(e^{-2\alpha d(x,S)})$. This estimate concerns each density before taking the spatial sum. The other part of $H_{\rm ct}$, the integer $Q$, is already a sum of terms supported on individual coarse tetrahedra.

We apply the shell decomposition of
Ref.~\cite[Eqs.~(5.5)--(5.8)]{NSY2019} to each coefficient,
setting the gauge bits outside the horizontal $r$-neighborhood
of $\{x,y\}$ in the relevant slab to zero. Take $y=x$ for
$\theta_x$. Write $H_{xy,r}$ for successive differences starting
with the $r=0$ truncation, including the fermion bilinear when
present. The two uniform bounds above give, for $q=2r+d(x,y)$,
\[
 \|H_{xy,r}\|
 =O\!\left(\min\{e^{-\alpha d(x,y)},e^{-2\alpha r}\}\right)
 =O(e^{-\alpha q/2}).
\]
Gauss averaging preserves the invariant sum and contracts each
norm. After averaging and the bosonization of Sec.~\ref{sec:qubits},
the enclosing box has horizontal diameter at most $q+O(1)$ and
bounded vertical extent. For terms meeting a fixed site, both
endpoints are within $O(q+1)$ of it, leaving only polynomially
many triples $(x,y,r)$ per unit interval of $q$. Summation gives
Eq.~\eqref{eq:anisotropic-locality} for $0<\mu<\alpha/2$.
The filling gates and controlled strings have bounded range.


\bibliography{references}

\end{document}

%% file: wwstyle.tex
\usetikzlibrary{calc,arrows.meta}
\definecolor{wwInk}{HTML}{1C3044}
\definecolor{wwBlue}{HTML}{205F99}
\definecolor{wwRed}{HTML}{BD4428}
\definecolor{wwTeal}{HTML}{08796F}
\definecolor{wwGray}{HTML}{586D80}
\definecolor{wwGrid}{HTML}{B4C4D1}
\tikzset{
  wwdiagram/.style={x=1cm,y=1cm,font=\small,color=wwInk,
    line join=round,line cap=round,line width=.65pt,>=stealth},
  wwtitle/.style={font=\small,text=wwInk,inner sep=1pt},
  wwbadge/.style={circle,draw=wwInk,fill=white,text=wwInk,
    minimum size=5mm,inner sep=0pt,line width=.6pt,font=\small},
  wwmicro/.style={font=\footnotesize,inner sep=1.6pt},
  wwguide/.style={draw=wwGrid,line width=.45pt},
  wwhidden/.style={dash pattern=on 2.2pt off 1.6pt},
  wwarrow/.style={-{Stealth[length=4.5pt,width=3.6pt]},line width=.65pt}
}

\tikzset{
  wwspace/.style={x={(2.06cm,-.32cm)},y={(.92cm,.68cm)},z={(0cm,1.20cm)}},
  wwaxis/.style={wwarrow,draw=wwGray,line width=.50pt},
  wwpoint/.style={circle,draw=white,fill=wwInk,inner sep=0pt,minimum size=4.7pt},
  wwtwice/.style={circle,draw=wwInk,fill=white,inner sep=0pt,minimum size=7.4pt,
    line width=.70pt,path picture={\draw[wwInk,line width=.65pt]
      (path picture bounding box.center) circle[radius=1.6pt];}}
}
\newcommand{\wwaxes}{%
  \begin{scope}[shift={(.61,4.43)},wwmicro,text=wwGray]
    \draw[wwaxis] (0,0)--(.84,-.13) node[right] {$x$};
    \draw[wwaxis] (0,0)--(.67,.50) node[above right,inner sep=.5pt] {$y$};
    \draw[wwaxis] (0,0)--(0,.85) node[above] {$z$};
  \end{scope}}

%% file: cone-cup.tex
%

\begin{tikzpicture}[wwdiagram,scale=.87,
  radial/.style={dash pattern=on 3pt off 2pt,line width=.85pt},
  crossing/.style={preaction={draw=white,solid,line width=3.2pt,
                              shorten <=2pt,shorten >=2pt}},
  edgebit/.style={midway,sloped,inner sep=2.2pt},
  formula/.style={anchor=west,inner sep=0pt}]
\coordinate (A) at ( .48,4.85);
\coordinate (B) at (-3.55,.45);
\coordinate (C) at (1.42,-.98);
\coordinate (D) at (3.60,1.30);
\coordinate (S) at (0,1.94);
\fill[wwBlue!17] (S)--(A)--(B)--cycle;
\fill[wwRed!16]  (B)--(C)--(D)--cycle;

\draw[wwRed!85,line width=.8pt] (B)--node[pos=.30,above,sloped,inner sep=2pt] {$a_{13}$} (D);
\draw[radial,wwGray] (S)--(D);
\draw[radial,wwGray,crossing] (S)--(C);
\draw[radial,wwBlue] (A)--(S)--(B);

\draw[wwInk,line width=.85pt] (A)--(D);
\draw[wwInk,line width=.85pt,crossing] (A)--(C);
\draw[wwBlue,line width=1.15pt] (B)--node[edgebit,above] {$a_{01}$} (A);
\draw[wwRed,line width=1pt] (B)--node[edgebit,below] {$a_{12}$} (C)
                                --node[edgebit,below] {$a_{23}$} (D);
\foreach \point/\name/\pos in {A/0/above,B/1/left,C/2/below,D/3/right}
  \fill[wwInk] (\point) circle (1.55pt) node[\pos,inner sep=2.6pt] {$\name$};
\node[circle,fill=white,draw=wwInk,inner sep=0pt,minimum size=4.7mm,
      font=\large] at (S) {$\ast$};

\draw[radial,wwGray] (4.55,3.05)--(5.12,3.05);
\node[formula] at (5.40,3.05) {$\widetilde a_{\ast i}=0\quad(i=0,1,2,3)$};
\foreach \col/\h in {wwBlue/1.94,wwRed/.83}
  \path[draw=\col,fill=\col!17] (4.58,\h) ++(0,-.15) -- ++(.51,0) -- ++(-.255,.39) -- cycle;
\node[formula,wwBlue] at (5.40,1.94)
  {$(F_a^*\omega)_{\ast01}=\widetilde a_{\ast0}+a_{01}+\widetilde a_{\ast1}=a_{01}$};
\node[formula,wwRed] at (5.40,.83)
  {$(F_a^*\omega)_{123}=a_{12}+a_{23}+a_{13}=b_{123}$};
\end{tikzpicture}

%% file: cones.tex
\begin{tikzpicture}[wwdiagram]
  \path (-5.05,0)--(12.29,0);
  \node[wwtitle] at (0,2.58) {\textbf{(a)}\enspace Cone $CM$};
  \node[wwtitle] at (7.24,2.58) {\textbf{(b)}\enspace Suspension $\Sigma M$};
  \foreach \x/\pot/\coneLabel in {0/a/{CM},7.24/{a'}/{CM_+}}{
    \begin{scope}[xshift=\x cm]
      \draw[wwBlue,fill=wwBlue!8,line width=.85pt]
        (-2.48,0)--(0,1.91)--(2.48,0)--cycle;
      \node[wwBlue] at (0,.94) {$\coneLabel$};
      \node at (0,.41) {potential $\pot$};
      \fill[wwInk] (0,1.91) circle[radius=1.55pt];
      \draw[wwInk,line width=1pt] (-2.48,0)--(2.48,0);
    \end{scope}
  }
  \draw[wwGray,line width=.5pt] (.11,1.91)--(.64,1.91)
    node[wwmicro,right] {apex};
  \draw[wwGray,line width=.5pt] (-2.55,0)--(-2.98,0);
  \node[left,align=right] at (-2.98,0) {base $M$\\flux $b$};
  \begin{scope}[xshift=7.24cm]
    \draw[wwRed,fill=wwRed!8,line width=.85pt]
        (-2.48,0)--(0,-1.91)--(2.48,0);
    \draw[wwInk,line width=1pt] (-2.48,0)--(2.48,0);
    \fill[wwInk] (0,-1.91) circle[radius=1.55pt];
    \node[wwRed] at (0,-.94) {$CM_-$};
    \node at (0,-.41) {potential $a$};
    \draw[wwGray,line width=.5pt] (2.55,0)--(2.98,0);
    \node[right,align=left] at (2.98,0) {same flux $b$\\rotation $h$};
  \end{scope}
\end{tikzpicture}

%% file: stripes.tex
%
\begin{tikzpicture}[wwdiagram,x=1.12cm,y=1cm]
  \tikzset{dim/.style={draw=wwGray,line width=.48pt,
    {Stealth[length=3.6pt]}-{Stealth[length=3.6pt]}},
    stripe/.style={draw=wwGrid,line width=.48pt},
    smallnote/.style={font=\footnotesize,inner sep=1.3pt}}
  \foreach \i/\a in {0/0,1/0.48,2/0.48,3/0.48,4/0.48}{
    \pgfmathtruncatemacro{\shadeval}{8+mod(\i,2)*8}
    \foreach \origin/\dir in {0/1,12/-1}{
      \begin{scope}[shift={(\origin,0)},xscale=\dir]
        \path[fill=wwBlue!\shadeval,draw=wwBlue,line width=.65pt]
          (\i,0)--(\i+1,0)--(\i+.52,1.72)--(\i-\a,1.72)--cycle;
      \end{scope}
    }
  }
  \path[draw=wwTeal,fill=wwTeal!12,line width=.8pt]
     (5,0)--(7,0)--(7.48,1.72)--(4.52,1.72)--cycle;
  \draw[wwTeal,densely dashed,line width=.45pt] (6,0)--(6,.34);
  \node[text=wwTeal] at (6,1.04) {central block};
  \foreach \x in {2.26,9.74}
    \node[text=wwGray] at (\x,.83) {$\cdots$};
  \node[rotate=72.65,text=wwBlue,smallnote] at (3.26,.86) {block};
  \foreach \j in {1,2,3}{
    \draw[wwguide,wwhidden] (-.08,{.43*\j})--(.47,{.43*\j});
    \draw[wwguide,wwhidden] (11.53,{.43*\j})--(12.08,{.43*\j});
  }
  \draw[dim] (-.31,0)--node[left,smallnote] {$D_0$}(-.31,1.72);
  \draw[dim] (4.52,1.99)--node[above,smallnote] {at most $2D_0$ stripes}(7.48,1.99);
  \draw[dim] (1,-.01)--node[above,smallnote,fill=white] {$w$}(2,-.01);
  \node[smallnote,anchor=west,text=wwGray] at (0,2.16) {$2r_0\leq w\leq4r_0$};
  \node[smallnote,anchor=east,text=wwTeal] at (12,2.16) {$T=8r_0D_0$};
  \foreach \h [count=\i from 0] in {0,1,\cdots,b-3,b-2,b-1,b-1,b-2,b-3,\cdots,1,0}{
    \draw[stripe] (\i,-.59) rectangle (\i+1,0);
    \node[smallnote] at (\i+.5,-.30) {$\h$};
  }
  \node[left,smallnote] at (-.10,-.30) {label $h$};
  \draw[wwarrow,draw=wwGray] (12.11,-.30)--(12.63,-.30) node[right] {$z$};
  \draw[wwGray,line width=.5pt] (0,-.75)--(0,-.91)--(12,-.91)--(12,-.75);
  \node[smallnote,fill=white] at (6,-.91) {one group of $2b$ stripes};
\end{tikzpicture}

%% file: borrowing.tex
\begin{tikzpicture}[wwdiagram,x=.765cm,y=.44cm]
  \tikzset{physical/.style={draw=wwBlue,fill=wwBlue!18,line width=.74pt},
    loan/.style={draw=wwRed,fill=wwRed!15,line width=.7pt},
    num/.style={font=\footnotesize,inner sep=0pt},
    smalllabel/.style={font=\footnotesize,inner sep=1pt}}
  \foreach \x in {0,...,16}
    \draw[wwGrid!74,line width=.35pt] (\x,0)--(\x,16);
  \foreach \x in {0,4,8,12,16}
    \draw[wwGrid,line width=.53pt] (\x,0)--(\x,16);
  \foreach \h in {0,...,15}{
    \draw[wwGrid,wwhidden,line width=.4pt] (0,\h)--(16,\h);
    \node[num] at (\h+.5,-.52) {$\h$};
    \node[num] at (-.47,\h+.5) {$\h$};
    \pgfmathtruncatemacro{\q}{12*(\h<8)+2*mod(\h,2)}
    \pgfmathtruncatemacro{\qp}{\q+1}
    \node[num,text=wwRed] at (17.02,\h+.5) {$\q,\qp$};
    \pgfmathsetmacro{\lo}{max(0,\h-.5)}
    \pgfmathsetmacro{\hi}{\h+.5+.5*(\h==15)}
    \draw[physical] (\h,\h)--(\h+1,\h)--(\hi,\h+1)--(\lo,\h+1)--cycle;
    \draw[loan] (\q,\h)--(\q+2,\h)--({\q+1+(\h==15)},\h+1)--(\q,\h+1)--cycle;
    \ifnum\h>0
      \pgfmathtruncatemacro{\prev}{12*(\h<9)+2*mod(\h-1,2)+1}
      \draw[loan] (\prev+1,\h)--(\prev+1,\h+1)--(\prev,\h+1)--cycle;
      \node[num,text=wwRed] at (18.75,\h+.5) {$\prev$};
    \else
      \node[num,text=wwGray] at (18.75,.5) {--};
    \fi
  }
  \draw[wwGray,line width=.55pt] (0,0) rectangle (16,16);
  \draw[wwGrid,line width=.55pt] (16.15,8)--(19.5,8);
  \node[smalllabel] at (17.02,16.56) {$h$};
  \node[smalllabel] at (18.75,16.56) {$h-1$};
  \draw[wwGrid] (16.18,16.98)--(19.52,16.98);
  \node[smalllabel,text=wwRed] at (17.85,17.52) {targets for stripe};
  \node[smalllabel] at (-.47,16.62) {$h$};
  \draw[wwarrow,wwGray] (-.93,.08)--(-.93,15.95)
    node[midway,rotate=90,above,smalllabel] {execution order};
  \node[smalllabel] at (8,-1.41) {stripe label};
  \draw[wwarrow,wwGray] (14.34,-1.39)--(16,-1.39) node[right] {$z$};
  \draw[physical] (.08,16.62) rectangle (.71,17.19);
  \node[right,smalllabel] at (.94,16.91) {physical support};
  \draw[loan] (6.17,16.62) rectangle (6.8,17.19);
  \node[right,smalllabel] at (7.03,16.91) {borrowed targets};
  \node[smalllabel,anchor=east] at (16,16.91) {$D_0=2,\ k=1,\ b=16$};
\end{tikzpicture}

%% file: routes.tex
\begin{tikzpicture}[wwdiagram]
  \path (-0.1,0)--(15.62,0);
  \tikzset{route/.style={line width=1.32pt,
    preaction={draw=white,line width=3.1pt}},
    ground/.style={wwGray,wwhidden,line width=.82pt}}
  \foreach \dx/\caseid in {0/1,8.00/2}{
    \begin{scope}[xshift=\dx cm]
      \ifnum\caseid=1
        \node[wwtitle] at (3.76,6.20) {\textbf{(a)}\enspace Identity $\pi=123$};
      \else
        \node[wwtitle] at (3.76,6.20) {\textbf{(b)}\enspace Cyclic shift $\pi=231$};
      \fi
      \wwaxes
      \begin{scope}[wwspace]
        \fill[wwGrid!13] (0,1,0)--(2,1,0)--(2,3,0)--(0,3,0)--cycle;
        \foreach \u in {0,1,2}
          \draw[wwguide] (\u,1,0)--(\u,3,0);
        \foreach \i in {1,2,3}
          \draw[ground] (0,\i,0)--(2,\i,0);
        \ifnum\caseid=1
          \foreach \i/\clr in {3/wwRed,2/wwTeal,1/wwBlue}
            \draw[route,\clr] (0,\i,0)--(0,\i,\i)--(2,\i,\i)--(2,\i,0);
        \else
          \draw[route,wwRed] (0,3,0)--(0,3,3)--(1,3,3)--(1,1,3);
          \draw[route,wwTeal] (0,2,0)--(0,2,2)--(1,2,2)--(1,3,2)--(2,3,2)--(2,3,0);
          \draw[route,wwBlue] (0,1,0)--(0,1,1)--(1,1,1)--(1,2,1)--(2,2,1)--(2,2,0);
          \draw[route,wwRed] (1.15,1,3)--(2,1,3)--(2,1,0);
          \draw[wwRed,line width=1.32pt] (1,1.16,3)--(1,1,3)--(1.25,1,3);
        \fi
        \foreach \i in {1,2,3}{
          \fill[wwInk] (0,\i,0) circle[radius=1.5pt] node[wwmicro,left,xshift=-1.7pt] {$\i$};
          \fill[wwInk] (2,\i,0) circle[radius=1.5pt] node[wwmicro,right,xshift=1.7pt] {$\i$};
        }
      \end{scope}
    \end{scope}
  }
  \foreach \x/\i/\clr in {2.38/1/wwBlue,5.06/2/wwTeal,7.74/3/wwRed}
    \draw[\clr,line width=1.32pt] (\x,-.56)--++(.58,0)
      node[right,wwmicro,text=wwInk,xshift=2pt] {route $\i$};
  \draw[ground] (10.42,-.56)--++(.58,0) node[right,wwmicro,text=wwInk,xshift=2pt] {fixed return};
\end{tikzpicture}

%% file: linking.tex
\begin{tikzpicture}[wwdiagram]
  \path (-0.1,0)--(15.62,0);
  \tikzset{membrane/.style={draw=wwBlue!86,line width=.68pt,fill=wwBlue,fill opacity=.12},
    transverse/.style={draw=wwTeal,line width=.75pt,fill=wwTeal,fill opacity=.17},
    displaced/.style={draw=wwRed,line width=1.05pt,
      preaction={draw=white,line width=2.83pt}}}
  \def\offset{.26}
  \foreach \dx/\caseid in {0/1,8.00/2}{
    \begin{scope}[xshift=\dx cm]
      \ifnum\caseid=1
        \node[wwtitle] at (3.76,6.20) {\textbf{(a)}\enspace Identity $\pi=123$};
      \node[text=wwGreenEdit] at (3.76,-.75) {$n_x=0,\quad n_y=0$};
      \else
        \node[wwtitle] at (3.76,6.20) {\textbf{(b)}\enspace Cyclic shift $\pi=231$};
      \node[text=wwGreenEdit] at (3.76,-.75) {$n_x=4,\quad n_y=2$};
      \fi
      \wwaxes
      \begin{scope}[wwspace]
        \foreach \i in {3,2,1}{
          \pgfmathtruncatemacro{\j}{\caseid==1 ? \i : mod(\i,3)+1}
          \ifnum\caseid=1
            \draw[membrane] (0,\i,0)--(0,\i,\i)--(2,\i,\i)--(2,\i,0)--cycle;
          \else
            \draw[membrane] (0,\i,0)--(0,\i,\i)--(1,\i,\i)--(1,\i,0)--cycle;
            \draw[transverse] (1,\i,0)--(1,\i,\i)--(1,\j,\i)--(1,\j,0)--cycle;
            \draw[membrane] (1,\j,0)--(1,\j,\i)--(2,\j,\i)--(2,\j,0)--cycle;
          \fi
        }
        \begin{scope}[shift={(-\offset,-\offset,-\offset)}]
          \foreach \i in {3,2,1}
            \draw[displaced,wwhidden] (0,\i,0)--(2,\i,0);
          \ifnum\caseid=1
            \foreach \i in {3,2,1}
              \draw[displaced] (0,\i,0)--(0,\i,\i)--(2,\i,\i)--(2,\i,0);
          \else
            \draw[displaced] (0,3,0)--(0,3,3)--(1,3,3)--(1,1,3);
            \draw[displaced] (0,2,0)--(0,2,2)--(1,2,2)--(1,3,2)--(2,3,2)--(2,3,0);
            \draw[displaced] (0,1,0)--(0,1,1)--(1,1,1)--(1,2,1)--(2,2,1)--(2,2,0);
            \draw[displaced] (1.15,1,3)--(2,1,3)--(2,1,0);
            \draw[wwRed,line width=1.05pt] (1,1.16,3)--(1,1,3)--(1.25,1,3);
          \fi
        \end{scope}
        \ifnum\caseid=2
          \foreach \i in {1,2}{
            \node[wwtwice] at (1,{\i+1-\offset},{\i-\offset}) {};
            \node[wwpoint] at ({1-\offset},\i,{\i-\offset}) {};
          }
        \fi
      \end{scope}
    \end{scope}
  }
  \begin{scope}[yshift=-1.39cm,wwmicro]
    \draw[wwBlue,fill=wwBlue!15] (1.40,-.10) rectangle (1.76,.10);
    \draw[wwTeal,fill=wwTeal!20] (1.76,-.10) rectangle (2.12,.10);
    \node[right] at (2.20,0) {$m_\pi$};
    \draw[wwRed,line width=1.05pt] (3.85,0)--(4.57,0);
    \node[right] at (4.65,0) {$t_\pi-d$};
    \node[wwtwice] at (7.02,0) {};
    \node[right] at (7.19,0) {two coincident $x$ crossings};
    \node[wwpoint] at (11.42,0) {};
    \node[right] at (11.59,0) {one $y$ crossing};
  \end{scope}
\end{tikzpicture}

%% file: cuts.tex
\begin{tikzpicture}[wwdiagram]
  \tikzset{occupied/.style={draw=wwBlue,line width=1.5pt},
    emptybond/.style={draw=wwGray,wwhidden,line width=.8pt},
    cut/.style={draw=wwRed,line width=1.2pt},
    measure/.style={{Stealth[length=3.5pt,width=3pt]}-{Stealth[length=3.5pt,width=3pt]},
      draw=wwGray,line width=.48pt}}
  \foreach \dx/\caseid in {0/1,4.93/2}{
    \begin{scope}[xshift=\dx cm]
      \filldraw[fill=wwTeal!27,draw=wwTeal!70,line width=.44pt] (-.95,-.24)--(.95,-.24)--(.95,.24)--(.24,.24)
        --(.24,.95)--(-.24,.95)--(-.24,.24)--(-.95,.24)--cycle;
      \ifnum\caseid=1
        \node[wwtitle] at (0,2.52) {\textbf{(a)}\enspace Straight path $t_{123}$};
        \draw[emptybond] (0,0)--(0,1.9);
        \draw[occupied] (-1.9,0)--(1.9,0);
      \else
        \node[wwtitle] at (0,2.52) {\textbf{(b)}\enspace Turn in $t_{231}$};
        \draw[emptybond] (0,0)--(1.9,0);
        \draw[occupied] (-1.9,0)--(0,0)--(0,1.9);
      \fi
      \draw[cut] (-.95,-.24)--(-.95,.24) (.95,-.24)--(.95,.24)
        (-.24,.95)--(.24,.95);
      \foreach \u/\v in {-1.9/0,0/0,1.9/0,0/1.9}
        \fill[wwInk] (\u,\v) circle[radius=1.65pt];
      \node[below] at (0,-.22) {$x$};
      \node[wwmicro,wwTeal] at (-1,1.18) {cell of $x$};
      \draw[wwTeal,line width=.5pt] (-.68,1.02)--(-.12,.51);
    \end{scope}
  }
  \begin{scope}[xshift=10.90cm]
    \node[wwtitle] at (0,2.52) {\textbf{(c)}\enspace Bond $e=(v,w)$};
    \fill[wwTeal!12] (-2.33,.36) rectangle (2.33,1.06);
    \draw[wwRed!65,fill=wwRed!10,rounded corners=1.4pt,line width=.5pt]
      (-.45,.14) rectangle (.45,1.28);
    \draw[occupied] (-2.33,.71)--(2.33,.71);
    \draw[cut] (0,.14)--(0,1.28);
    \fill[wwInk] (-2.33,.71) circle[radius=1.65pt] node[left] {$v$}
                 (2.33,.71) circle[radius=1.65pt] node[right] {$w$};
    \node[wwTeal] at (-1.39,1.38) {$L_v$};
    \node[wwTeal] at (1.39,1.38) {$L_w$};
    \node[wwRed] at (0,1.81) {$D_e(n_e)$};
    \draw[wwRed,line width=.5pt] (0,1.31)--(0,1.54);
    \foreach \u in {-2.33,0,2.33}
      \draw[wwguide] (\u,.06)--(\u,-.32);
    \foreach \u in {-2.33,2.33}
      \draw[measure] (0,-.20)--(\u,-.20) node[midway,below,wwmicro,text=wwGreenEdit] {$s/2$};
  \end{scope}
  \begin{scope}[wwmicro,yshift=-1.16cm]
    \draw[occupied] (1.59,0)--(2.25,0) node[right,text=wwInk,xshift=2pt] {occupied bond};
    \draw[emptybond] (5.08,0)--(5.74,0) node[right,text=wwInk,xshift=2pt] {empty bond};
    \draw[cut] (8.57,-.14)--(8.57,.14) node[midway,right,text=wwInk,xshift=4pt] {midpoint cut};
  \end{scope}
\end{tikzpicture}

%% file: stokes.tex
\begin{tikzpicture}[wwdiagram]
  \path (-3.21,0)--(10.45,0);
  \node[wwtitle] at (0,1.94) {\textbf{(a)}\enspace A shared edge};
  \node[wwtitle] at (7.24,1.94) {\textbf{(b)}\enspace Boundary of the surface};
  \begin{scope}[x=2.18cm,y=2.52cm]
    \draw[wwBlue,line width=.85pt,fill=wwBlue!8] (-1,-.5) rectangle (0,.5);
    \draw[wwTeal,line width=.85pt,fill=wwTeal!9] (0,-.5) rectangle (1,.5);
    \draw[wwRed,line width=1.15pt] (0,-.5)--(0,.5);
    \draw[wwRed,wwarrow] (-.08,-.34)--(-.08,.34);
    \draw[wwRed,wwarrow] (.08,.34)--(.08,-.34);
    \node[wwBlue] at (-.59,0) {$b_p$};
    \node[wwTeal] at (.59,0) {$b_q$};
    \node[wwRed] at (-.26,0) {$a_e$};
    \node[wwRed] at (.26,0) {$a_e$};
    \foreach \u in {-1,0,1}
      \foreach \v in {-.5,.5}
        \fill[wwInk] (\u,\v) circle[radius=1.5pt];
  \end{scope}
  \begin{scope}[xshift=7.24cm,x=1.26cm,y=1.26cm]
    \fill[wwBlue!8] (-1.5,-1) rectangle (1.5,1);
    \fill[wwTeal!9] (-.5,0) rectangle (.5,1);
    \node[wwBlue] at (-1,.5) {$p$};
    \node[wwTeal] at (0,.5) {$q$};
    \draw[wwGray,wwhidden,line width=.5pt]
      (-1.5,0)--(1.5,0) (-.5,-1)--(-.5,1) (.5,-1)--(.5,1);
    \draw[wwBlue,line width=1.35pt] (-1.5,-1) rectangle (1.5,1);
    \node[wwBlue,right] at (1.61,0) {$\partial S$};
    \foreach \u in {-1.5,-.5,.5,1.5}
      \foreach \v in {-1,0,1}
        \fill[wwInk] (\u,\v) circle[radius=1.5pt];
  \end{scope}
  \node[anchor=base] at (0,-2.00) {$a_e+a_e=0\pmod 2$};
  \node[anchor=base] at (7.24,-2.00)
    {$\displaystyle\sum_{p\subset S} b_p
      =\sum_{e\subset\partial S} a_e\pmod 2$};
\end{tikzpicture}

%% file: framing.tex
\begin{tikzpicture}[wwdiagram]
  \path (-3.21,0)--(10.45,0);
  \node[wwtitle] at (0,2.12) {\textbf{(a)}\enspace Framed push-off};
  \fill[wwBlue!9] (0,0) ellipse (2.08 and .88);
  \draw[wwRed,wwhidden,line width=1.05pt]
    plot[domain=180:360,samples=85]
    ({(2.08+.52*cos(\x))*cos(\x)},
     {(.88+.22*cos(\x))*sin(\x)+.67*sin(\x)});
  \draw[wwBlue,line width=1.0pt] (0,0) ellipse (2.08 and .88);
  \draw[wwRed,line width=1.05pt]
    plot[domain=0:180,samples=85]
    ({(2.08+.52*cos(\x))*cos(\x)},
     {(.88+.22*cos(\x))*sin(\x)+.67*sin(\x)});
  \filldraw[fill=wwInk,draw=white] (-1.56,0) circle (2.4pt);
  \node at (.08,.07) {$\Sigma$};
  \node[wwBlue] at (-2.15,-.51) {$L$};
  \node[wwRed] at (1.77,1.66) {$L'$};
  \begin{scope}[xshift=7.24cm]
    \node[wwtitle] at (0,2.12) {\textbf{(b)}\enspace Change of filling};
    \filldraw[fill=wwBlue!9,draw=wwBlue,line width=1.0pt]
      (0,0) ellipse (2.28 and 1.18);
    \draw[wwRed,wwhidden,line width=.95pt]
      (-2.28,0) .. controls (-1.41,.94) and (-.60,-.36) .. (0,-1.18)
      (.94,-.16) ellipse (.67 and .40);
    \foreach \x/\y in {-2.28/0,0/-1.18}
      \filldraw[fill=wwInk,draw=white] (\x,\y) circle (2.4pt);
    \node at (.27,.66) {$\Sigma_2$};
    \node[wwRed] at (-1.24,-.48) {$S\cap\Sigma_2$};
    \node[wwBlue] at (2.26,.68) {$L_2$};
  \end{scope}
\end{tikzpicture}

%% file: orders.tex
\begin{tikzpicture}[wwdiagram]
  \path (-3.21,0)--(10.45,0);
  \foreach \shiftx/\caseid in {0/1,7.24/2}{
    \begin{scope}[xshift=\shiftx cm]
      \coordinate (A) at (-1.97,0);
      \coordinate (B) at (1.97,0);
      \coordinate (C) at (-.40,.66);
      \coordinate (U) at (.42,1.54);
      \coordinate (V) at (-.32,-1.24);
      \draw[wwGray] (A)--(U)--(B) (U)--(C) (A)--(V)--(B);
      \fill[wwBlue!12] (A)--(B)--(C)--cycle;
      \draw[wwGray,wwhidden] (V)--(C);
      \draw[wwInk,line width=.9pt] (A)--(B)--(C)--cycle;
      \draw[wwBlue,-{Stealth[length=6pt,width=4.6pt]},line width=1.05pt]
        (-.12,.15)--(.98,.15);
      \ifnum\caseid=1
        \node[wwtitle] at (0,2.28) {\textbf{(a)}\enspace Compatible};
        \draw[wwRed,dashed,-{Stealth[length=6pt,width=4.6pt]},line width=1.05pt]
          (-.12,-.15)--(.98,-.15);
      \else
        \node[wwtitle] at (0,2.28) {\textbf{(b)}\enspace Incompatible};
        \draw[wwRed,dashed,-{Stealth[length=6pt,width=4.6pt]},line width=1.05pt]
          (.98,-.15)--(-.12,-.15);
      \fi
      \fill[wwInk] (C) circle (1.35pt);
      \node at (-.78,.25) {$C$};
      \foreach \v/\pos in {A/left,B/right,U/above,V/below}
        \fill[wwInk] (\v) circle (1.35pt) node[\pos,inner sep=2pt] {$\v$};
    \end{scope}
  }
\end{tikzpicture}

%% file: cup.tex
\begin{tikzpicture}[wwdiagram]
  \path (-1.44,0)--(12.22,0);
  \node[wwtitle] at (1.77,3.94) {\textbf{(a)}\enspace Two cup terms};
  \coordinate (O) at (0,0);
  \coordinate (Y) at (2.45,0);
  \coordinate (Z) at (0,2.45);
  \coordinate (D) at (2.45,2.45);
  \coordinate (E) at (3.55,3.09);
  \fill[wwBlue!13] (D)--(Y)--(O)--cycle;
  \fill[wwRed!12] (D)--(Z)--(O)--cycle;
  \draw[wwGray,wwhidden] (O)--(E) (Z)--(E) (Y)--(E);
  \draw (O)--(Y)--(D)--(Z)--cycle (O)--(D);
  \draw[wwBlue,line width=1.3pt] (D)--(E)
    node[midway,below right,inner sep=1.8pt,xshift=14pt] {$a_{ED}$};
  \foreach \v/\pos in {O/below left,Y/below,Z/left,D/above left,E/above right}
    \fill[wwInk] (\v) circle (1.35pt) node[\pos,inner sep=2pt] {$\v$};
  \node at (1.82,.54) {$b_1$};
  \node at (.58,1.78) {$b_2$};
  \begin{scope}[xshift=9.01cm]
    \node[wwtitle] at (0,3.94) {\textbf{(b)}\enspace One dual crossing};
    \coordinate (p) at (.32,.16);
    \coordinate (q) at (1.34,.78);
    \coordinate (s) at (.32,2.52);
    \coordinate (t) at (1.34,3.14);
    \coordinate (d0) at (-.94,1.65);
    \coordinate (d1) at (2.60,1.65);
    \coordinate (m) at (.83,1.65);
    \coordinate (h0) at (-3.22,.16);
    \filldraw[fill=wwBlue!11,draw=wwGray] (p)--(q)--(t)--(s)--cycle;
    \draw[wwBlue,wwhidden,line width=1.1pt] (d0)--(m);
    \draw[wwBlue,line width=1.3pt] (m)--(d1);
    \fill[wwInk] (d0) circle (1.35pt) node[left] {$D$}
                  (d1) circle (1.35pt) node[right] {$E$};
    \filldraw[fill=wwInk,draw=white] (m) circle (2.4pt);
    \draw[wwRed,densely dotted,line width=1.2pt] (h0)--(p);
    \draw[wwRed,wwarrow] (-2.15,.21)--(-.02,1.60)
      node[midway,above left,inner sep=1pt] {$+d$};
    \node[wwRed,below] at (-1.45,.13) {dual flux edge};
    \node[above] at (.83,3.16) {$\mathrm{PD}(ED)$};
  \end{scope}
\end{tikzpicture}

%% file: smoothing.tex
\begin{tikzpicture}[wwdiagram]
  \foreach \dx/\side in {0/1,7.24/2}{
    \begin{scope}[xshift=\dx cm]
      \coordinate (A) at (-2.26,0);
      \coordinate (B) at (2.26,0);
      \coordinate (C) at (-.4,1.44);
      \coordinate (D) at (.4,-1.44);
      \fill[wwBlue!5] (A)--(C)--(B)--cycle;
      \fill[wwTeal!5] (A)--(D)--(B)--cycle;
      \draw[wwGray] (A)--(C)--(B)--(D)--cycle;
      \ifnum\side=1
        \node[wwtitle] at (0,2.40) {\textbf{(a)}\enspace A neighborhood of $x$};
        \filldraw[fill=wwRed!14,draw=wwRed,wwhidden]
          (-.15,0) ellipse (.90 and .49);
        \node[wwRed] at (.45,.77) {$U_x$};
        \draw[wwRed] (.29,.64)--(.13,.47);
      \else
        \node[wwtitle] at (0,2.40) {\textbf{(b)}\enspace Image in the face $[A,B]$};
      \fi
      \draw[wwBlue,line width=1pt] (A)--(B);
      \foreach \v/\pos in {A/left,B/right,C/above,D/below}
        \fill[wwInk] (\v) circle (1.5pt) node[\pos] {$\v$};
      \ifnum\side=1
        \fill[wwInk] (-.15,0) circle (1.8pt) node[below,inner sep=2pt] {$x$};
      \else
        \draw[wwRed,line width=2.5pt] (-.68,0)--(.68,0);
        \node[wwRed] at (.42,.70) {$\Phi(U_x)$};
        \draw[wwRed] (.34,.49)--(.26,.09);
        \node[wwTeal] at (0,-.65) {$\chi_C=\chi_D=0$};
      \fi
    \end{scope}
  }
  \draw[wwarrow] (3.02,0)--(4.22,0) node[midway,above] {$\Phi$};
\end{tikzpicture}

%% file: references.bib
@misc{DaiDirac2015,
  author = {Dai, Xianzhe},
  title = {Lectures on {Dirac} Operators and Index Theory},
  year = {2015},
  url = {https://web.math.ucsb.edu/~dai/book.pdf}
}

@book{MilnorStasheff1974,
  author = {Milnor, John W. and Stasheff, James D.},
  title = {Characteristic Classes},
  series = {Annals of Mathematics Studies},
  number = {76},
  publisher = {Princeton University Press},
  address = {Princeton, NJ},
  year = {1974}
}

@misc{BayadKimRim2011,
  author = {Bayad, A. and Kim, T. and Rim, S.-H.},
  title = {{Bernstein} Polynomials on Simplex},
  year = {2011},
  eprint = {1106.2482},
  archivePrefix = {arXiv},
  primaryClass = {math.NT}
}

@book{CohenBHM,
    author = {R. L. Cohen}, 
    title = {Bundles, Homotopy, and Manifolds}, 
    publisher = {Stanford University},
    year = {2020}

}

@article{LobbZentner2011,
  author  = {Lobb, Andrew and Zentner, Raphael},
  title   = {On {Casson}-Type Instanton Moduli Spaces
             over Negative Definite 4-Manifolds},
  journal = {Q. J. Math.},
  volume  = {62},
  number  = {2},
  pages   = {433--450},
  year    = {2011},
  doi     = {10.1093/qmath/hap042},
  eprint  = {0802.4041},
  archivePrefix = {arXiv},
  primaryClass  = {math.GT}
}

@article{CordovaOhmori,
  author = {C{\'o}rdova, Clay and Ohmori, Kantaro},
  title = {Anomaly constraints on gapped phases with discrete chiral symmetry},
  journal = {Phys. Rev. D},
  volume = {102},
  pages = {025011},
  year = {2020},
  doi = {10.1103/PhysRevD.102.025011}
}

@article{TuLongElse,
  author = {Tu, Yi-Ting and Long, David M. and Else, Dominic V.},
  title = {Anomalies of global symmetries on the lattice},
  journal = {Phys. Rev. X},
  volume = {16},
  pages = {011027},
  year = {2026},
  doi = {10.1103/m188-w1ct}
}

@article{ShirleyEtAl,
  author = {Shirley, Wilbur and Zhang, Carolyn and Ji, Wenjie and Levin, Michael},
  title = {Anomaly-free symmetries with obstructions to gauging and onsiteability},
  journal = {Phys. Rev. Lett.},
  volume = {136},
  pages = {216602},
  year = {2026},
  doi = {10.1103/zrs1-j2xd}
}

@article{HFH,
  author = {Haah, Jeongwan and Fidkowski, Lukasz and Hastings, Matthew B.},
  title = {Nontrivial quantum cellular automata in higher dimensions},
  journal = {Commun. Math. Phys.},
  volume = {398},
  pages = {469--540},
  year = {2023},
  doi = {10.1007/s00220-022-04528-1}
}

@misc{KwanLongHaah,
  author = {Kwan, Jeffrey and Long, David M. and Haah, Jeongwan},
  title = {Fermionic quantum cellular automata in {2d} are trivial},
  year = {2026},
  eprint = {2609.09317},
  archivePrefix = {arXiv}
}

@article{2019QCAgroup,
    author  = "Freedman, Michael and Haah, Jeongwan and Hastings, Matthew B.",
    title   = "The Group Structure of Quantum Cellular Automata",
    year    = "2022",
    doi     = {10.1007/s00220-022-04316-x},
    journal = "Commun. Math. Phys.",
    volume  = "389",
    pages   = "1277--1302"
}

@misc{2025CGT,
    author  = "Czajka, Alexander M. and Geiko, Roman and Thorngren, Ryan",
    title   = "Anomalies on the Lattice, Homotopy of Quantum Cellular Automata, and a Spectrum of Invertible States",
    year    = "2025",
    eprint = {2512.02105},
  archivePrefix = {arXiv}
}

@article{FH,
  author = {Fidkowski, Lukasz and Hastings, Matthew B.},
  title = {Pumping chirality in three dimensions},
  journal = {Phys. Rev. B},
  volume = {109},
  pages = {235142},
  year = {2024},
  doi = {10.1103/PhysRevB.109.235142}
}

@book{HatcherAT,
  author = {Hatcher, Allen},
  title = {Algebraic Topology},
  publisher = {Cambridge University Press},
  address = {Cambridge},
  year = {2002},
  url = {https://pi.math.cornell.edu/~hatcher/AT/ATpage.html}
}

@misc{HatcherVB,
  author = {Hatcher, Allen},
  title = {Vector Bundles and {K}-Theory},
  note = {Version 2.2},
  year = {2017},
  url = {https://pi.math.cornell.edu/~hatcher/VBKT/VBpage.html}
}

@article{CK,
  author = {Chen, Yu-An and Kapustin, Anton},
  title = {Bosonization in three spatial dimensions and a 2-form gauge theory},
  journal = {Phys. Rev. B},
  volume = {100},
  pages = {245127},
  year = {2019},
  doi = {10.1103/PhysRevB.100.245127}
}

@misc{KwanLongHaah3f,
  author = {Kwan, Jeffrey and Long, David M. and Haah, Jeongwan},
  title = {Nontriviality proof of the three-fermion {QCA} in {3d}},
  year = {2026},
  eprint = {2612.04519},
  archivePrefix = {arXiv}
}

@article{ChenHsin,
  author = {Chen, Yu-An and Hsin, Po-Shen},
  title = {Exactly solvable lattice Hamiltonians and gravitational anomalies},
  journal = {SciPost Phys.},
  volume = {14}, pages = {089}, year = {2023},
  doi = {10.21468/SciPostPhys.14.5.089}
}

@article{QWZ,
  author = {Qi, Xiao-Liang and Wu, Yong-Shi and Zhang, Shou-Cheng},
  title = {Topological quantization of the spin {Hall} effect in two-dimensional paramagnetic semiconductors},
  journal = {Phys. Rev. B},
  volume = {74}, pages = {085308}, year = {2006},
  doi = {10.1103/PhysRevB.74.085308}
}

@article{GNVW,
  author = {Gross, David and Nesme, Vincent and Vogts, Holger and Werner, Reinhard F.},
  title = {Index Theory of One Dimensional Quantum Walks and Cellular Automata},
  journal = {Commun. Math. Phys.},
  volume = {310}, pages = {419--454}, year = {2012},
  doi = {10.1007/s00220-012-1423-1}
}

@article{Avron2012,
  author = {Avron, J. E. and Fraas, M. and Graf, G. M. and Grech, P.},
  title = {Adiabatic theorems for generators of contracting evolutions},
  journal = {Commun. Math. Phys.},
  volume = {314},
  pages = {163--191},
  year = {2012},
  doi = {10.1007/s00220-012-1504-1},
  eprint = {1106.4661},
  archivePrefix = {arXiv}
}

@article{Aza2019,
  author = {Aza, N. J. B. and Bru, J.-B. and de Siqueira Pedra, W. and Ratsimanetrimanana, A.},
  title = {Accuracy of classical conductivity theory at atomic scales for free fermions in disordered media},
  journal = {J. Math. Pures Appl.},
  volume = {125},
  pages = {209--246},
  year = {2019},
  eprint = {1902.05094},
  archivePrefix = {arXiv}
}

@article{Hernandez1999,
  author = {Hern{\'a}ndez, P. and Jansen, K. and L{\"u}scher, M.},
  title = {Locality properties of {Neuberger}'s lattice {Dirac} operator},
  journal = {Nucl. Phys. B},
  volume = {552},
  pages = {363--378},
  year = {1999},
  doi = {10.1016/S0550-3213(99)00213-8},
  eprint = {hep-lat/9808010},
  archivePrefix = {arXiv}
}

@article{Benzi2013,
  author = {Benzi, Michele and Boito, Paola and Razouk, Nader},
  title = {Decay properties of spectral projectors with applications to electronic structure},
  journal = {SIAM Rev.},
  volume = {55},
  number = {1},
  pages = {3--64},
  year = {2013},
  doi = {10.1137/100814019},
  eprint = {1203.3953},
  archivePrefix = {arXiv},
  primaryClass = {math.NA}
}

@article{NSY2019,
  author  = {Nachtergaele, Bruno and Sims, Robert and Young, Amanda},
  title   = {Quasi-locality bounds for quantum lattice systems. {Part I}.
             {Lieb--Robinson} bounds, quasi-local maps, and spectral flow automorphisms},
  journal = {J. Math. Phys.},
  volume  = {60},
  pages   = {061101},
  year    = {2019},
  doi     = {10.1063/1.5095769},
  eprint  = {1810.02428},
  archivePrefix = {arXiv}
}

@article{2307SQC,
  author = {Chen, Xie and Dua, Arpit and Hermele, Michael and Stephen, David T.
            and Tantivasadakarn, Nathanan and Vanhove, Robijn and Zhao, Jing-Yu},
  title = {Sequential quantum circuits as maps between gapped phases},
  journal = {Phys. Rev. B},
  volume = {109},
  pages = {075116},
  year = {2024},
  doi = {10.1103/PhysRevB.109.075116},
  eprint = {2307.01267},
  archivePrefix = {arXiv}
}

@article{FHH2020,
  author  = {Fidkowski, Lukasz and Haah, Jeongwan and Hastings, Matthew B.},
  title   = {Exactly solvable model for a {$4+1$D} beyond-cohomology symmetry-protected topological phase},
  journal = {Phys. Rev. B},
  volume  = {101},
  pages   = {155124},
  year    = {2020},
  doi     = {10.1103/PhysRevB.101.155124},
  eprint  = {1912.05565},
  archivePrefix = {arXiv}
}

@misc{YangChiralQCA,
  author  = {Yang, Bowen},
  title   = {Three-dimensional {QCA} that are not stably circuits},
  year    = {2026},
  eprint  = {2610.40235},
  archivePrefix = {arXiv},
  primaryClass  = {math-ph}
}
